\documentclass[aps,prx,reprint,superscriptaddress,floatfix,amsmath,amssymb]{revtex4-2}

\usepackage{graphicx}
\usepackage{amsmath,amssymb}
\usepackage{tikz}
\graphicspath{{figures/}}

\newcommand{\PS}{P_{S}}
\newcommand{\PSp}{P_{S'}}
\newcommand{\NS}{\mathcal{N}_{S}}
\newcommand{\NSp}{\mathcal{N}_{S'}}
\newcommand{\US}{\mathcal{U}_{S}}
\newcommand{\USp}{\mathcal{U}_{S'}}

\newcommand{\BDI}{\mathrm{BDI}}
\newcommand{\AIII}{\mathrm{AIII}}
\newcommand{\DIII}{\mathrm{DIII}}
\newcommand{\D}{\mathrm{D}}
\newcommand{\CI}{\mathrm{CI}}
\newcommand{\A}{\mathrm{A}}

\newcommand{\added}[1]{#1}
\newcommand{\caseF}{UPN} 
\newcommand{\caseP}{NPU} 

\usepackage{dcolumn}
\usepackage{bm}
\usepackage{slashed}
\usepackage{makecell}
\usepackage{braket}
\usepackage{xcolor}
\usepackage{caption}
\usepackage{subcaption}

\newcommand{\mcl}[1]{\mathcal{#1}}
\newcommand{\mbf}[1]{\mathbf{#1}}

\usepackage[colorlinks=true,linkcolor=blue,citecolor=blue,urlcolor=blue]{hyperref}

\begin{document}

\title{Foliations, Pinches, and Pencils: The Geometry of Necessary and Unnecessary Critical Points}

\author{Basudeb Mondal}
\email{basudebm@iisc.ac.in}
\affiliation{Centre for Condensed Matter Theory, Physics Department,
Indian Institute of Science, Bengaluru 560012, India}

\author{Vijay B. Shenoy}
\email{shenoy@iisc.ac.in}
\affiliation{Centre for Condensed Matter Theory, Physics Department,
Indian Institute of Science, Bengaluru 560012, India}

\begin{abstract}

Necessary critical manifolds are loci of gap-closing points in parameter space that separate distinct topological (differently entangled) phases. Gap closings can also occur in systems that host no distinct phases, giving rise to unnecessary critical manifolds. We explore the relationship between these two types of quantum critical manifolds in fermionic systems that host both, and identify two distinct cases. In the first, dubbed UPN, a system with higher symmetry hosts a necessary critical manifold, while the same Hilbert space hosts an unnecessary critical manifold when the symmetry is lower; we show that the unnecessary critical manifold is {\em foliated} by the necessary one. In the second, dubbed NPU, the lower-symmetry system hosts a necessary critical manifold, while the higher-symmetry system hosts an unnecessary critical manifold; we find that it {\em pinches} the necessary one. Both cases are unified by the mathematical notion of a {\em pencil}. In the former, the pencil of unnecessary critical surfaces has the necessary critical manifold as its base locus, and vice versa in the latter. These results, illustrated here for free fermions, are likely generic to quantum many-body systems, and reveal deep geometric connections between necessary and unnecessary criticality.

\end{abstract}

\maketitle

\section{Introduction}
\label{sec:intro}

One of the most active areas of condensed matter physics is the
description and classification of phases when many constituents
(fermions, bosons, or qubits) interact. Traditional approaches to classify
phases, typically called the Landau paradigm, rest on the notion of
symmetry and symmetry breaking, as exemplified by the antiferromagnet and
the valence bond solid, which break different symmetries. A crucial
realization of recent research on quantum phases of matter is that there
are phases not distinguished by the traditional notions of symmetry. Ideas
of topology and entanglement have proved essential for their
classification.

The last decade has seen spectacular advances in exploiting these ideas to
achieve this goal of classification~\cite{Wen_2017Colloquium}. Indeed, phases of gapped
free fermions in any spatial dimension have been
classified~\cite{Kitaev2009AIPConference,Schnyder1008PRB,Ryu2010NJP,Ludwig2016PhysScr}. These ideas
emerged from the study of the integer quantum Hall
effect~\cite{Klitzing1980PRL}, which has distinct ground states (not
differing in symmetry) distinguished by a topological index of single
particle states called the Chern number~\cite{Thouless1982PRL}---demonstrating the
role played by topological concepts in determining the short-range
entangled phases of gapped free fermions. The modern understanding of the
fractional Hall effect~\cite{TsuiStromerGossard1982,Laughlin1983},
however, hinges on the idea dubbed topological order, which arises from
long-range
entanglement~\cite{KitaevPreskill2006PRL,LevinWen2006PRL,ChenXieGu2010PRB},
and such systems exhibit anyonic excitations. Indeed, the problem of
classification, in general, can be posed as an enumeration of different
possible patterns of entanglement~\cite{Wen_2017Colloquium}.

Although the novel phases described above are not a consequence of
symmetry breaking, microscopic symmetries enter their description in a
crucial way. In fact, the said classification of gapped free fermion phases
depends on the intrinsic symmetries of the free fermion systems---such
phases are dubbed symmetry protected topological (SPT)
phases~\cite{Chiu2016RMP,Ludwig2016PhysScr}. Distinct SPT phases arise only in
systems which preserve the symmetry, while the distinction erases if the
symmetry is absent. Examples of symmetry protected topological phases
include the spin Hall insulator~\cite{KaneMele2005PRLgraphene,Bernevig2006Science}, topological
insulators~\cite{FuKaneMele2007PRL,MooreBalents2007PRB,Roy2009PRB,HasanKane2010RMP} and
superconductors~\cite{ReadGreen2000PRB,QiZhang2011RMP}. The presence of
symmetry-preserving interactions can lead to systems with topological
order (long-range entanglement) called symmetry enriched topological
phases, which are determined by how the symmetry acts
on the anyons~\cite{MesarosAndrej2013PRB,Barkeshli2019PRB}.

In this work we focus on free fermion systems. Every free fermion system
belongs to one of the ten symmetry classes determined by the presence or
absence of time reversal, charge-conjugation (particle-hole), and
sublattice (chiral) symmetries~\cite{AZClasses1997PRB}. In each spatial
dimension, there are five symmetry classes that host topologically distinct
phases, with the pattern repeating when the dimension changes by 8---this is
the key result summarized in the periodic table of topological insulators
and superconductors~\cite{Kitaev2009AIPConference,Schnyder1008PRB,Ryu2010NJP}.

When the space dimension and symmetry class allow for the presence of
distinct gapped topological phases, the parameter space of the system's
Hamiltonian is divided into disjoint gapped regions. Passing from a point
in one of these regions to a point in a different region requires that the
gap closes at least at one point along the path. Such a point is a
\emph{necessary critical point}.
In the Hamiltonian parameter space of the system, the set of such critical points
forms the necessary critical manifold, which has a co-dimension of unity
(the co-dimension of the manifold is the dimension of the embedding
parameter space, minus the dimension of the manifold).

It turns out that systems in a given dimension with symmetry classes that
do not host distinct topological phases can also have critical manifolds.
Indeed, one can always find a path in the parameter space that connects
any two gapped points in the Hamiltonian parameter space such that the gap
does not close anywhere along the path. These critical points of these
systems therefore do not form submanifolds of the parameter space that separate distinct
phases---and are hence dubbed \emph{unnecessary} quantum critical points
(UQCPs)~\cite{BiSenthil2019}. This notion was introduced in
Ref.~\cite{BiSenthil2019}, where such critical points arose in the context
of non-Abelian gauge theories and systems with interacting fermions.
Several other works have demonstrated UQCPs in a variety of systems.
Ref.~\cite{AbhisodhPRL2023} demonstrates this in the context of the spin
ladder, where the manifold of UQCPs has co-dimension 1 in the parameter
space, but is of finite extent (a closed submanifold with a boundary).
Additional examples drawn from field theories can be found in
Refs.~\cite{JianPRB2020,HsinKapustinThorngren2020PRB}. It is also
interesting to note that the non-interacting classification of free fermion
systems ``collapses'' to a ``smaller'' classification in the presence of
interactions~\cite{FidkowskiKitaev2010PRB,FidkowskiKitaev2011PRB}: some of the
necessary critical manifolds are rendered unnecessary in the presence of
interactions.

The presence of unnecessary quantum critical points traces back to
certain topological aspects. The system in question may be gapped with a
unique ground state in a region of the parameter space. Yet, along certain
closed submanifolds of the parameter space, this family of ground states
may possess nontrivial topology. This may be characterized by a higher
dimensional Berry curvature~\cite{Kapustin2020PRB} whose integral
over the said submanifold turns out to be quantized to an integer. The
closed submanifold will now enclose a UQCP (often dubbed a diabolical
point)~\cite{HsinKapustinThorngren2020PRB}. Similar arguments have been
provided using field theoretical examples where the presence of a
topological term leads to the presence of a UQCP in the parameter
space~\cite{HsinKapustinThorngren2020PRB}. Other familiar examples include
$(1+1)$-dimensional Dirac fermions, where an effective topological
current~\cite{GoldstoneWilczek1982PRL} produces gapped submanifolds of the
parameter space on which the family of gapped ground states is
topologically nontrivial.
Interestingly, the presence of such a topologically nontrivial family of
gapped Hamiltonians also leads to curious physical consequences.
Refs.~\cite{HsinKapustinThorngren2020PRB,Kapustin2020PRB} argued that
if a submanifold of the parameter space (say homeomorphic to an
$n$-sphere $S^n$) that contains a topologically nontrivial family of ground
states encloses a UQCP, then some member of this family of states, i.e., some
point on $S^n$, must host gapless boundary modes. Notably, these boundary
modes arise even though the bulk is gapped and in a single phase,
revealing their connection to the topology of the family of ground states
rather than to a particular member of the family. Indeed, the presence of
such a ``boundary transition'', it is argued, is a necessary condition for
the presence of the enclosed UQCP. Ref.~\cite{Abhisodh2025PRB}
provided explicit examples of spin ladders where the notion of the
boundary transition and the presence of unnecessary criticality are tied
together.

These developments motivate the present work in the context of free
fermions, where certain questions can be addressed by explicit
calculations and reveal some general principles. As noted above, the
presence or absence of topological phases in any given spatial dimension
depends on the symmetry class. As a concrete example, class BDI (with time
reversal, charge conjugation and sublattice symmetry) in $d = 1$ (one
spatial dimension) is $\mathbb{Z}$ classified, i.e., it can host nontrivial
topological phases. On the other hand, class A (with none of these
symmetries), defined on the same lattice, does not host distinct
topological phases.
In terms of the space of parameters, the BDI parameter space can be viewed
as a submanifold of the A parameter space. The BDI parameter space has
a necessary critical submanifold. Interestingly, there is a submanifold of
the A parameter space that hosts a nontrivial topological family (see, for
example, Ref.~\cite{TeoKanePRB2010}), and thus the A parameter space hosts
unnecessary critical manifolds. This leads to a natural, but yet unexplored, question: what is
the relationship between the necessary critical manifold of BDI and the
unnecessary critical manifold of A?

This question can be posed more generally. Consider a free fermion system
in symmetry class $S'$ which hosts nontrivial topology in space dimension
$d$. The parameter space $\PSp$ of $S'$ therefore has some necessary
critical manifolds $\NSp$ that separate the distinct topological phases.
Let $S$ be another symmetry class (with lower symmetry) with Hamiltonians
defined on the \emph{same} Hilbert space as the $S'$ system, such that the parameter
space $\PSp$ of $S'$ is a submanifold of the parameter space $\PS$ of $S$.
Further, suppose that there are submanifolds of the parameter space of $S$
that host a nontrivial topological family (as noted in the paragraph
above), implying the presence of an unnecessary critical manifold $\US$.
How is the unnecessary critical manifold $\US$ in $\PS$ related to the
necessary critical manifolds $\NSp$ in $\PSp$?

There is another scenario. It is also possible that in some space
dimension a symmetry class $S$, which is of lower symmetry, hosts
necessary critical manifolds $\NS$, and the parameter space of which also
contains a submanifold which hosts a higher symmetry class called $S'$
which is topologically trivial (for example, $S = \AIII$ and $S' = \CI$ in
$d = 1$). This leads to the second question: if there are unnecessary
critical submanifolds $\USp$ on this submanifold of $S'$, how are they
related to the necessary critical manifolds of $S$?

In this paper, we investigate these questions by a detailed study of free
fermion Hamiltonians in different spatial dimensions. Our key results are
stated as two propositions, which we dub \caseF{} and \caseP.

\begin{quote}
\emph{Proposition 1} (\caseF): When $S'$ contains topologically distinct
phases and $S$ hosts unnecessary critical manifolds, $\NSp$ foliates $\US$ (possibly a singular
foliation).
\end{quote}
\begin{quote}
\emph{Proposition 2} (\caseP): When $S$ contains distinct phases, while
$S'$ does not and hosts unnecessary critical manifolds, then $\USp$ ``pinches'' $\NS$, i.e., $\NS$ viewed as a
manifold has a ``pinch'' along $\USp$.
\end{quote}
Quite remarkably, both these cases can be brought under a unified
framework using the mathematical notion of a pencil~\cite{GriffithsHarris1978}. In the case of
\caseF, $\NSp$ becomes the base locus of the pencil of a certain family of
unnecessary critical manifolds, while in the \caseP{} case, $\USp$ plays
the role of the base locus of a family of necessary critical manifolds.

These two propositions demonstrated via a set of examples in this paper,
establish a deep connection between necessary and unnecessary critical
points of free fermion systems. In Sec.~\ref{sec:summary}, we review the tenfold way of classification of
the gapped free fermion phases, and give a comprehensive summary of our
results and the strategy adopted in demonstrating these results.
Section~\ref{sec:UNP} contains the discussion of the \caseF{} case, and
the \caseP{} case is taken up in Sec.~\ref{sec:NPU}. The paper concludes
with a discussion in Sec.~\ref{sec:discussion}.

\section{Manifesto and summary}
\label{sec:summary}
\label{sec:strategy}

\subsection{Symmetry classes and the classification of gapped phases}

Fermionic systems can possess, in addition to the usual unitary symmetry
operations, additional symmetry operations such as antiunitary time
reversal; both of these transform particles to particles (creation
operators are transformed to creation operators). Further, there are
symmetry operations of charge conjugation and sublattice transformation
that are particle-hole type (they transform creation operators to
annihilation operators), the former being a linear operator, and the
latter an antilinear operator. The collection of all of these symmetry
operations forms a group, which, when quotiented by the group of usual
unitary symmetries, is the $K_4$
group~\cite{Ludwig2016PhysScr,AZClasses1997PRB,Agarwala2017AnnPhys}. The symmetry
group of a fermionic system (the set of transformations that leave the
Hamiltonian invariant) is then one of the subgroups of the Klein group
$K_4$, namely $1$, $\mathbb{Z}_2^{\mathcal{T}}$,
$\mathbb{Z}_2^{\mathcal{C}}$, $\mathbb{Z}_2^{\mathcal{S}}$, $K_4$.
Fermionic systems have Fock spaces carrying projective representations of
these abstract groups. Altland and Zirnbauer obtained the ten symmetry
classes of fermionic systems~\cite{AZClasses1997PRB,Agarwala2017AnnPhys}. A table of
the symmetries and the notation used in this paper is given in
Appendix~\ref{app:table} (Table~\ref{tab:periodic} and
Fig.~\ref{fig:classes}) for easy reference. Each symmetry class carries a
label, such as BDI, and a symmetry signature such as $(1,1,1)$, where
$\mathcal{T}^2 = +1$, $\mathcal{C}^2 = +1$, and chiral symmetry $\mathcal{S}$
is present. A zero means that the corresponding
symmetry is absent.

Consider now a fermionic system with $N$ single particle states (orbitals)
$i = 1,\dots,N$, and associated fermionic operators $c_i$ collected in a
column array $\Psi$. Under the $\mathcal{T}$, $\mathcal{C}$, and $\mathcal{S}$
transformations, these operators are transformed to
\begin{align}
\mathcal{T}&:\ \Psi \to \Psi\, U_{\mathcal{T}}, \nonumber\\
\mathcal{C}&:\ \Psi \to \Psi^{\dagger T} U_{\mathcal{C}}^*, \\
\mathcal{S}&:\ \Psi \to \Psi^{\dagger T} U_{\mathcal{S}}^*. \nonumber
\label{eq:symtrans}
\end{align}
It is known that in each symmetry class, $U_{\mathcal{T}}$,
$U_{\mathcal{C}}$ and $U_{\mathcal{S}}$ can be chosen to have certain
canonical forms, and in addition $N$ is also constrained; e.g., any
system in class AII $(-1,0,0)$, i.e., $\mathcal{T}^2 = -1$, has to have $N$
even. Together, these also constrain the space of Hamiltonians in each
class. In particular, in classes A and AIII the Hamiltonian is complex,
while in all the remaining eight classes the Hamiltonian can be chosen to
be real.

The question of classification of gapped phases of free fermion systems
asks if a free fermion system in a symmetry class $S$, defined on a
lattice in $d$ spatial dimensions, hosts distinct topological phases. The
answer to this question~\cite{Kitaev2009AIPConference,Schnyder1008PRB,Ryu2010NJP} is that in
any spatial dimension one complex class and four real classes host
distinct topological phases. Remarkably, the classes that host
topological phases have a pattern that repeats every second dimension for
complex classes and every eighth for real classes---called Bott
periodicity. The classification is summarized in
Appendix~\ref{app:table} for ready reference. The distinct phases in a symmetry class $S$ and spatial dimension $d$
possess distinct patterns of short-range
entanglement~\cite{ChenXieGu2010PRB}.

For the purpose of this paper, we use the following notion for
classification. Consider a fermionic system defined on a $d$-dimensional lattice with $N$
orbitals per site. We define a space of parameters $\PS$ (of dimension
$m_S$) such that each point in $\PS$ corresponds to a non-interacting
fermionic Hamiltonian $\mathcal{H}^N_{S,d}$ on the $d$-dimensional
lattice with $N$ orbitals per site. This corresponds to a many-body ground state $G^N_{S,d}$. Two
points $p_1$ and $p_2$ in $\PS$ with gapped ground states $G^N_{S,d}(p_1)$
and $G^N_{S,d}(p_2)$ are said to be equivalent (in the same phase) if
there is a continuous path from $p_1$ to $p_2$ in $\PS$ such that
$G^N_{S,d}(p)$ evolves adiabatically (without any gap closing). This
equivalence relation breaks up the gapped parts of $\PS$ into equivalence
classes labeled by $\Pi_0(\PS)$. A nontrivial $\Pi_0(\PS)$ (a set with
more than one element) signals the presence of distinct phases in $\PS$.
Indeed, these are separated by necessary critical manifolds $\NS$
(of dimension $n_S$) where the gap closes. Clearly,
$\dim \NS = \dim \PS - 1$ ($n_S = m_S - 1$), i.e., $\NS$ is of
co-dimension 1 in $\PS$.\footnote{We will see later that this is not
always a manifold, and can have pinches.} In some cases, there can be
gapless regions, in which case we take the boundary of these regions as
$\NS$.

Next we explore nontrivial loops in $\PS$. We say that a loop in $\PS$ is
contractible (with the gap open) if the loop can be continuously deformed
to the trivial loop (a loop that stays fixed at the starting point)
without closing the gap. One then defines an
equivalence relationship on the set of loops, in the sense that loops are
equivalent if they can be continuously deformed to each other. The
equivalence classes of loops in $\PS$ form $\Pi_1(\PS)$. If $\Pi_0(\PS)$
is trivial, but $\Pi_1(\PS)$ is not, then the critical points form the
unnecessary critical manifold $\US$ of dimension $n_S$. In this case,
$n_S \le m_S - 2$, or $\US$ must have boundary points in $\PS$.

\begin{figure}[!htb]
\includegraphics[width=\columnwidth]{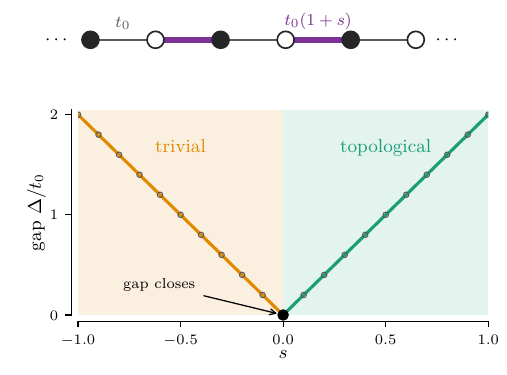}
\caption{SSH chain and its phase diagram. Top: chain with equally spaced
sites, intracell hopping $t_0$ (thin) and intercell hopping $t_0(1+s)$
(thick). Bottom: bulk gap at half filling, $\Delta = 2t_0|s|$ for
$-1\le s\le 1$. The chain is trivial for $s<0$ and topological for $s>0$;
the gap closes at $s = 0$.}
\label{fig:ssh}
\end{figure}

It is useful to recall an elementary example of this, illustrated by the
SSH model~\cite{SSH1979PRL} in class BDI $(1,1,1)$ defined on a chain,
shown in Fig.~\ref{fig:ssh}. The parameter space is $P_\BDI = \mathbb{R}$
and $\Pi_0(P_\BDI) = \{+,-\}$, where $+$ is the equivalence class with
$s > 0$, which hosts the topological phase, and $-$ is the class with
$s < 0$, which is a trivial phase.
%

To illustrate the idea of unnecessary critical points in a system with
this same Hilbert space, we will use a system in class A $(0,0,0)$,
defined on the same Fock space as the SSH chain, obtained by adding
additional terms to the Hamiltonian with complex hoppings, described by three
parameters $P_\A = (s,w,\phi)$ (Fig.~\ref{fig:slice}). Although class A in
1D has no distinct topological phases ($\Pi_0(P_\A)$ is trivial; see
Appendix~\ref{app:table}), there is a gap-closing point
(Fig.~\ref{fig:slice}), an unnecessary critical point.
The presence of this unnecessary critical point can be understood from
Refs.~\cite{Kapustin2020PRB,HsinKapustinThorngren2020PRB}. Indeed, the
family of ground states is topologically nontrivial when traversing the
circle indicated in Fig.~\ref{fig:slice}, making $\Pi_1(P_\A)$ nontrivial.
Taking the parameter space $P_\A = (s,w,\phi)$, we see that the parameter
space $P_\BDI = (s,0,0)$ is a subspace of $P_\A$, leading to a natural
question.
\begin{figure}[!htb]
\includegraphics[width=\columnwidth]{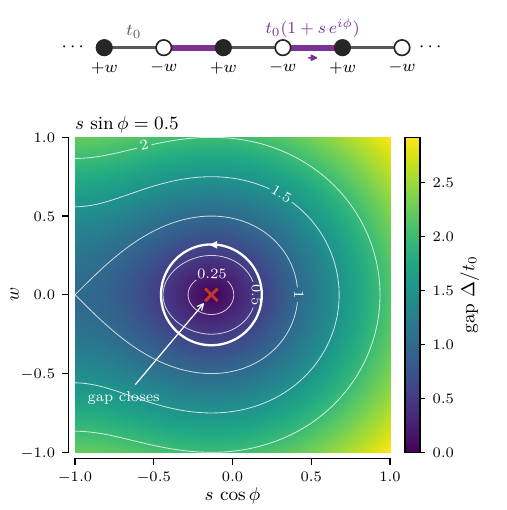}
\caption{Top: chain with complex intercell hopping $t_0(1+s\,e^{i\phi})$
(the arrow marks the hopping direction) and staggered on-site energies
$\pm w$. Bottom: bulk gap $\Delta/t_0$ on the plane $s\sin\phi = 1/2$, as a
function of $s\cos\phi$ and $w$, with white contours at the labeled
values. The gap closes only at $w = 0$, $s\cos\phi = -1+\sqrt{3}/2$ (cross);
the white circle is a counterclockwise loop around this point, which hosts
a nontrivial topological family of ground states.}
\label{fig:slice}
\end{figure}
How are the unnecessary critical points in the parameter space of class A
related to the necessary critical points of class BDI on a 1D chain?
More generally, consider a free fermion symmetry
class $S$ with a symmetry group $G_S$ (a subgroup of $K_4$) in a spatial
dimension $d$, defined on a fermionic Hilbert space $\mathcal{F}$, which
does not host distinct topological phases, the parameter space of which is
$\PS$, which is an $m_S$-dimensional manifold. $\PS$ has a subspace which
we assume is a submanifold $\US$ of dimension $n_S$, which hosts the
unnecessary critical points of this system, arising owing to $\Pi_0(\PS)$
being trivial and $\Pi_1(\PS)$ being nontrivial. Since $\US$ is
unnecessary, $n_S \le m_S - 2$, or if $n_S = m_S - 1$, then $\US$ must
have boundary points in $\PS$. Consider now a symmetry class $S'$ with
symmetry group $G_{S'}$, which has more symmetry operations than $S$ (the
group $G_S$ is a subgroup of $G_{S'}$), defined on the \emph{same} Hilbert
space $\mathcal{F}$ defined on the said $d$-dimensional lattice, with
parameter space $\PSp$ of dimension $m_{S'}$ ($< m_S$). Let $S'$ be such
that it allows nontrivial topological phases on the $d$-dimensional
lattice ($\Pi_0(\PSp)$ is nontrivial), and hosts a critical submanifold
$\NSp$ of dimension $n_{S'}$ of necessary critical points; the
co-dimension of $\NSp$ in $\PSp$ is unity, i.e., $n_{S'} = m_{S'} - 1$.
The key question is: how are $\US$ and $\NSp$ related? We term this the
\caseF{} case.

There is another interesting scenario, called the \caseP{} case. Consider
a symmetry class $S$ (symmetry group $G_S$) that hosts distinct
topological phases ($\Pi_0(\PS)$ is nontrivial) on a fermionic Fock space
$\mathcal{F}$ defined on a $d$-dimensional lattice. The parameter space
$\PS$ of dimension $m_S$ now consists of a necessary critical manifold
$\NS$ of dimension $n_S = m_S - 1$. Consider now systems in symmetry class
$S'$ (symmetry group $G_{S'}$) which has a larger symmetry ($G_S$ is a
subgroup of $G_{S'}$) such that on the $d$-dimensional Fock space $S'$
does \emph{not} host distinct topological phases ($\Pi_0(\PSp)$ is
trivial, but $\Pi_1(\PSp)$ is not); a specific example is $S = \AIII$
$(0,0,1)$ and $S' = \CI$ $(1,-1,1)$ in $d = 1$. In this case, if the parameter
manifold $\PSp$ of dimension $m_{S'}$, which is contained in $\PS$,
contains any gap-closing points, there will be unnecessary critical points
$\USp$, which form the unnecessary critical manifold of dimension
$n_{S'}$. The pertinent question is how $\NS$ and $\USp$ are related.

To explore the questions posed in the previous paragraphs, we adopt the
following strategy, aided by the periodic table. In the \caseF{} case, we
construct explicit lattice Hamiltonians with
symmetry class $S'$ in spatial dimension $d$ that host nontrivial
topological phases. The parameter space of the system, $\PSp$, consists
of $m_{S'}$ real parameters that describe any $S'$-symmetric Hamiltonian.
We first obtain the necessary critical manifold $\NSp$ in $\PSp$. Next we
introduce additional parameters and enlarge the parameter space to $\PS$
of dimension $m_S$ (which contains $\PSp$), so that the Hamiltonian
defined using the parameters of $\PS$ now defines a system in symmetry
class $S$ (with lower symmetry than $S'$). We then obtain the unnecessary
critical manifold $\US$, and perform a detailed geometric analysis of how
$\NSp$ is related to $\US$. A similar approach is adopted for the \caseP{}
case. The cases considered are summarized in Table~\ref{tab:summary}.

\subsection{Summary of the results}

\begin{figure}[!htb]
  \centering
  \includegraphics[width=\columnwidth]{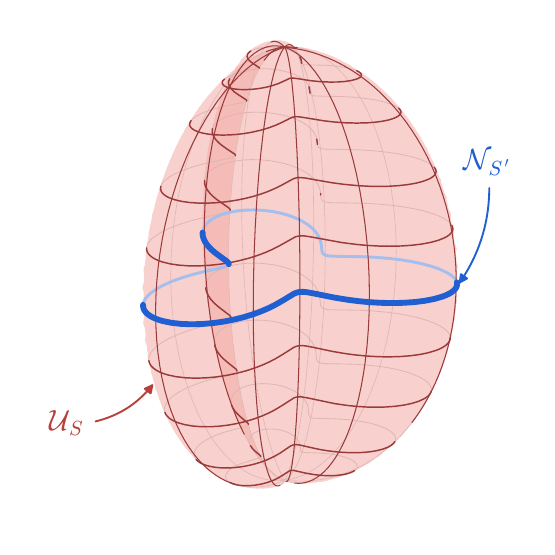}
  \caption{\caseF: $\NSp$ foliates $\US$.}
  \label{fig:NPU}
\end{figure}

Our main results are summarized as follows:

\emph{Proposition 1} (\caseF): In the case when $S'$ has a necessary critical
manifold $\NSp$, and $S$ hosts an unnecessary critical manifold $\US$,
$\NSp$ foliates $\US$. The foliation in some cases can be a singular
foliation~\cite{CamachoLinsNeto1985}. Indeed, if $\NSp$ is $n_{S'}$-dimensional and $\US$ is
$n_S$-dimensional, then $\NSp$ can be viewed as an $n_{S'}$-dimensional
submanifold of $\US$, and there is a tubular
neighborhood~\cite{CamachoLinsNeto1985} of $\NSp$ (a unit normal bundle) which is locally homeomorphic to $\US$.
Figure~\ref{fig:NPU} illustrates this notion.

\begin{figure}[!htb]
  \centering
  \includegraphics[width=\columnwidth]{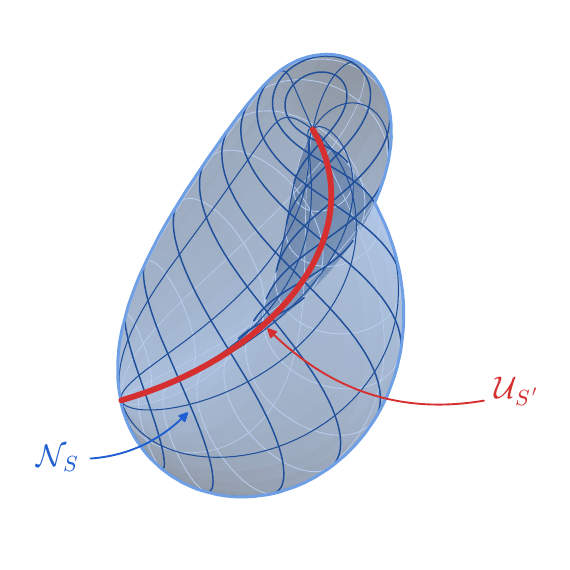}
  \caption{\caseP: $\USp$ pinches $\NS$.}
  \label{fig:UPN}
\end{figure}

\emph{Proposition 2} (\caseP): In the case where $S$ hosts nontrivial
topological phases on a $d$-dimensional lattice with a parameter space
$\PS$ holding a necessary critical surface $\NS$ in $\PS$, and a subspace
$\PSp$ with a larger symmetry, then $\NS$ is a ``pinched'' manifold, and the unnecessary critical surface
$\USp$ identifies $\NS$ at the pinch. See the illustration in
Fig.~\ref{fig:UPN}.
An immediate consequence of this is that $\USp$ in this case can have
co-dimension $\geq 2$ in $\PSp$, or even be a co-dimension 1 subspace of $\PSp$ with
boundary points.

Quite interestingly, both of these scenarios can be brought together under
a common umbrella using the mathematical notion of a
pencil~\cite{GriffithsHarris1978}, that arises in several areas of
mathematics. If
$\vec\lambda$ is a set of parameters, and $F(\vec\lambda)$ and
$G(\vec\lambda)$ are two functions, then the one-parameter family of
hypersurfaces
\begin{equation}
\mathcal{M}_\theta = \{\vec\lambda : \cos\theta\, F(\vec\lambda)
+ \sin\theta\, G(\vec\lambda) = 0\}, \qquad \theta\in[0,\pi),
\label{eq:pencil}
\end{equation}
is a pencil. The base locus $\mathcal{B}$ of the pencil,
\begin{equation}
\mathcal{B} = \{\vec\lambda : F(\vec\lambda) = G(\vec\lambda) = 0\},
\label{eq:baselocus}
\end{equation}
is contained in every member; thus two distinct members of the pencil
intersect exactly on $\mathcal{B}$.

\begin{figure*}[t]
  \centering
  \begin{tabular}{ccc}
    \includegraphics[width=0.31\textwidth]{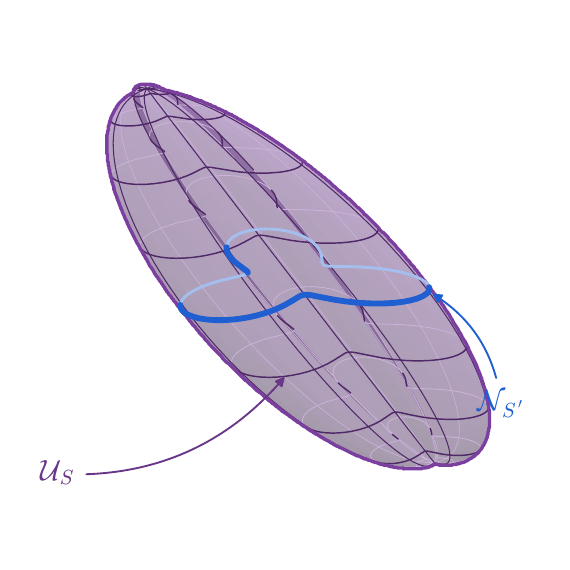} &
    \includegraphics[width=0.31\textwidth]{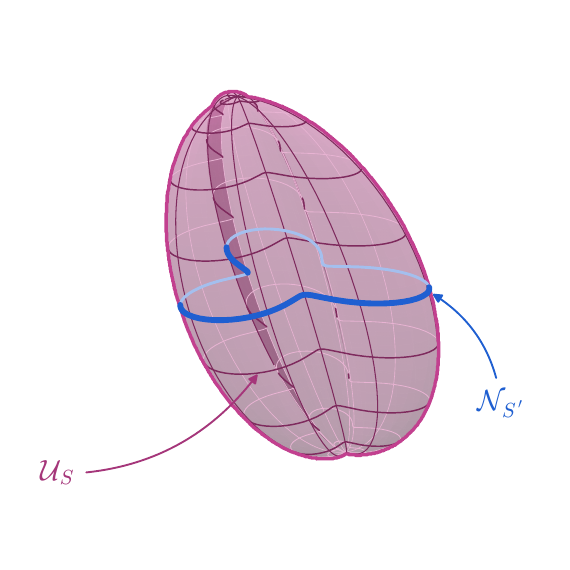} &
    \includegraphics[width=0.31\textwidth]{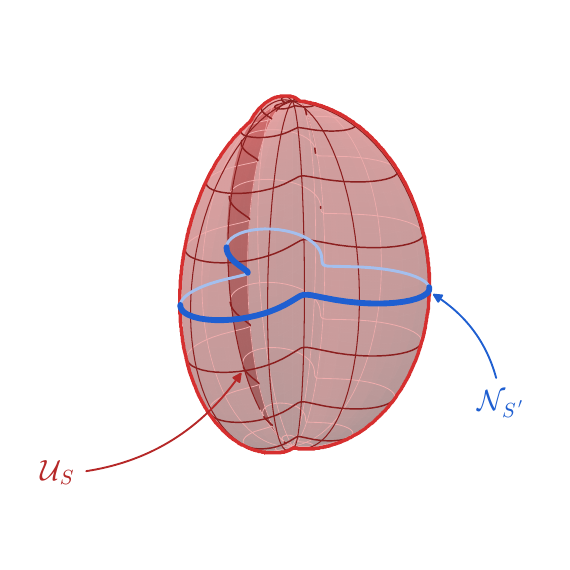} \\
    (a) & (b) & (c) \\[4pt]
    \includegraphics[width=0.31\textwidth]{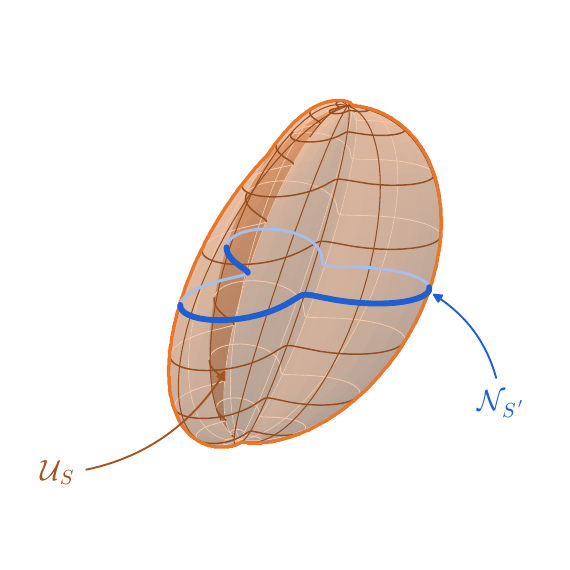} &
    \includegraphics[width=0.31\textwidth]{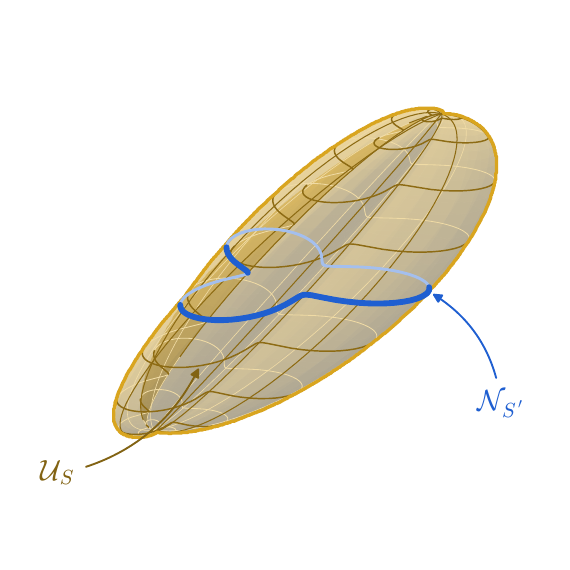} &
    \includegraphics[width=0.31\textwidth]{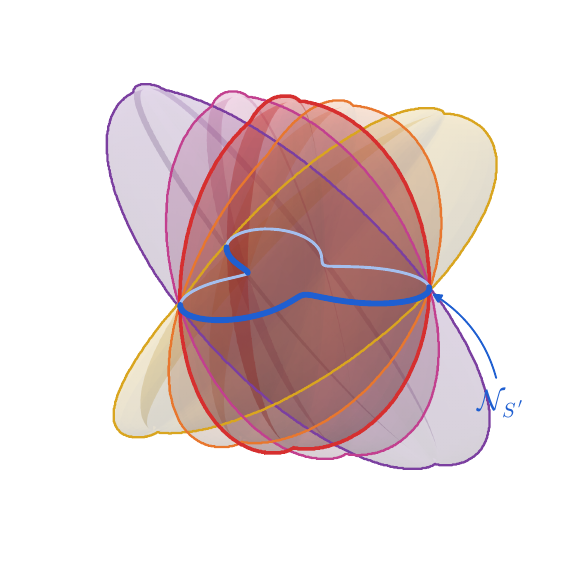} \\
    (d) & (e) & (f)
  \end{tabular}
  \caption{Illustrating the notion of pencilling in the \caseF{} case.
    Panels (a)--(e) show different ``cuts'' of $\US$ along different
    directions in $\PS$. $\NSp$ is the base locus of the pencil of
    unnecessary critical surfaces along different directions in $\PS$.}
  \label{fig:NPU_pencil}
\end{figure*}

To illustrate this, consider first the \caseF{} case. The $\US$ manifold is $n_S$-dimensional and
the $\NSp$ manifold is $n_{S'}$-dimensional. Starting from $\NSp$, there
are $n_S-n_{S'}$ directions in $\PS$ that will remain on the gapless
manifold. Picking two distinct directions, and calling the gapless
surfaces along those the analogues of $F$ and $G$ of Eq.~\eqref{eq:pencil} in the submanifold
$\US$, we see that $\US$ forms a multiparameter pencil with $\NSp$ as the
base locus (see Fig.~\ref{fig:NPU_pencil}).

\begin{figure*}[t]
  \centering
  \begin{tabular}{ccc}
    \includegraphics[width=0.31\textwidth]{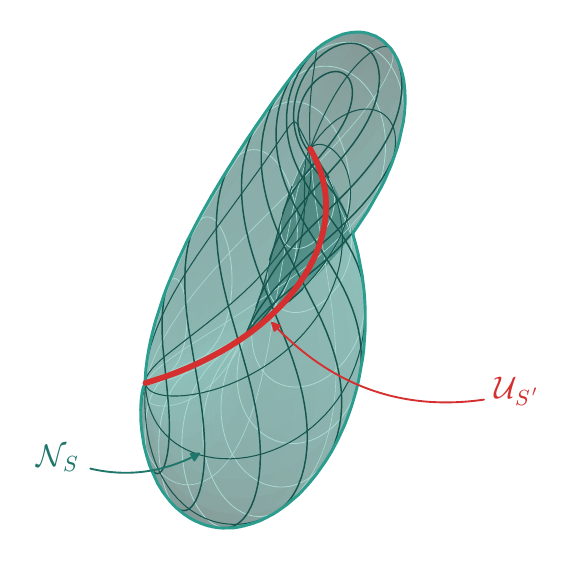} &
    \includegraphics[width=0.31\textwidth]{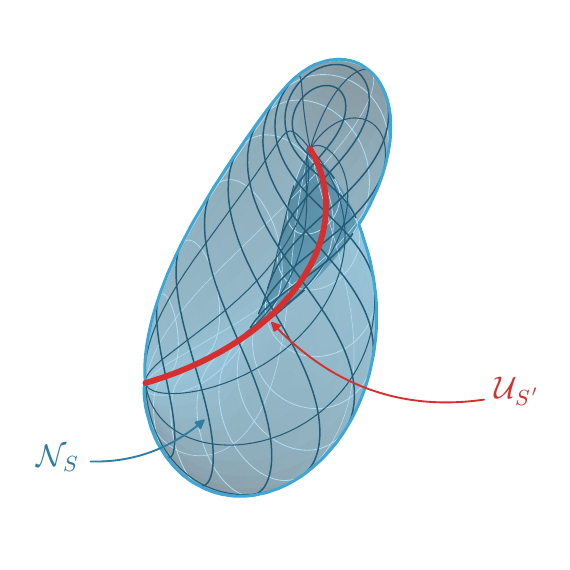} &
    \includegraphics[width=0.31\textwidth]{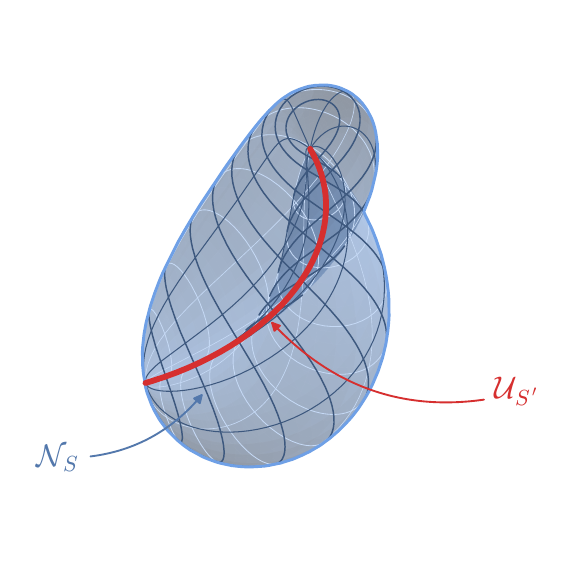} \\
    (a) & (b) & (c) \\[4pt]
    \includegraphics[width=0.31\textwidth]{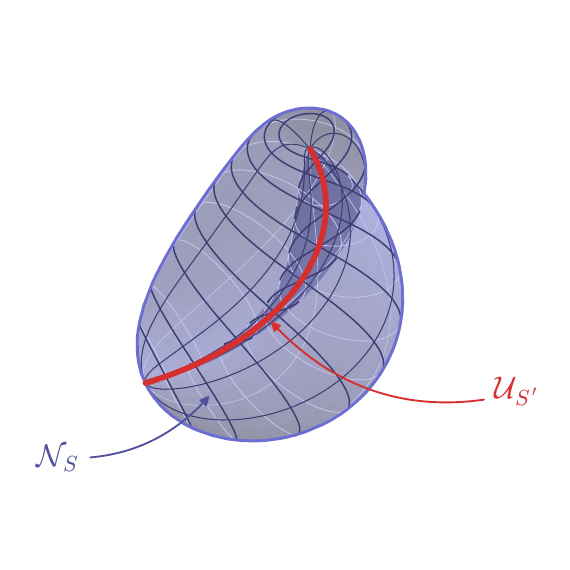} &
    \includegraphics[width=0.31\textwidth]{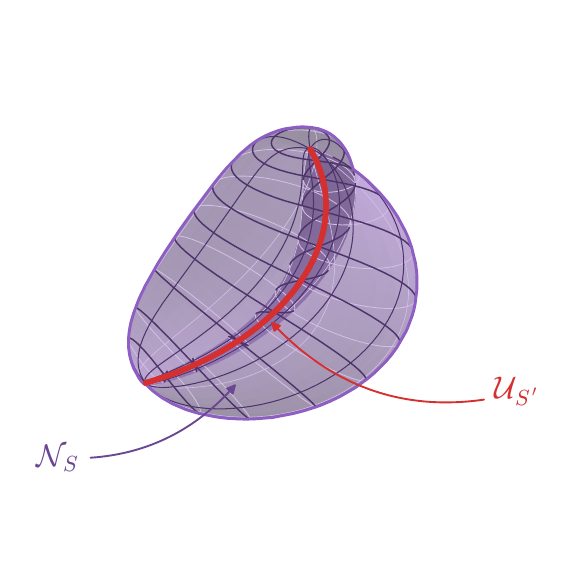} &
    \includegraphics[width=0.31\textwidth]{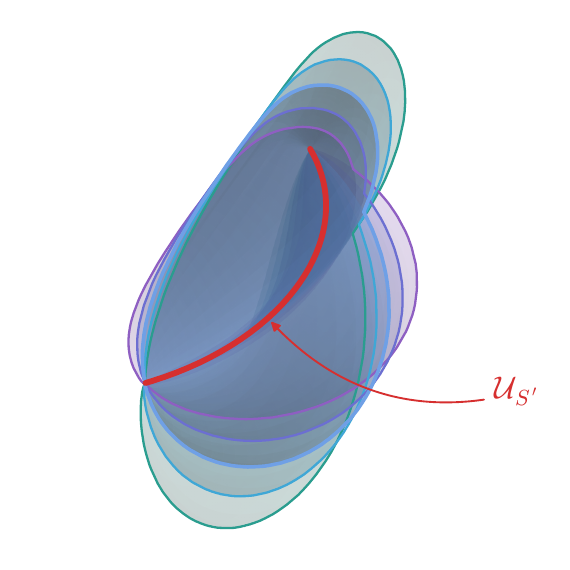} \\
    (d) & (e) & (f)
  \end{tabular}
  \caption{Illustrating the notion of pencilling in the \caseP{} case. The
    unnecessary critical manifold $\USp$ pinches the necessary critical
    surfaces in different directions of $\PS$. The pencil formed by the
    necessary critical surfaces has $\USp$ as the base locus.}
  \label{fig:UPN_pencil}
\end{figure*}

In the case of \caseP, the pencilling is even more vivid. Since
$n_{S'}<n_S$, moving into $\PS$ leaving $\PSp$, and staying on the
gapless manifold, can be accomplished along $n_S-n_{S'}$ directions.
Choosing two distinct directions gives $(n_{S'}+1)$-dimensional manifolds,
analogous to $F$ and $G$, and these form a pencil with $\USp$ as the base
locus (see Fig.~\ref{fig:UPN_pencil}).

The results above show a deep relationship between the necessary and
unnecessary critical points, in that either the necessary critical points
are the base locus of the unnecessary critical pencil, or vice versa, as
the case may be.

\begin{table*}[t]
\centering
\caption{Summary of the examples studied in this work. In each case, the
critical surfaces of the lower-symmetry class $S$ form a pencil whose base
locus lies in the parameter space of the higher-symmetry class $S'$.}
\label{tab:summary}
\begin{ruledtabular}
\begin{tabular}{c c c c l}
Case & $d$ & $S'\to S$ & System & Base locus \\
\hline
 & 0 & BDI $\to$ AIII & four-orbital quantum dot & BDI necessary critical surface \\
\caseF & 1 & DIII $\to$ D   & lattice Hamiltonian with 2 orbitals per site & DIII necessary critical surface \\
 & 2 & DIII $\to$ D   & square lattice (low-energy theory) & DIII necessary critical surface \\
\hline
 & 0 & DIII $\to$ D   & four-state quantum dot & DIII unnecessary critical point \\
\caseP & 1 & CI $\to$ AIII  & lattice Hamiltonian with 2 orbitals per site & CI unnecessary critical line \\
 & 2 & BDI $\to$ A    & $\pi$-flux model (low-energy theory) & BDI unnecessary critical point \\
 & & & & (surface of metallic region) \\
\end{tabular}
\end{ruledtabular}
\end{table*}


In the rest of the article, we discuss the phase diagrams of systems in 0, 1, and 2 dimensions in support of the propositions stated above. In $d=0$ and $d=1$, we consider lattice systems where each site hosts $N$ fermionic orbitals, with $N = 2$ or $4$. In $d=2$, we work with the low-energy (Dirac) theories of lattice models, described by four-component fermion fields $\psi(\mbf x)$. In both cases, the symmetries act on the fermion operators as $N\times N$ matrices.
Following Ref.~\cite{Agarwala2017AnnPhys}, we write the transformation of the creation operators for the fermionic orbitals at lattice site $I$ as
\begin{align}\label{eq:general_symmetry_conditions}
 &\mcl{T}\Psi^\dagger_I\mcl{T}^{-1} = \Psi^\dagger_I \mathbf{U_T} ,\\
 &\mcl{C}\Psi^\dagger_I\mcl{C}^{-1} = \Psi^T_I \mathbf{U_C^*},\\
 &\mcl{S}\Psi^\dagger_I\mcl{S}^{-1} = \Psi^T_I \mathbf{U_S^*},
\end{align}
where $\Psi_I^\dagger$ is the $N$-component creation operator at the site $I$, and $\mathbf{U_T}, \mbf{U_C}, \mbf{U_S}$ are $N\times N$ unitary matrices that depend on how the symmetries are implemented on the system under consideration. For the continuum theories in $d=2$, the same relations hold with $\Psi^\dagger_I$ replaced by $\psi^\dagger(\mathbf x)$ and $N=4$. With these, the invariance of a second quantized Hamiltonian, $\mcl H$, under the action of $\mcl T, \mcl C, \mcl S$ symmetries can be expressed as
\begin{align}
        &\mcl T \mcl H \mcl T^{-1} = \mcl H,\\
        &\mcl C \mcl H \mcl C^{-1} = \mcl H,\\
        &\mcl S \mcl H \mcl S^{-1} = \mcl H,
\end{align}
where $\mcl T$ and $\mcl S$ are antilinear, while $\mcl C$ is linear.

The form of a most general non-interacting second quantized Hamiltonian on a lattice is
\begin{align}
    \mcl H = \sum_{I,J} \Psi^\dagger_I H_{IJ} \Psi_J + h.c.,
\end{align}
where $H_{IJ}$ is an $N\times N$ matrix. The symmetry conditions in Eqs.~\eqref{eq:general_symmetry_conditions}, when applied to this Hamiltonian, can be rewritten as
\begin{align}
    & \mathbf{U_T} H_{IJ}^* \mathbf{U_T}^\dagger = H_{IJ},\\
    & \mathbf{U_C} H_{IJ}^T \mathbf{U_C}^\dagger = -H_{IJ}^\dagger,\\
    & \mathbf{U_S} H_{IJ} \mathbf{U_T}^\dagger = -H_{IJ}.
\end{align}
We present the examples in Secs.~\ref{sec:UNP} and \ref{sec:NPU} that support Propositions~1 and 2, respectively.

\section{\caseF}\label{sec:UNP}

\subsection{Example 1: 0-dimensional system with $S' = \BDI$ and $S = \AIII$}\label{sec:UNP-0D}
We now illustrate an example in $d = 0$, in favor of Proposition~1. Here the symmetry class $S' = \BDI$ contains necessary critical points and the lower-symmetry class $S = \AIII$ contains UQCPs. Specifically, we take a quantum dot with four single particle states. The 4-component creation operator for these states is $\Psi^\dagger \equiv (c_1^\dagger, c_2^\dagger, c_3^\dagger, c_4^\dagger)$, where $c_i^\dagger$ is the creation operator for the $i$'th state. The actions of the $\mcl T, \mcl C$ and $\mcl S$ symmetries on this operator are shown in Eq.~\eqref{eq:general_symmetry_conditions}, where the $\mbf{U_T}, \mbf{U_C},\mbf{U_S}$ matrices are given by
\begin{align}
    &\mbf{U_T} = \Gamma_{00},\\
    &\mbf{U_C} = \Gamma_{30},\\
    &\mbf{U_S} = \Gamma_{30}.
\end{align}
\added{Here $\Gamma_{ij} = \sigma_i\otimes\sigma_j$, and $\sigma_i$ are the standard Pauli matrices, with $i = 0,1,2,3$.}
We take the system to be at half filling, i.e., the number of fermions in the system is two. The generic form of an AIII-symmetric single-particle Hamiltonian for such a system is
\begin{align}\label{eq:UPN_0d_AIII_Hamiltonian}
    \mcl H_\text{AIII} = \mcl H_\text{BDI} + \mcl H',
\end{align}
where $\mcl H_\text{BDI}$ is the part of the Hamiltonian which has BDI(1,1,1) symmetry and the $\mcl H'$ part of the Hamiltonian is only symmetric under $\mcl S$. Within the set-up defined above, the most general form of $\mcl H_\text{BDI}$ and $\mcl H'$ can be written as
\begin{align}
    \label{eq:UPN_0d_BDI_Hamiltonian}
    \mcl H_\text{BDI} & = \Psi^\dagger \big(h_{10} \Gamma_{10} + h_{22} \Gamma_{22} \nonumber\\
    &\qquad + h_{11}\Gamma_{11} + h_{13}\Gamma_{13}\big) \Psi, \\
    \label{eq:UPN_0d_Hprime_Hamiltonian}
    \mcl H' & = \Psi^\dagger \big( h'_{20}\Gamma_{20} + h'_{12}\Gamma_{12} \nonumber\\
    &\qquad + h'_{23}\Gamma_{23}+ h'_{21}\Gamma_{21}\big) \Psi,
\end{align}
where $\vec h \equiv (h_{10}, h_{22}, h_{11}, h_{13})\in \mathbb R^4$, $\vec h' \equiv (h_{20}', h_{12}', h_{23}', h_{21}')\in \mathbb R^4$ are the parameters of the Hamiltonian.
\added{The four matrices in $\mcl H_\text{BDI}$ are real and anticommute with $\Gamma_{30}$, so $\mcl H_\text{BDI}$ is invariant under $\mcl T$, $\mcl C$ and $\mcl S$. The four matrices in $\mcl H'$ are imaginary and also anticommute with $\Gamma_{30}$, so $\mcl H'$ preserves $\mcl S$ but breaks $\mcl T$ and $\mcl C$.}

Since the system is at half filling, it is gapped when the ground state is non-degenerate and is gapless when the ground state becomes degenerate. Writing $\mcl H_\mathrm{AIII}$ in the form
\begin{align}
    \mcl H_\text{AIII} = \Psi^\dagger \begin{pmatrix}
        0&A\\A^\dagger & 0
    \end{pmatrix}\Psi,
\end{align}
\added{which is possible because every term anticommutes with $\Gamma_{30} = \mathrm{diag}(1,1,-1,-1)$,}
we can state the condition for gaplessness as
\begin{align}\label{eq:0D_UPN_general_eq_for_gaplessness}
    \text{det}~A = a_+a_-  - b_+b_- = 0 .
\end{align}
The complex variables $a_\pm, b_\pm$ are defined below. \added{The single-particle spectrum is $\pm s_1,\pm s_2$, where $s_{1,2}\geq0$ are the singular values of $A$. At half filling the two negative levels are occupied, so the ground state is degenerate if and only if there is a zero mode. Since $\det\begin{pmatrix}0&A\\A^\dagger&0\end{pmatrix} = |\det A|^2$, this happens if and only if $\det A = 0$.}
Here $A$ is a $2\times 2$ complex matrix of the form
\begin{align}
    &A = a_0\sigma_0  + a_x\sigma_x + a_y\sigma_y + a_z\sigma_z,
\end{align}
and
\begin{align}
    & a_\pm = a_0 \mp a_y,\\
    & b_\pm = a_x \pm i a_z,
\end{align}
with
\begin{align}
    &a_0 = h_{10}-ih'_{20},\\
    &a_x = h_{11} - ih'_{21},\\
    &a_y = h'_{12} - i h_{22},\\
    &a_z = h_{13} -i h'_{23}.
\end{align}
\added{With these definitions, $\det A = a_0^2 - a_x^2 - a_y^2 - a_z^2 = (a_0-a_y)(a_0+a_y)-(a_x+ia_z)(a_x-ia_z) = a_+a_- - b_+b_-$.}
Thus we see that the condition for gaplessness is a homogeneous equation in the Hamiltonian parameters. Thus, it suffices to study the gapless surfaces in the presence of the constraint
\begin{align}
    |\vec h|^2 + |\vec h'|^2 = 1.
\end{align}
This defines a 7-sphere ($S^7$). With this, we now define the parameter space for the $S = \mathrm{AIII}$ symmetry class as
\begin{align}
    &P_\mathrm{AIII}\nonumber\\
    & = \{(\vec h, \vec h')\in \mathbb R^4\times \mathbb R^4 ~\mathrm{s.t.}~ |\vec h|^2 + |\vec h'|^2 = 1\},\nonumber\\
    & = \{(a_+, a_-, b_+, b_-)\in \mathbb C^4 ~\mathrm{s.t.}~ \nonumber\\
    &\qquad |a_+|^2 + |a_-|^2 + |b_+|^2+ |b_-|^2 = 2\},\nonumber\\
    & = S^7.
\end{align}
\added{Here we used $|a_+|^2+|a_-|^2+|b_+|^2+|b_-|^2 = 2\left(|\vec h|^2+|\vec h'|^2\right)$.}
The parameter space, $P_\mathrm{BDI}$, for the symmetry class $S' = \mathrm{BDI}$ is a subspace of $P_\AIII$ where $\vec h' = 0$. Thus,
\begin{align}
    P_\BDI & = P_\AIII \cap \{(\vec h, \vec h')\in \mathbb R^4\times \mathbb R^4 ~\mathrm{s.t.}~ \vec h' = 0\},\nonumber\\
    & = S^3.
\end{align}

\subsubsection{The necessary critical manifold $\mcl N_\BDI$ of $P_\BDI$}
\begin{figure}
        \centering
        \includegraphics[width=0.85\linewidth]{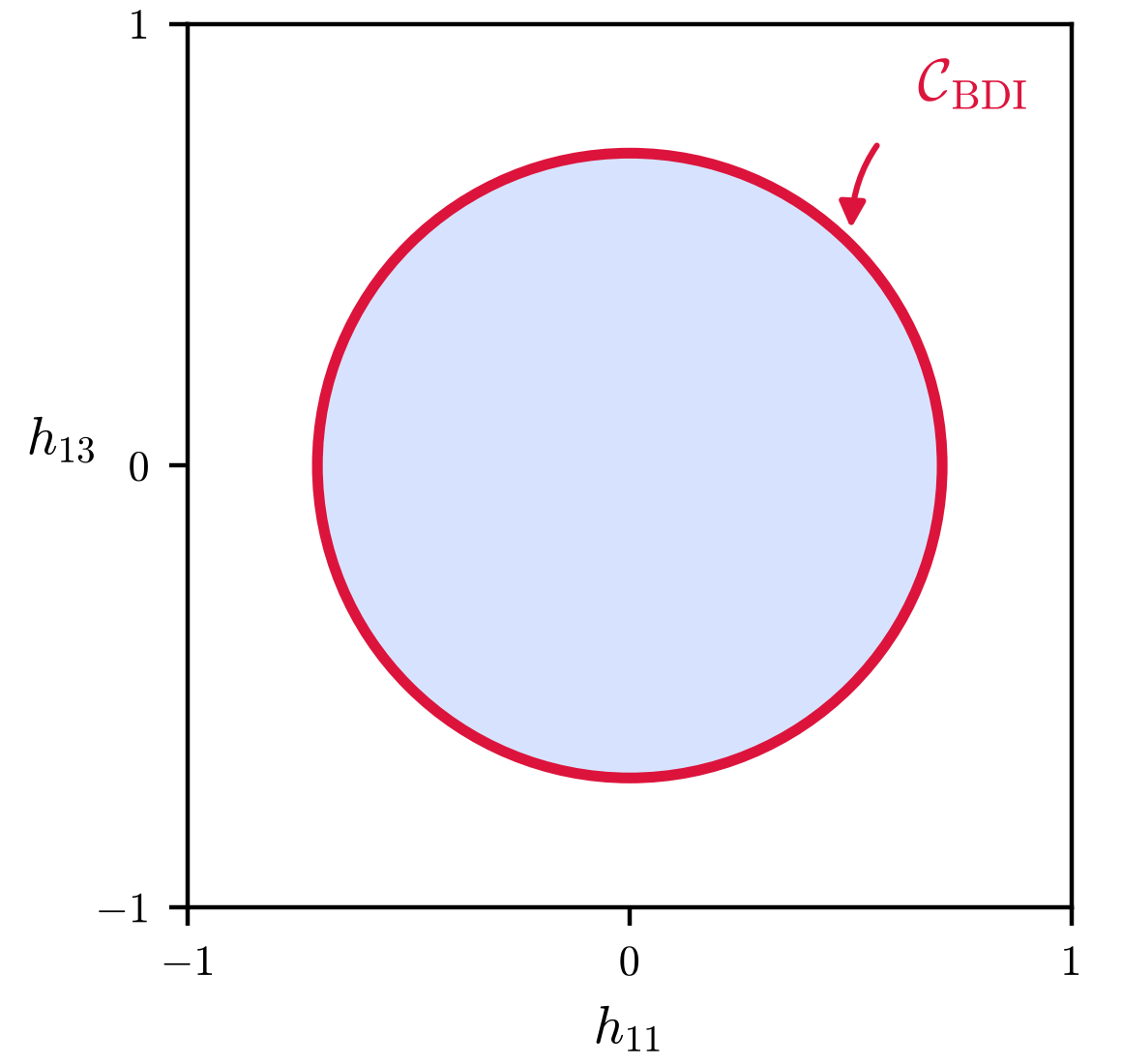}
        \caption{Section of the critical surface $\mcl N_\BDI$ in the $h_{11},h_{13}$ plane\added{, at $\theta_1 = 0$, i.e., $h_{22} = 0$ and $h_{10} = \sqrt{1-h_{11}^2-h_{13}^2}$}. The inside and outside regions of the red circle shown are the two phases of the BDI Hamiltonian and the red circle shows the critical surface\added{, $h_{11}^2+h_{13}^2 = \frac12$}.}
        \label{fig:0D_UPN_BDI_critical_circle}
    \end{figure}

The critical surface of $P_\BDI$, obtained by putting $\vec h' = 0$ in Eq.~\eqref{eq:0D_UPN_general_eq_for_gaplessness}, is
\begin{align}\label{eq:UPN_0d_NSprime}
    h_{10}^2 + h_{22}^2 = h_{11}^2 + h_{13}^2 = \frac{1}{2}.
\end{align}
Thus, $\mcl N_\BDI$ is the Clifford 2-torus that divides $P_\BDI(\cong S^3)$ into two disconnected parts, which represent two distinct phases of the BDI system. Thus, the necessary critical surface of $P_\BDI$ is
\begin{align}
    \mcl N_\BDI = \mathbb T^2.
\end{align}
One such circle of the Clifford torus given by
\begin{align}
    \mcl C_\BDI = \{\,h_{11}^2+h_{13}^2=1,\ h_{10}=1,\ h_{22}=0\} \subset \mcl N_\BDI
    \label{eq:0D_pencil_base_circle}
\end{align}
is shown in Fig.~\ref{fig:0D_UPN_BDI_critical_circle} in the $(h_{11}, h_{13})$ plane.
We can set up coordinates on the Clifford torus by re-parametrizing the $h_{ij}$ variables as
\begin{align}
    &h_{10}, h_{22} = \Delta_1 \cos \theta_1, \Delta_1 \sin  \theta_1,\\
    &h_{11}, h_{13} = \Delta_2 \cos \theta_2, \Delta_2 \sin  \theta_2,\\
    &\Delta_1,\Delta_2 = \Delta \cos \theta, \Delta \sin \theta,
\end{align}
where $\Delta\geq 0$, $\theta_1,\theta_2\in[0,2\pi)$ and $\theta\in[0,\frac{\pi}{2}]$. Thus, the $P_\BDI$ manifold corresponds to $\Delta = 1$ and the three angles $(\theta_1,\theta_2,\theta)$ are coordinates on $P_\BDI$. The $\mcl N_\BDI$ critical surface is then the $\theta = \frac{\pi}{4}$ surface and the two angular directions $\theta_1,\theta_2$ correspond to the Clifford torus. In terms of the complex variables $a_\pm, b_\pm$, the $\mcl N_\BDI$ surface can now be written as
\begin{align}\label{eq:BDI_torus_in_complex_coordinates}
    \mcl N_\BDI = \Big\{&\frac{1}{\sqrt{2}}(e^{i\theta_1}, e^{-i\theta_1}, e^{i\theta_2}, e^{-i\theta_2}) \nonumber\\
    &\mathrm{~s.t.}~\theta_1,\theta_2\in[0,2\pi)\Big\}.
\end{align}
\added{This follows because, at $\vec h' = 0$, $a_\pm = \Delta_1 e^{\pm i\theta_1}$ and $b_\pm = \Delta_2 e^{\pm i\theta_2}$, with $\Delta_1 = \Delta_2 = 1/\sqrt2$ on $\mcl N_\BDI$.}

\subsubsection{Critical surface of $P_\AIII$}
The critical surface in $P_\AIII$ is (Eq.~\eqref{eq:0D_UPN_general_eq_for_gaplessness})
\begin{align}
    &\mcl U_\AIII\nonumber\\
    & = P_\AIII \cap \{(a_+,a_-,b_+,b_-)\in \mathbb C^4 ~\mathrm{s.t.} \nonumber\\
    & \qquad \qquad a_+a_- - b_+b_- = 0\}\nonumber\\
    & = \{(a_+,a_-,b_+,b_-)\in \mathbb C^4  \mathrm{~s.t.~} a_+a_- - b_+b_- = 0\nonumber\\
    &\qquad \qquad \mathrm{and~} |a_+|^2 + |a_-|^2 + |b_+|^2 + |b_-|^2 = 2 \}.
\end{align}
As the $a_\pm, b_\pm$ coefficients are complex, $\mcl U_\AIII$ is a co-dimension-2 surface in $P_\AIII$, and hence its points are unnecessary critical points. The geometric structure of this surface can be made very clear by writing Eq.~\eqref{eq:0D_UPN_general_eq_for_gaplessness} on $P_\AIII$ as
\begin{align}
    |\vec x|^2 = |\vec y|^2 = \frac{1}{2} ,~~\vec x \cdot \vec y = 0,
\end{align}
where $\vec x \equiv (h_{10}, h_{22}, h'_{21}, h'_{23})$ and $\vec y \equiv (-h'_{20}, h'_{12}, h_{11}, h_{13})$. \added{This follows from $\det A = |\vec x|^2-|\vec y|^2+2i\,\vec x\cdot\vec y$, together with $|\vec x|^2+|\vec y|^2 = |\vec h|^2+|\vec h'|^2 = 1$.} Thus, $\vec x$ lives on an $S^3$ and $\vec y$ can be thought of as a tangent vector of length $\frac{1}{\sqrt{2}}$ on $S^3$. Thus, $\mcl U_\AIII \cong S^3\times S^2$ is the unit tangent bundle over $S^3$. \added{The unit tangent bundle of $S^3$ is trivial because $S^3$, the group of unit quaternions, is parallelizable. Equivalently, $\mcl U_\AIII$ is the Stiefel manifold $V_2(\mathbb R^4)$ of orthonormal 2-frames $(\sqrt2\,\vec x,\sqrt2\,\vec y)$ in $\mathbb R^4$.}

Although the unnecessary critical surface $\mcl U_\AIII$ does not separate $P_\AIII$ into disjoint parts, it necessitates the existence of nontrivial families of gapped Hamiltonians in $P_\AIII$. This is reflected in the fact that $\Pi_1(P_\AIII \backslash \mcl U_\AIII)\neq 0$. Thus, there are non-contractible loops in $P_\AIII$ surrounding the points of $\mcl U_\AIII$. These loops are classified by a winding number. Such a loop around the critical points of $\mcl N_\BDI$ is shown in Fig.~\ref{fig:0D_BDI_loop}. The winding number around the loop is one (see Appendix~\ref{appen:winding_number_0d_UPN}).
\begin{figure}
    \centering
    \includegraphics[width=\linewidth]{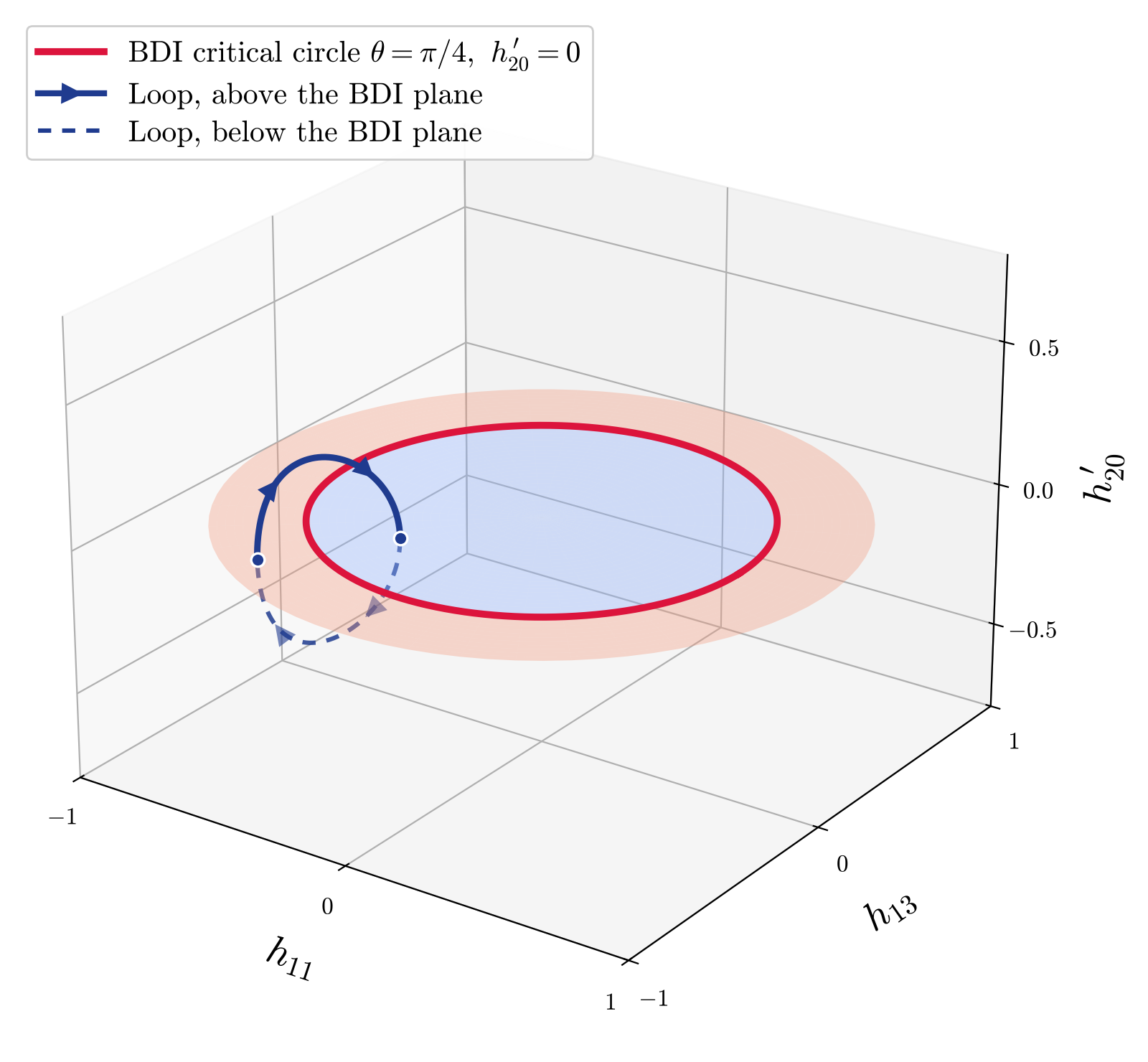}
    \caption{Critical points in $(h_{11},h_{13}, h'_{20})$ space for the $\theta_1 = 0$ case\added{, with $(h_{11},h_{13}) = \sin\theta(\cos\theta_2,\sin\theta_2)$}. The red circle is the necessary critical manifold of the BDI plane, which is diabolical in the AIII parameter space. The blue line shows the non-contractible loop around the critical line.}
    \label{fig:0D_BDI_loop}
\end{figure}

\subsubsection{Foliation}
We now argue that $\mcl U_\AIII$ is foliated by 2-tori, and that $\mcl N_\BDI$ is a leaf of $\mcl U_\AIII$ (for the notion of a foliation and a leaf, see Ref.~\cite{CamachoLinsNeto1985}). For that, we define the action of a $\mathrm{U}(1)\times\mathrm{U}(1)$ group on $\mcl U_\AIII$. Let $(\alpha, \beta)$ be the angles parametrizing the $\mathrm{U}(1)\times\mathrm{U}(1)$ group. We define its action on $\mcl U_\AIII$ as
\begin{align}
        (\alpha, \beta) \cdot (a_+,a_-,b_+,b_-) & = (a_+e^{i\alpha},a_-e^{-i\alpha}, \nonumber\\
        &\qquad b_+e^{i\beta},b_-e^{-i\beta}).
    \end{align}
\added{This action leaves $a_+a_-$, $b_+b_-$ and all the moduli $|a_\pm|$, $|b_\pm|$ unchanged, so it maps $\mcl U_\AIII$ to itself.}
We see that under this action, the $\mcl N_\BDI$ torus (Eq.~\eqref{eq:BDI_torus_in_complex_coordinates}) is invariant. Also, the action of this on any generic point of the manifold is free. Hence, the orbit of a generic point on $\mcl U_\AIII$ is a 2-torus. Thus, we conclude that the critical manifold is foliated by 2-tori and $\mcl N_\BDI$ is a leaf of that foliation. \added{Indeed, $\mcl N_\BDI$ is a single orbit: the orbit of $\frac{1}{\sqrt2}(1,1,1,1)$.}

Interestingly, this foliation is singular at some places on $\mcl U_\AIII$. Specifically, the orbits under the action of the $\mathrm{U}(1)\times\mathrm{U}(1)$ group of the points where $a_+ = a_- = 0$ or $b_+ = b_- = 0$ are circles. There are only four circles in $\mcl U_\AIII$ given by the orbits of $(\sqrt{2},0,0,0)$, $(0,\sqrt{2},0,0)$, $(0,0,\sqrt{2},0)$ and $(0,0,0,\sqrt{2})$.
\added{The space of leaves, $\mcl U_\AIII/(\mathrm U(1)\times\mathrm U(1))$, is homeomorphic to $S^3$. It is parametrized by the invariants $d_1 = |a_+|^2-|a_-|^2$, $d_2 = |b_+|^2-|b_-|^2$ and $w = a_+a_- = b_+b_-$, subject to $\sqrt{d_1^2+4|w|^2}+\sqrt{d_2^2+4|w|^2} = 2$. In it, $\mcl N_\BDI$ is the point $(d_1,d_2,w) = (0,0,\frac12)$, and the four singular circles are the four points $(\pm2,0,0)$ and $(0,\pm2,0)$.}

The action of the $\mathrm{U}(1)\times\mathrm{U}(1)$ group (and hence the foliation) can be made apparent by defining the following coordinates
    \begin{align}
    &h_{20}', h_{12}' = \Delta'_1 \cos \phi_1, \Delta'_1 \sin  \phi_1,\nonumber\\
    &h_{23}', h_{21}' = \Delta'_2 \cos \phi_2, \Delta'_2 \sin  \phi_2,\nonumber\\
    &\Delta_1',\Delta_2' = \Delta' \cos \phi, \Delta' \sin \phi.
\end{align}
Then we can write
\begin{align}
    &a_\pm  = \Delta_1 e^{\pm i \theta_1} - i \Delta_1' e^{\mp i \phi_1},\\
    &b_\pm = \Delta_2 e^{\pm i \theta_2}  \pm \Delta_2' e^{\mp i\phi_2}.
\end{align}
With this definition, the action of an element $(\alpha, \beta)$ of the $\mathrm{U}(1)\times\mathrm{U}(1)$ group on $\mcl U_\AIII$ is
\begin{align}
    &(\Delta_1,\Delta_2,\Delta_1',\Delta_2') \to (\Delta_1, \Delta_2, \Delta_1',\Delta_2'),\\
    &(\theta_1,\phi_1,\theta_2,\phi_2) \nonumber\\
    &\quad \to (\theta_1+\alpha, \phi_1-\alpha, \theta_2+\beta, \phi_2-\beta).
\end{align}
Thus, the $\mathrm{U}(1)\times\mathrm{U}(1)$ group simultaneously rotates the angular coordinates of $\mcl U_\AIII$.
\added{In these coordinates the criticality conditions read
\begin{align}
    &\Delta^2\cos2\theta = \Delta'^2\cos2\phi, \label{eq:0D_crit_angles1}\\
    &\Delta\Delta'\big[\cos\theta\cos\phi\cos(\theta_1+\phi_1) \nonumber\\
    &\qquad - \sin\theta\sin\phi\sin(\theta_2+\phi_2)\big] = 0, \label{eq:0D_crit_angles2}
\end{align}
which depend on the angles only through $\theta_1+\phi_1$ and $\theta_2+\phi_2$. This makes the invariance under the action explicit.}

\subsubsection{Pencil viewpoint}
A complementary view on the foliation picture is obtained from viewing the critical
surface as a pencil. Since Eqs.~\eqref{eq:0D_crit_angles1} and
\eqref{eq:0D_crit_angles2} are homogeneous, we may fix one BDI amplitude instead of
normalizing to $S^7$. Here we fix $\Delta_1=1$, together with $\theta_1=0$ and
$\phi_1=\pi/2$. This picks out the circle $\mcl C_\BDI \subset \mcl N_\BDI$, which lies in the $(h_{11},h_{13})$ plane (shown in Fig.~\ref{fig:0D_UPN_BDI_critical_circle}) and is parametrized by
$\theta_2$. Since $\cos(\theta_1+\phi_1)=0$, Eq.~\eqref{eq:0D_crit_angles2} reduces to
$\sin\phi\,\sin(\theta_2+\phi_2)=0$. For $0<\phi\leq\pi/2$ it is solved by
\begin{align}
    \phi_2 = -\theta_2 ,
    \label{eq:0D_pencil_phi2}
\end{align}
while Eq.~\eqref{eq:0D_crit_angles1} fixes the other BDI amplitude:
\begin{align}
    \Delta_2^2 + \Delta'^2\cos2\phi = 1 .
    \label{eq:0D_pencil_quadric}
\end{align}
Thus, for each value of $\phi$, the section of $\mcl U_\AIII$ in the
$(h_{11},h_{13},\Delta')$ space is a two-dimensional critical surface, parametrized
by $(\theta_2,\Delta')$. As $\Delta'\to0$, Eq.~\eqref{eq:0D_pencil_quadric} gives
$\Delta_2\to1$, so each of these surfaces continuously approaches the whole circle
$\mcl C_\BDI$. Thus, such critical surfaces form a pencil, where each member of the
pencil is labeled by $\phi$. All the members end on $\mcl C_\BDI$ as $\Delta'\to0$.
Thus, $\mcl C_\BDI$ forms the base locus of the pencil. Different members leave
$\mcl C_\BDI$ in different ways. In the $(\Delta_2,\Delta')$ plane,
Eq.~\eqref{eq:0D_pencil_quadric} describes a hyperbola for $\phi>\pi/4$ (the surface
flares outward), a straight line for $\phi=\pi/4$ (a cylinder), and an ellipse for
$\phi<\pi/4$ (the surface closes inward).

The pencil is tied directly to the foliation. By Eq.~\eqref{eq:0D_pencil_phi2}, the
angle $\phi_2$ rotates opposite to $\theta_2$, keeping $\theta_2+\phi_2$ fixed. This is
exactly the second factor $\mathrm U(1)_\beta$ of the $\mathrm U(1)\times\mathrm U(1)$
action. Each member of the pencil is therefore swept out by the $\mathrm U(1)_\beta$
action from a single curve at $\theta_2=0$, and the base locus $\mcl C_\BDI$ is itself a
$\mathrm U(1)_\beta$ orbit. Members with different $\phi$ correspond to different
Hamiltonians, since $\phi$ sets the ratio $\Delta'_2/\Delta'_1=\tan\phi$.

\begin{figure}[!t]
    \centering
    \includegraphics[width=\linewidth]{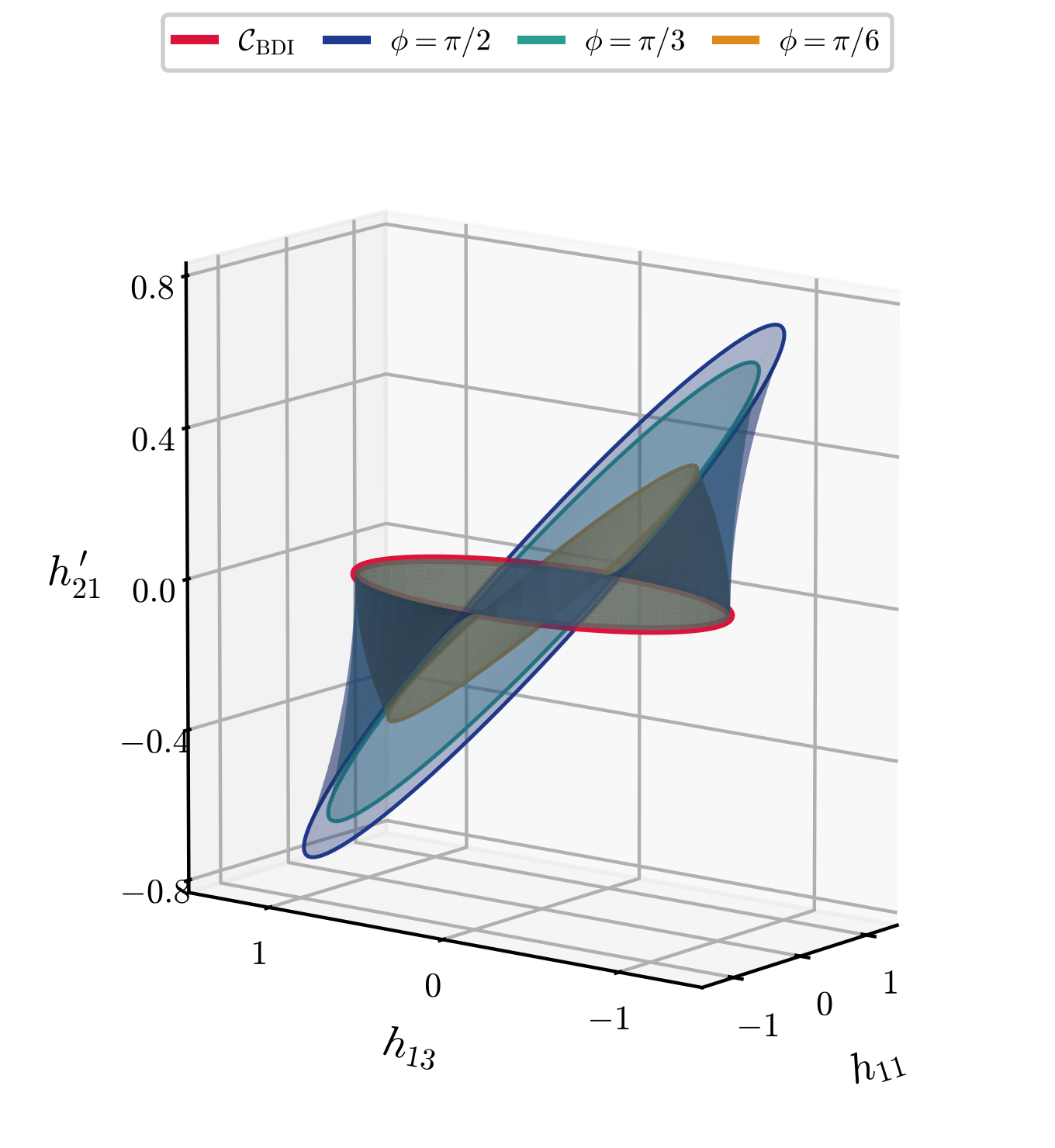}
    \caption{Pencil of the critical surfaces of AIII. The red circle in the horizontal
    plane is the BDI critical circle $\mcl C_\BDI$ (
    Eq.~\eqref{eq:0D_pencil_base_circle}) in the $(h_{11},h_{13})$ plane, for
    $\Delta_1=1$, $\theta_1=0$ and $\phi_1=\pi/2$. The three surfaces are members of the
    pencil with $\phi=\pi/2,\ \pi/3,\ \pi/6$ and $0\leq\Delta'\leq0.8$
    [Eqs.~\eqref{eq:0D_pencil_phi2} and \eqref{eq:0D_pencil_quadric}], drawn in the
    $(h_{11},h_{13},h'_{21})$ space. Each is swept out by the $\mathrm U(1)_\beta$
    action, and all of them fall on $\mcl C_\BDI$ as $\Delta'\to0$, making a
    pencil-like structure.}
    \label{fig:0D_UPN_pencil}
\end{figure}

In Fig.~\ref{fig:0D_UPN_pencil}, we show the pencil picture in the
$(h_{11},h_{13},h'_{21})$ space, in which
\begin{align}
    (h_{11},h_{13},h'_{21}) = \left(\Delta_2\cos\theta_2,\ \Delta_2\sin\theta_2,\
        -\Delta'\sin\phi\,\sin\theta_2\right).
    \label{eq:0D_pencil_coords}
\end{align}
This is a projection along $h'_{23}=\Delta'\sin\phi\cos\theta_2$. For $\phi\neq\pi/4$ it
is one-to-one, since $\Delta_2$ fixes $\Delta'$ through
Eq.~\eqref{eq:0D_pencil_quadric}. We see that, in this case, the BDI critical manifold
is a circle in the $(h_{11},h_{13})$ plane. Different members of the pencil are
different surfaces, yet all of them fall on this circle.

\subsection{Example 2: 1-dimensional system with $S' = \DIII$ and $S = \D$}\label{sec:UNP-1D}
We next consider another example in favor of Proposition~1 with $S' = \mathrm{DIII}$ and $S = \mathrm{D}$, i.e., the high-symmetry class is DIII and the low-symmetry class is D. We realize it on a one-dimensional lattice system where there are two fermionic states at each site. The creation operator $\Psi^\dagger_I$ for the two orbitals at site $I$ transforms under $\mcl T$, $\mcl C$, $\mcl S$ as stated in Eq.~\eqref{eq:general_symmetry_conditions}. The symmetry matrices are given by
\begin{align}
	\mathbf U_T = i\sigma_2,\qquad \mathbf U_C = \sigma_1,\qquad \mathbf U_S = \sigma_3 .
	\label{eq:sym_matrices}
\end{align}
The most general Hamiltonian with D symmetry can now be written as
\begin{align}
	\mcl H_\D = \mcl H_\mathrm{DIII}+\mcl H',
\end{align}
where $\mcl H_\mathrm{DIII}$ is the part of the Hamiltonian which is symmetric under $\mcl T$, $\mcl C$ and $\mcl S$, while $\mcl H'$ is symmetric only under $\mcl C$.

\begin{figure}[!t]
    \centering
    \includegraphics[width=\columnwidth]{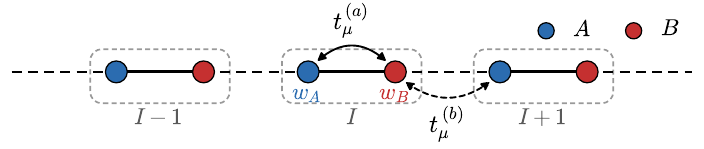}
    \caption{One-dimensional lattice with $A$ and $B$ sublattices marked. The $t_i^{(a)}, t_i^{(b)}$, for $i = 0,1,2,3$ are hopping amplitudes on the two types of bonds on this lattice.}
    \label{fig:1d_lattice_DIII}
\end{figure}

The most general form of $\mcl H_\mathrm{DIII}$ with nearest-neighbor hopping and with lattice translation symmetry by two lattice units is
\begin{align}
	\mcl H_\text{DIII} = & \sum_{I} \Psi^\dagger_{I,A}(it_1^{(a)}\sigma_1+it_2^{(a)}\sigma_2)\Psi_{I,B} \nonumber\\
 & + \Psi^\dagger_{I+1,A}(it_1^{(b)}\sigma_1 + it_2^{(b)}\sigma_2)\Psi_{I,B} + h.c.
	\label{eq:H_DIII}
\end{align}
and
\begin{align}
	\mcl H' = &  \sum_{I} \left[\Psi^\dagger_{I,A}(it_0^{(a)}\sigma_0+t_3^{(a)}\sigma_3)\Psi_{I,B} \right. \nonumber\\
  &\left. + \Psi^\dagger_{I+1,A}(it_0^{(b)}\sigma_0+t_3^{(b)}\sigma_3)\Psi_{I,B} + h.c. \right] \nonumber\\
 &\qquad + \sum_I \left[w_{A} \Psi^\dagger_{I,A} \sigma_3\Psi_{I,A} + w_{B} \Psi^\dagger_{I,B} \sigma_3\Psi_{I,B} \right].
	\label{eq:H_prime}
\end{align}
The hopping structure is illustrated in Fig.~\ref{fig:1d_lattice_DIII}.
The parameter space for the DIII-symmetric system is thus
\begin{align}
	P_\mathrm{DIII} = \big\{(t_1^{(a)},t_2^{(a)},t_1^{(b)},t_2^{(b)})\in\mathbb R^4\big\},
\end{align}
and that of $\mcl H_\D$ is
\begin{align}
	P_\D = \big\{\added{(t_1^{(a)},t_2^{(a)},t_3^{(a)},t_0^{(a)},t_1^{(b)},t_2^{(b)},t_3^{(b)},t_0^{(b)},w_A,w_B)}\in\mathbb R^{10}\big\},
\end{align}
with all the parameters included.


\subsubsection{Critical points in $P_\mathrm{DIII}$: $\mcl N_\mathrm{DIII}$}
The condition for criticality (see Appendix~\ref{appen:1d_UPN}) for the DIII-symmetric Hamiltonian is
\begin{align}
	\big(t_1^{(a)}\big)^2+\big(t_2^{(a)}\big)^2 = \big(t_1^{(b)}\big)^2+\big(t_2^{(b)}\big)^2.
	\label{eq:DIII_crit}
\end{align}

\begin{figure}[!t]
 \centering
 \includegraphics[width = 0.8\columnwidth]{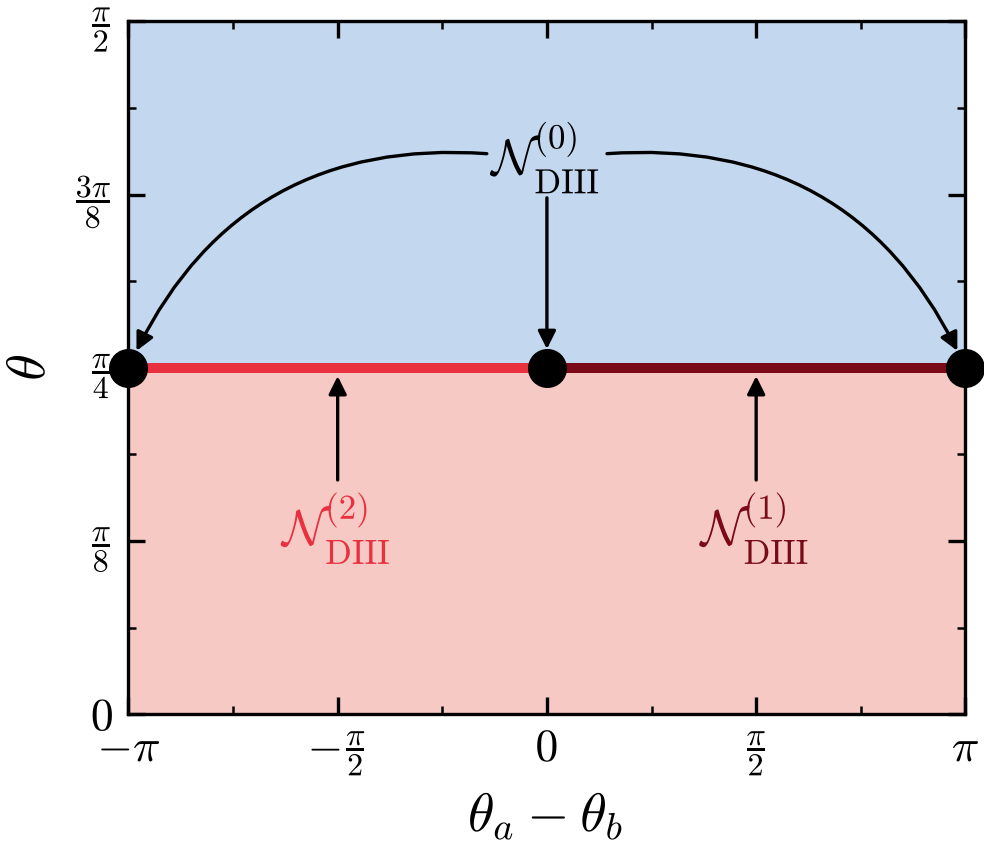}
 \caption{Phase diagram for the DIII Hamiltonian in $\theta_a-\theta_b,\theta$ plane. The $\theta = \frac{\pi}{4}$ line is the gapless boundary between the two phases. The three parts of $\mcl N_\DIII$, as in Eq.~\eqref{eq:N_DIII_division}, are shown.}
 \label{fig:1D_DIII_fig_1}
\end{figure}

Parametrizing
\begin{align}
	&(t_1^{(a)}, t_2^{(a)}) = \Delta_a (\cos \theta_a,  \sin\theta_a),~\theta_a\in[0,2\pi)\\
 &(t_1^{(b)}, t_2^{(b)}) = \Delta_b (\cos \theta_b, \sin\theta_b),~\theta_b\in[0,2\pi)\\
 &(\Delta_a,\Delta_b) = \Delta~(\cos \theta,\sin \theta),~\theta\in[0,\pi/2]
\end{align}
we see that the condition for gaplessness (for $\Delta>0$) is(Fig.\ref{fig:1D_DIII_fig_1})
\begin{align}
	\theta = \frac{\pi}{4}.
\end{align}
Thus, at a fixed non-zero value of $\Delta$, the critical surface is a 2-torus ($T^2$) parametrized by $(\theta_a,\theta_b)$. So, the full critical  surface, $\mcl N_\DIII$, is a cone, $\mathrm{Cone}(T^2)$, with apex at $\Delta = 0$.

Interestingly, the energy gap in the spectrum at a critical point closes at the momentum $k = \pi\pm(\theta_a-\theta_b)$. For future convenience, we divide $\mcl N_\DIII$ into three parts depending on the value of the gap-closing momentum as
\begin{align}\label{eq:N_DIII_division}
	\added{\mcl N_\mathrm{DIII} = \mcl N^{(0)}_\mathrm{DIII}\cup\mcl N^{(1)}_\mathrm{DIII}\cup\mcl N^{(2)}_\mathrm{DIII},}
\end{align}
with
\begin{align}
	&\mcl N^{(0)}_\mathrm{DIII} = \{p\in\mcl N_\mathrm{DIII}:\ \theta_a-\theta_b = 0,\pi\},\nonumber\\
	&\mcl N^{(1)}_\mathrm{DIII} = \{p\in\mcl N_\mathrm{DIII}:\ \theta_a-\theta_b\in(0,\pi)\},\nonumber\\
	&\mcl N^{(2)}_\mathrm{DIII} = \{p\in\mcl N_\mathrm{DIII}:\ \theta_a-\theta_b\in(-\pi,0)\}.
	\label{eq:N_split}
\end{align}
On $\mcl N_\DIII^{(0)}$ the gap closes at the particle-hole symmetric momenta $k = 0,\pi$. On $\mcl N_\DIII^{(1)}$ and $\mcl N_\DIII^{(2)}$ it closes at a generic value of momentum $k\neq 0,\pi$. These two parts have the same set of gap-closing momenta.  
\added{At fixed $\Delta>0$, $\mcl N^{(1)}_\mathrm{DIII}$ and $\mcl N^{(2)}_\mathrm{DIII}$ are open annuli, and $\mcl N^{(0)}_\mathrm{DIII}$ is the pair of circles separating them.}

\subsubsection{Critical surfaces $\mcl U_\D$ and $\mcl N_\D$ of $P_\D$ for $w_A = w_B = 0$, and foliation}
In this subsection, we analyze the critical points of $\mcl H_\D$ for $w_A = w_B = 0$. For that, we first rewrite the variables in $\mcl H'$ as
\begin{align}
	&(t_3^{(a)}, t_0^{(a)}) = \Delta_a' (\cos \phi_a, \sin \phi_a),\\
 &(t_3^{(b)}, t_0^{(b)}) = \Delta_b'( \cos \phi_b, \sin \phi_b),\\
 & (\Delta_a',\Delta_b') = \Delta' (\cos\phi, \sin\phi).  
\end{align}
We also define three variables:
\begin{align}
	&\alpha\equiv\Delta_a^2-\Delta_a'^2,\nonumber\\
	&\beta\equiv\Delta_b^2-\Delta_b'^2,\nonumber\\
	&g\equiv\Delta_a\Delta_b\cos(\theta_a-\theta_b)-\Delta'_a\Delta'_b\cos(\phi_a-\phi_b).
	\label{eq:abg}
\end{align}
In terms of these variables, the criticality condition can be written as (Appendix~\ref{appen:1d_UPN})
\begin{align}
	k = 0:&\quad \alpha+\beta+2g = 0, \label{eq:k0}\\
	k = \pi:&\quad \alpha+\beta-2g = 0, \label{eq:kpi}\\
	k\neq0,\pi:&\quad \alpha = \beta\ \ \text{and}\ \ g^2<\alpha^2. \label{eq:kgen}
\end{align}
Here, Eqs.~\eqref{eq:k0} and~\eqref{eq:kpi} are the equations for the critical points where the energy spectrum is gapless at $k = 0$ and $k = \pi$, respectively. These are necessary critical surfaces (see Appendix~\ref{appen:1d_UPN}). Equation~\ref{eq:kgen} is the condition for gaplessness at some generic point of the BZ. Specifically, for~\eqref{eq:kgen}, the gap closes at $\pm k_c$ with $\cos k_c = -g/\alpha$. This gives the critical points which do not separate different gapped phases, and hence are UQCPs.

\begin{figure}[t]
  \centering
  \begin{subfigure}{\columnwidth}
    \centering
    \includegraphics[width=\linewidth]{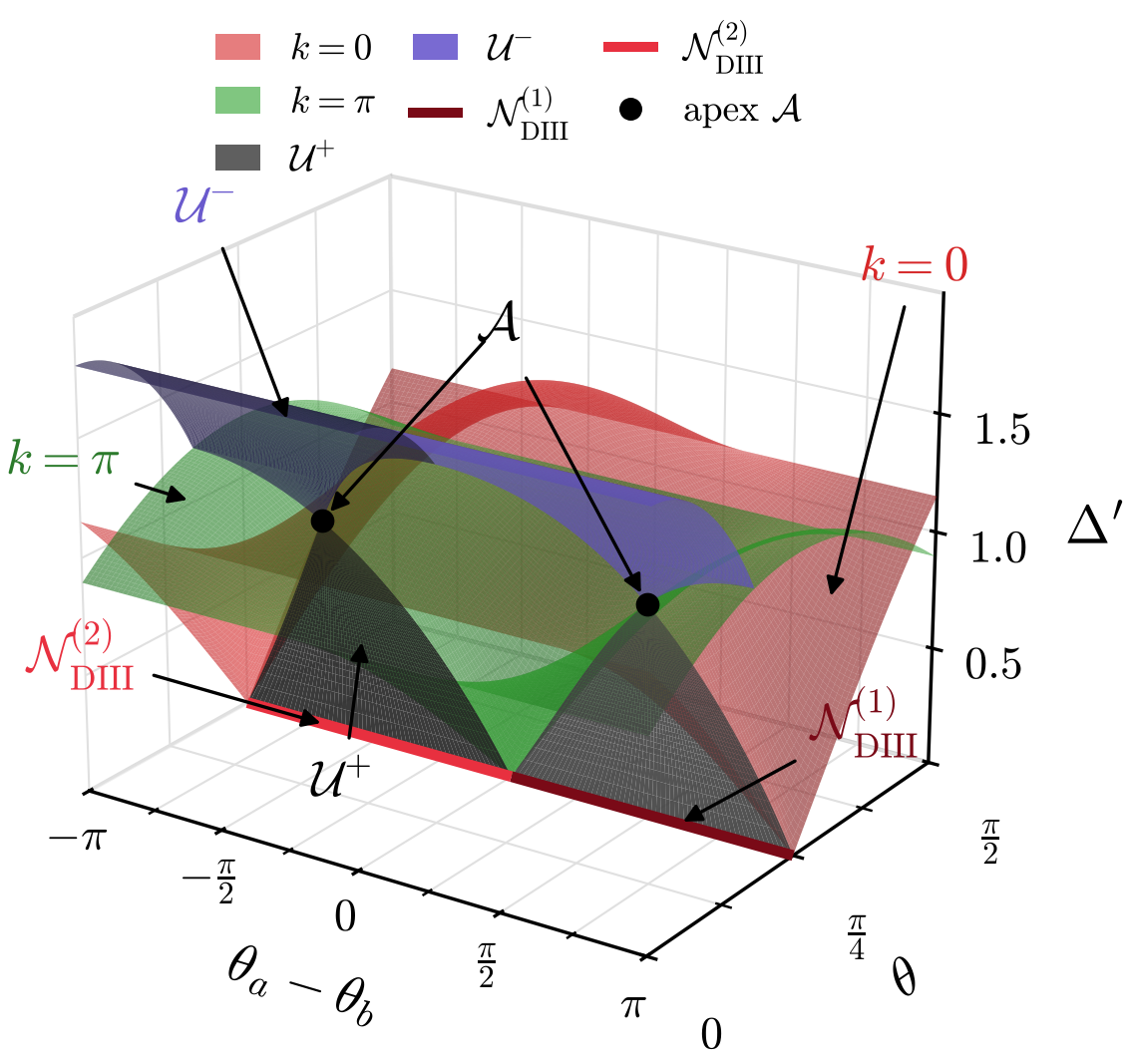}
    \caption{}\label{fig:phi_pi2_3d}
  \end{subfigure}\\[4pt]
  \begin{subfigure}{\columnwidth}
    \centering
    \includegraphics[width=\linewidth]{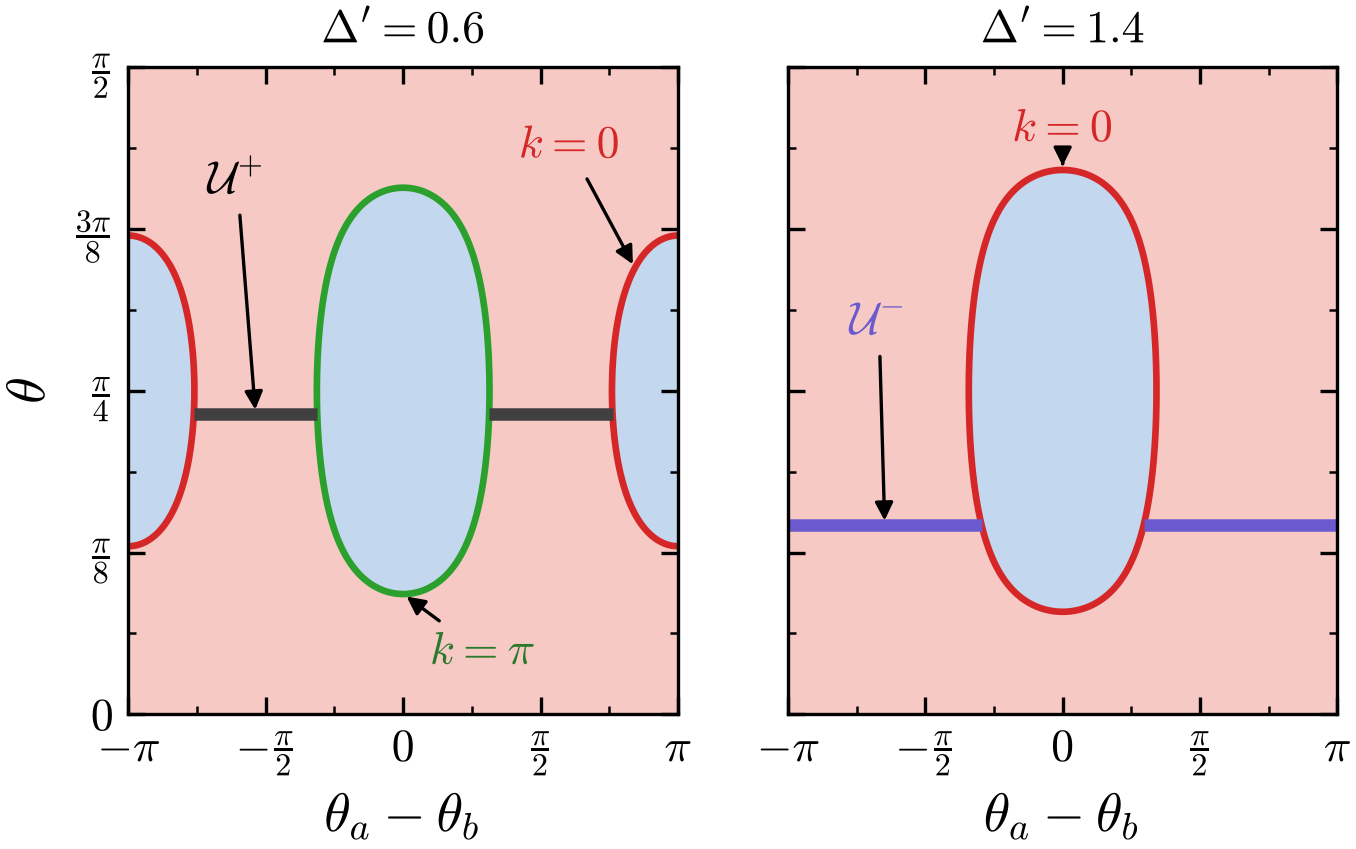}
    \caption{}\label{fig:phi_pi2_sec}
  \end{subfigure}
  \caption{(a) Critical surfaces in the $\theta_a-\theta_b,\theta,\Delta'$ space.  Here, $\Delta = 1$, $\phi_a = 3\pi/4$, $\phi_b = \pi/6$, $\phi = \pi/5$ and $w_A = w_B = 0$. The red and the green surfaces represent necessary critical surfaces where the gap closes at momenta $k = 0$ and $k = \pi$, respectively. The $\mcl U_\D^+$ and $\mcl U_\D^-$ are also shown. (b) shows sections at $\Delta' = 0.6$ and $1.4$.}
  \label{fig:phi_pi2}
\end{figure}

Note that the necessary surface in Eq.~\eqref{eq:k0} meets the DIII critical surface at $\theta_a-\theta_b = \pi$. \added{For fixed $\Delta$}, this is a circle along the $(\theta_a+\theta_b)$ direction. Similarly, the surface in Eq.~\eqref{eq:kpi} meets the DIII critical surface at $\theta_a-\theta_b = 0$, which is also a circle. \added{Together these circles form $\mcl N^{(0)}_\mathrm{DIII}$.} Thus, the necessary critical surfaces of $P_\D\cap \{w_A = w_B = 0\}$ intersect $\mcl N_\DIII$ at $\mcl N_\DIII^{(0)}$ (see Fig.~\ref{fig:phi_pi2}).

We now analyze the set of UQCPs in this case, which is given by
\begin{align}
	\mcl U_\D = \big\{p\in P_\D\ \ \mathrm{s.t.}\ \ w_A = w_B = 0,\ \ \alpha = \beta\ \ \text{and}\ \ g^2<\alpha^2\big\},
\end{align}
where $\alpha$, $\beta$ and $g$ at the point $p\in P_\D$ are calculated using Eq.~\eqref{eq:abg}. Although these critical points do not separate different gapped phases, they are not accidental: their existence is required by the topology of families of gapped Hamiltonians. This can be seen from loops of gapped Hamiltonians in the parameter space that encircle $\mcl U_\D$. Along such a loop, the family of Hamiltonians carries a nontrivial topological index (see Appendix~\ref{appen:winding_number_1d_UPN}). 

To understand the geometric structure of $\mcl U_\D$, we notice that the Eqs.~\eqref{eq:abg} define a map 
\begin{align}
	&\Phi:\ P_\D \longrightarrow  \mathbb R^3,~~\Phi(p) = (\alpha, \beta, g).
\end{align}
Defining $\widetilde{\mcl W}\subset \mathbb R^3$ as
\begin{align}
	\widetilde{\mcl W}\equiv\big\{(\alpha_0,\beta_0,g_0)\in\mathbb R^3: \alpha_0 = \beta_0~\mathrm{and}~ g_0^2<\alpha_0^2\big\},
\end{align}
we can write
\begin{align}
    \mcl U_\D = \Phi^{-1}(\widetilde{\mcl W}).
\end{align}
\begin{figure}
    \centering
    \includegraphics[width=\linewidth]{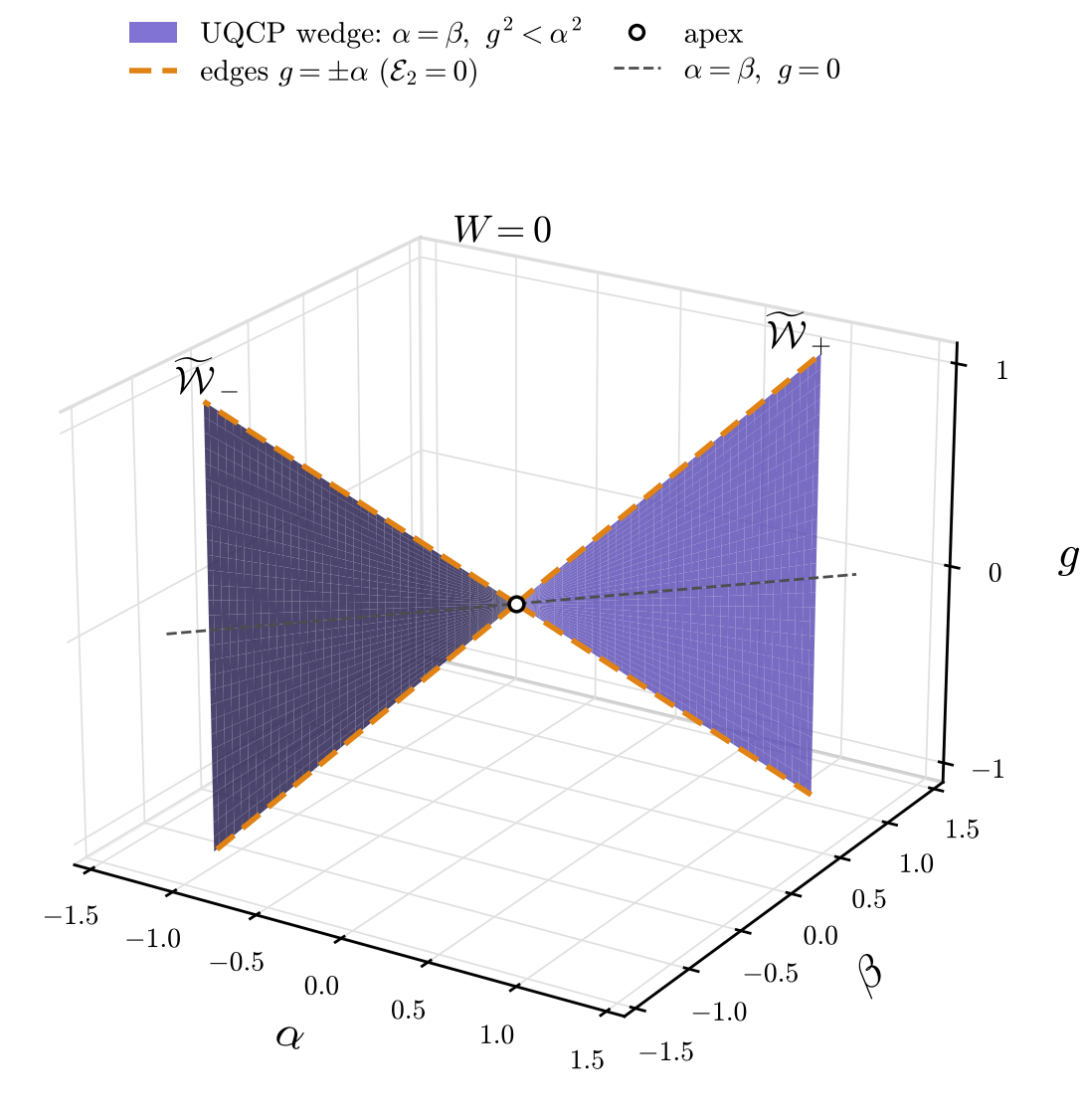}
    \caption{The wedge in the $(\alpha,\beta,g)$ space such that $\alpha = \beta$ and $g^2< \alpha^2$. It has two disconnected parts: $\tilde {\mcl W}_+ \mathrm{~and~} \tilde {\mcl W}_-$.}
    \label{fig:1d_UPN_wedge}
\end{figure}
The preimage $\Phi^{-1}(\alpha_0,\alpha_0,g_0)$ of a point $(\alpha_0,\alpha_0,g_0)\in \widetilde {\mcl W}$ is given by the equations
\begin{align}
	&\alpha_0 = \Delta_a^2-\Delta_a'^2 = \Delta_b^2-\Delta_b'^2,\\
	&g_0 = \Delta_a\Delta_b\cos(\theta_a-\theta_b)-\Delta'_a\Delta'_b\cos(\phi_a-\phi_b).
\end{align}
This is diffeomorphic to $O(2,2)/O(2)\cong B^4\times O(2)$\added{, where $B^4$ is an open 4-ball (Appendix~\ref{appen:1d_UPN})}. Thus
\begin{align}
	\Phi^{-1}(p)\cong B^4\times O(2)\qquad\text{for all } p\in \widetilde {\mcl W} .
\end{align}
We show in Appendix~\ref{appen:1d_UPN} that $\mcl U_\D$ is indeed a trivial bundle over $\widetilde {\mcl W}$ with fibre $B^4\times O(2)$, so
\begin{align}
	\mcl U_\D\cong \widetilde {\mcl W}\times\big(B^4\times O(2)\big).
\end{align}

Note that $\widetilde {\mcl W} = \widetilde {\mcl W}_+\cup \widetilde {\mcl W}_-$, where $\widetilde {\mcl W}_+$ and $\widetilde {\mcl W}_-$ are the \added{$\alpha_0>0$ and $\alpha_0<0$} parts of $\widetilde{\mcl W}$ (Fig.~\ref{fig:1d_UPN_wedge}). Then
\begin{align}
	\mcl U_\D = \mcl U_\D^{+}\cup\mcl U_\D^{-},\qquad \mcl U_\D^{\pm} = \Phi^{-1}(\widetilde {\mcl W}_\pm).
\end{align}
Thus, $\mcl U_\D^{+}$ and $\mcl U_\D^{-}$ are two disconnected parts of $\mcl U_\D$. Also, each of them has two disconnected parts, because $O(2)$ has two disconnected components. This is illustrated in Fig.~\ref{fig:phi_pi2}.

Now we analyze the structure of $\mcl U_\D^{+}$. First we note that $\mcl N^{(1)}_\mathrm{DIII}\cup\mcl N^{(2)}_\mathrm{DIII}\subset\mcl U_\D^{+}$. This can be seen by looking at $\mcl U_\D^{+}$ for $\Delta' = 0$:
\begin{align}
	&\mcl U_\D^{+}\cap\{\Delta' = 0\} = \nonumber\\
    &\quad \big\{\alpha = \Delta_a^2 = \beta = \Delta_b^2\added{>0},\ \ \added{|\cos(\theta_a-\theta_b)|<1}\big\}.
\end{align}
This is exactly $\mcl N^{(1)}_\mathrm{DIII}\cup\mcl N^{(2)}_\mathrm{DIII}$. Now, we can show that (Appendix~\ref{appen:1d_UPN})
\begin{align}
	\mcl U_\D^{+}\cong\big(\mcl N^{(1)}_\mathrm{DIII}\cup\mcl N^{(2)}_\mathrm{DIII}\big)\times B^4,
\end{align}
Thus, $\mcl U_\D^{+}$ is foliated by $\mcl N^{(1)}_\mathrm{DIII}\cup\mcl N^{(2)}_\mathrm{DIII}$. 

Now, since $\mcl U_\D^{-}$ is disconnected from $\mcl U_\D^{+}$, the $\mcl U_\D^{-}$ critical points are not ``connected'' with $\mcl N_\mathrm{DIII}$.
But we now show that $\mcl U_\D^{-}$ indeed contains a necessary phase boundary in a high-symmetry plane. This symmetry is different from the DIII symmetry defined in Eq.~\eqref{eq:sym_matrices}. We define a new time-reversal operation as
\begin{align}
	\mcl T'\,\Psi^\dagger_{I,A}\,\mcl T'^{-1} = \Psi^\dagger_{I,A}\,(i\sigma_2),~
	\mcl T'\,\Psi^\dagger_{I,B}\,\mcl T'^{-1} = -\Psi^\dagger_{I,B}\,(i\sigma_2).
	\label{eq:Tprime}
\end{align}
Then, we have the \added{$\mcl T'$, $\mcl C$, $\mcl S'$} symmetries, \added{where $\mcl S'$ acts with $\mathbf U_{S'} = \sigma_3$ on $A$ sites and $-\sigma_3$ on $B$ sites}. They define another symmetry class, which we call DIII$'$ ($\mcl T'^2 = -1$, $\mcl C^2 = +1$). The DIII$'$-symmetric part of $\mcl H_\D$ is
\begin{align}
	\mcl H'_{\mathrm{DIII}'}& = \sum_I\left[\Psi^\dagger_{I,A}\big(it_0^{(a)}\sigma_0+t_3^{(a)}\sigma_3\big)\Psi_{I,B} \right. \nonumber\\
	& \left. \qquad +\Psi^\dagger_{I+1,A}\big(it_0^{(b)}\sigma_0+t_3^{(b)}\sigma_3\big)\Psi_{I,B}+h.c.\right],
	\label{eq:H_DIIIprime}
\end{align}
\added{i.e.\ the hopping part of $\mcl H'$. The DIII hoppings of $\mcl H_\mathrm{DIII}$ and the on-site terms $w_{A,B}\sigma_3$ both break $\mcl T'$. Its parameter space is $P_{\mathrm{DIII}'} = \{(t_3^{(a)},t_0^{(a)},t_3^{(b)},t_0^{(b)})\}\cong\mathbb R^4$, i.e.\ $\Delta = 0$ and $w_A = w_B = 0$.}

Thus, the necessary phase boundary \added{of the DIII$'$ class} is
\begin{align}
	\phi = \frac{\pi}{4}\qquad\added{(\text{i.e. }\Delta'_a = \Delta'_b),}
\end{align}
\added{at which the gap closes at $k = \pi\pm(\phi_a-\phi_b)$. We denote this critical surface by $\mcl N_{\mathrm{DIII}'}$ and split it as in Eq.~\eqref{eq:N_split}, with $\theta_a-\theta_b$ replaced by $\phi_a-\phi_b$. On it, $\alpha = \beta = -\Delta'^2/2<0$ and $g = \alpha\cos(\phi_a-\phi_b)$.}

Note that this necessary phase boundary\added{, with the points $\phi_a-\phi_b = 0,\pi$ excluded, i.e.\ $\mcl N^{(1)}_{\mathrm{DIII}'}\cup\mcl N^{(2)}_{\mathrm{DIII}'}$,} is contained in $\mcl U_\D^{-}$. By a similar analysis as before, we can show that $\mcl U_\D^{-}$ is foliated by \added{$\mcl N^{(1)}_{\mathrm{DIII}'}\cup\mcl N^{(2)}_{\mathrm{DIII}'}$}\added{, with $\mcl U_\D^{-}\cong\big(\mcl N^{(1)}_{\mathrm{DIII}'}\cup\mcl N^{(2)}_{\mathrm{DIII}'}\big)\times B^4$. In the proof, the roles of the $(t_1,t_2)$ and $(t_3,t_0)$ planes are exchanged. Equivalently, the local unitary $\Psi_{I,B}\to\sigma_1\Psi_{I,B}$ maps the whole construction for $\mcl U_\D^{+}$ onto $\mcl U_\D^{-}$: it preserves $\mcl C$ and the spectrum, maps $(\alpha,\beta,g)\to-(\alpha,\beta,g)$, and exchanges DIII and DIII$'$}.

Thus, we prove our proposition that the UQCPs are foliated by \added{(copies of)} necessary phase boundaries of the higher-symmetry classes DIII and DIII$'$:
\begin{align}
	\mcl U_\D\cong\Big[B^4\times\big(\mcl N^{(1)}_\mathrm{DIII}\cup\mcl N^{(2)}_\mathrm{DIII}\big)\Big]\ \sqcup\ \Big[B^4\times\big(\mcl N^{(1)}_{\mathrm{DIII}'}\cup\mcl N^{(2)}_{\mathrm{DIII}'}\big)\Big].
\end{align}

It is interesting to look at the inverse image $\Phi^{-1}(0,0,0)$, i.e., the inverse image of the apex of the wedge in Fig.~\ref{fig:1d_UPN_wedge}. The set is given by
\begin{align}
    \mcl A & = \{p\in P_\D ~\mathrm{s.t.}~ w_A = w_B = 0, \Delta_a^2 = \Delta^{\prime 2}_a, \nonumber\\
    &\quad \Delta_b^2 = \Delta^{\prime 2}_b, \Delta_a^2 \cos(\theta_a-\theta_b) = \Delta_b^2 \cos(\phi_a-\phi_b)\}.
\end{align}
To understand the structure of $\mcl A$, we set the normalization
\begin{align}
    \Delta_a^2 + \Delta_b^2 = 1.
\end{align}
Then,
\begin{align}\label{eq:1d_UPN_def_of_apex}
    \mcl A & = \{p\in P_\D ~\mathrm{s.t.}~ w_A = w_B = 0, \Delta_{a,b} = \Delta'_{a,b} = \frac{1}{\sqrt{2}}, \nonumber\\
    &\qquad\theta_a-\theta_b = \pm(\phi_a-\phi_b)\}.
\end{align}
This is shown in Fig.~\ref{fig:phi_pi2}(a) by the black dots.

\begin{figure}[!t]
    \centering
    \includegraphics[width=\linewidth]{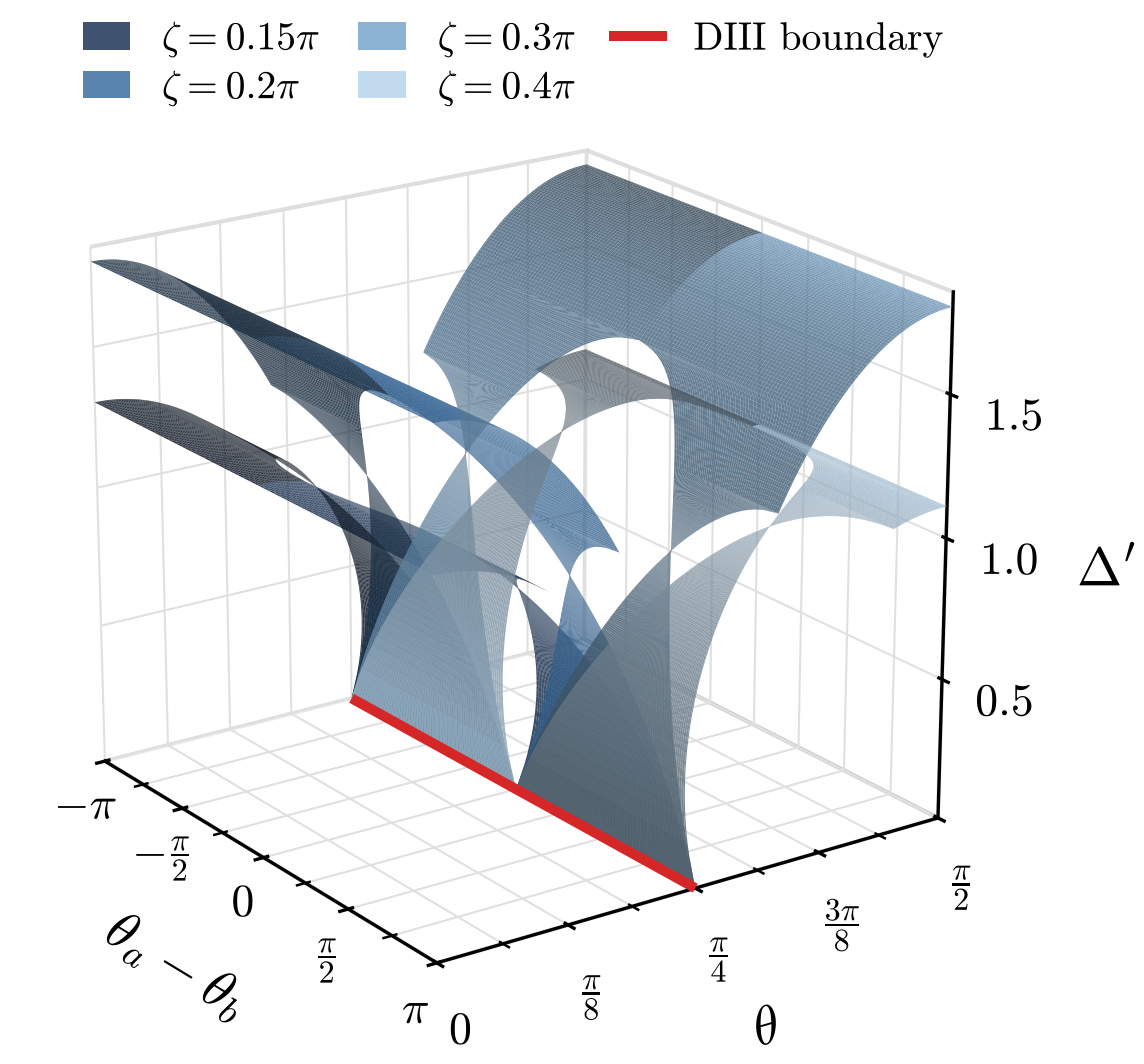}
    \caption{Pencil of UQCP surfaces for $\Delta = 1, w_A = w_B = 0$, $\phi_a = 3\pi/4$, $\phi_b = \pi/6$, and $\phi = 0.15\pi$, $0.2\pi$, $0.3\pi$, $0.4\pi$. All surfaces reach the DIII phase boundary at $\Delta' = 0$.}
    \label{fig:1d_D_pencil_case-1}
\end{figure}

\paragraph*{Pencil of UQCPs:}The foliation of $\mcl U_\D$ is easy to see if we view it as a pencil of critical surfaces in the $\theta_a-\theta_b, \theta,\Delta'$ space for different values of the angles $(\phi_a, \phi_b,\phi)$. These surfaces approach the $\mcl N_\DIII$ line in the $\theta_a-\theta_b,\theta$ space as $\Delta'\to 0$. Thus, the base locus of the pencil is $\mcl N_\DIII$. Also, the fact that the two parts of $\mcl U_\D^+$ are foliated by $\mcl N_\DIII^{(1)}$ and $\mcl N_\DIII^{(2)}$ is evident from this figure. Fig.~\ref{fig:1d_D_pencil_case-1} shows only the UQCP surfaces for different members of the pencil.

\subsubsection{Critical points for $w_A,w_B\neq 0$}

\begin{figure}[h!]
	\centering
	\includegraphics[width=\linewidth]{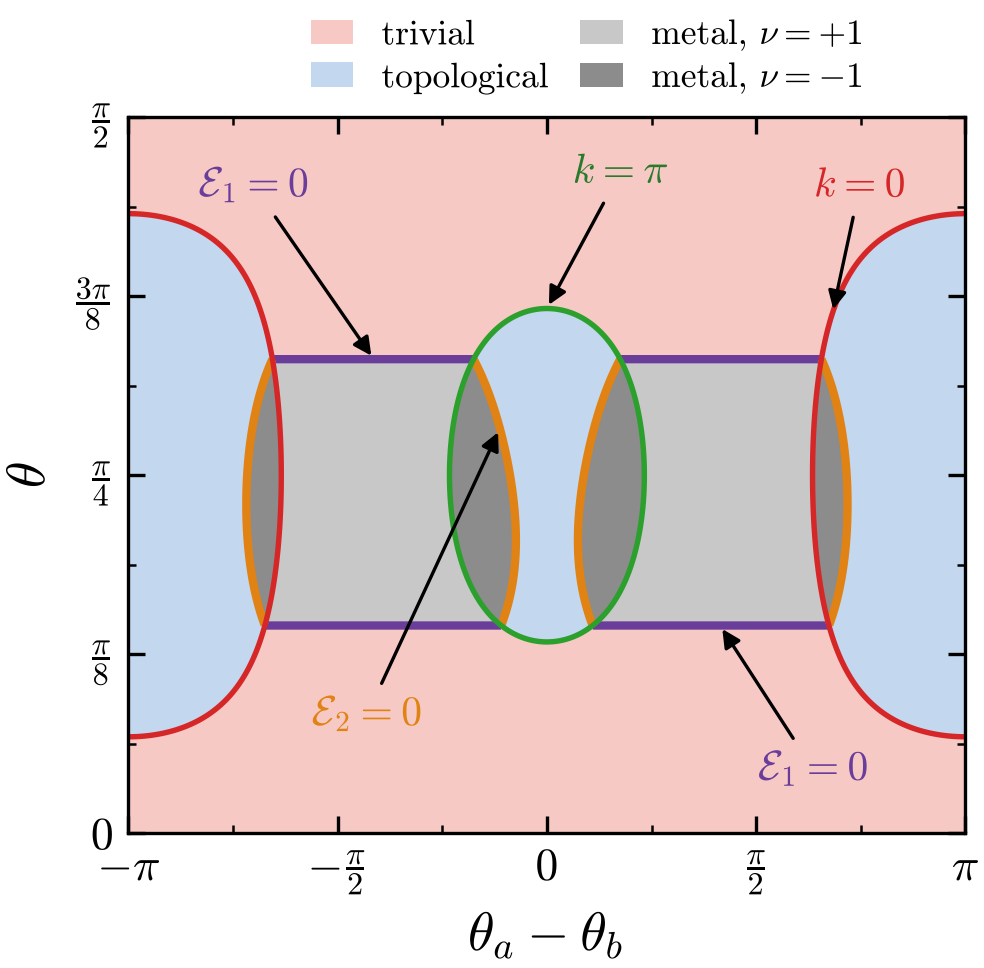}
	\caption{Phase diagram in the $(\theta_a-\theta_b,\theta)$ plane for $\Delta = 1$, $\Delta' = 0.45$, $(\phi_a,\phi_b,\phi) = (\pi/6,\pi/3,\pi/5)$ and $W = -0.22$. The two types of metallic phases are shaded with light gray and dark gray. The boundaries $\mcl E_1 = 0, \mcl E_2>0$ between the metal and the trivial phase, and the boundary $\mcl E_2 = 0, \mcl E_1>0$ between the metal and the topological gapped phase are shown. The red and green lines are the $k = 0$ and $k = \pi$ necessary surfaces, which separate the two metals.}
	\label{fig:1d_UPN_metal_boundaries}
\end{figure}

For $W = w_Aw_B\neq0$, there are two types of gapless points in the parameter space, corresponding to gap closing at $k = 0,\pi$, and at $k\neq0,\pi$. The conditions are
\begin{align}
	&k = 0:&\quad \alpha+\beta+W+2g = 0,\nonumber\\
	&k = \pi:&\quad \alpha+\beta+W-2g = 0,\nonumber\\
	&k\neq0,\pi:&\quad \mcl E_1\geq0\ \ \text{and}\ \ \mcl E_2\geq0,
\end{align}
with
\begin{align}\label{eq:1d_UPN_def_of_E1_E2}
	\mcl E_1& = 4\alpha\beta-(\alpha+\beta+W)^2,\nonumber\\
	\mcl E_2& = \alpha\beta-g^2 .
\end{align}
Similar to the previous case, the necessary phase boundaries at $k = 0,\pi$ meet $\mcl N_\mathrm{DIII}$ at $\mcl N^{(0)}_\mathrm{DIII}.$ The $k\neq0,\pi$ critical points now form a metallic phase in $P_\D$. The boundaries of this metal and the gapped phases are given by 
\begin{align}
	\mcl E_1 = 0\ \added{(\text{with } \mcl E_2\geq0)}\qquad\text{and}\qquad \mcl E_2 = 0\ \added{(\text{with } \mcl E_1\geq0)}.
\end{align}
This is shown in Fig.~\ref{fig:1d_UPN_metal_boundaries}.
There are actually two types of metals in this phase diagram: the two metals are separated by a band touching at $k = 0$ or $k = \pi$. 
It is clear that the boundary \added{between the metal and the trivial gapped phase} is
\begin{align}
	\mcl E_1 = 0,\qquad \mcl E_2>0 .
\end{align}

We now look at the metal boundary \added{towards the trivial phase} for a fixed value of $W\neq0$. The set of points on such a boundary is given by
\begin{align}
	\mcl B(W)\equiv \big\{p\in P_\D\ \ \text{s.t.}\ \ w_Aw_B = W,\ \ \mcl E_1 = 0,\ \ \mcl E_2>0\big\}.
\end{align}
The structure of this set can be understood in a similar way as in the previous case. We define the region $\mcl V_W$ in $\mathbb R^3$ as
\begin{align}
	&\mcl V_W\equiv\Big\{(\alpha_0,\beta_0,g_0)\in\mathbb R^3\ \ \text{s.t.}\ \ 4\alpha_0\beta_0-(\alpha_0+\beta_0+W)^2 = 0\nonumber\\
    &\qquad \text{and}\ \ \alpha_0\beta_0-g_0^2>0\Big\}.
\end{align}
Then,
\begin{align}
	\mcl B(W) = \Phi^{-1}\big(\mcl V_W\big)\added{\,\cap\,\{w_Aw_B = W\}}.
\end{align}
First we note that
\begin{align}
	\Phi^{-1}(v)\ \added{\cong}\ B^4\times O(2)\qquad\text{for any } v\in\mcl V_W.
\end{align}
\begin{figure}
    \centering
    \includegraphics[width=\linewidth]{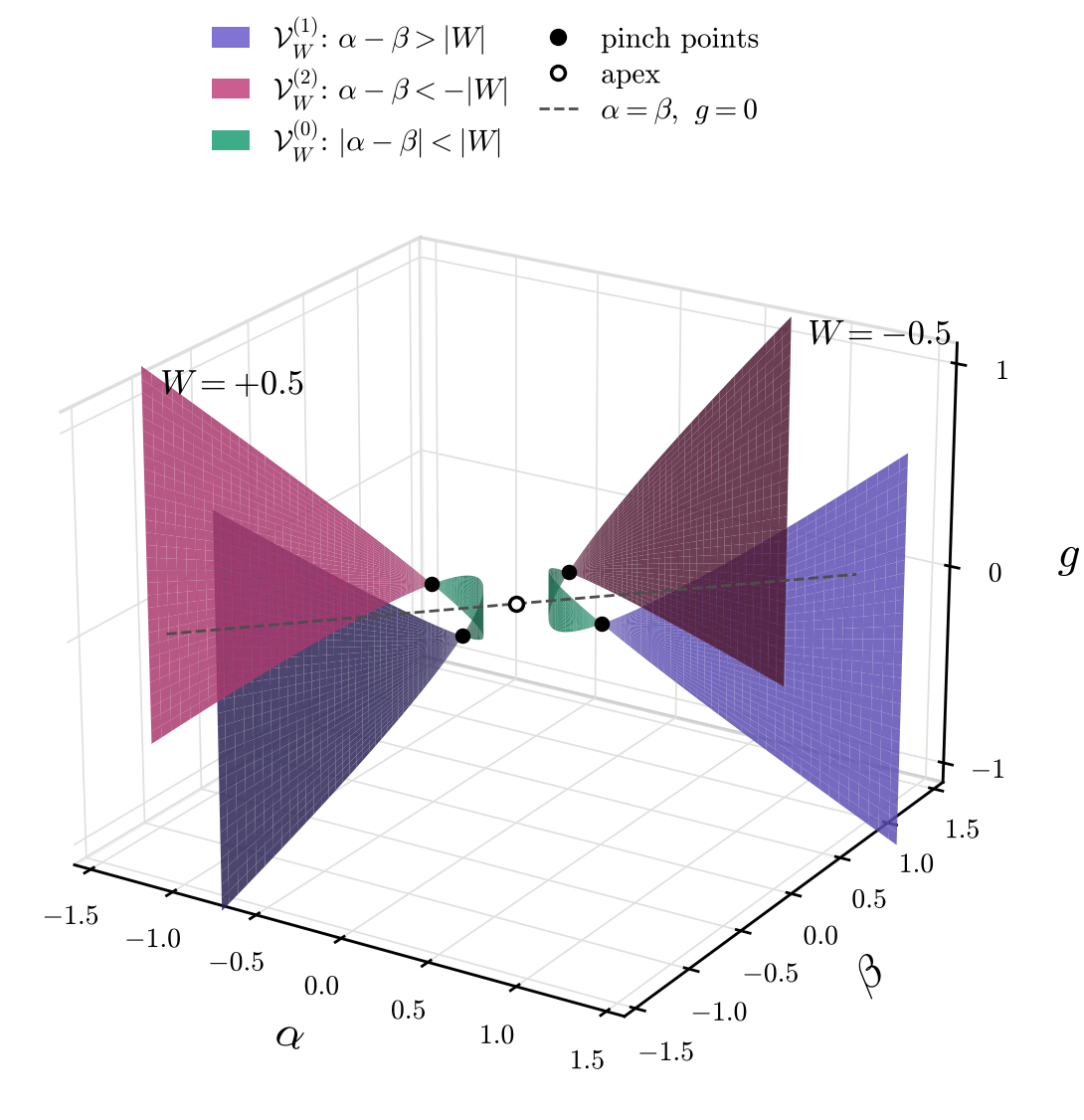}
    \caption{The region $\mcl V_W$ for $W = \pm 0.5$. Different parts of the region are shaded with different colors.}
    \label{fig:1d_UPN_another_wedge}
\end{figure}
Note that $\mcl V_W$ has three disconnected parts. This is illustrated in Fig.~\ref{fig:1d_UPN_another_wedge} for $W = 0.5$ and $W = -0.5$. In each case, there are three parts, shown by different colors. Thus, we write
\begin{align}
	\mcl V_W = \mcl V^{(0)}_W\cup\mcl V^{(1)}_W\cup\mcl V^{(2)}_W,
\end{align}
where $\mcl V^{(1)}_W$ and $\mcl V^{(2)}_W$ correspond to $\alpha-\beta>|W|$ and $\alpha-\beta<-|W|$, and $\mcl V^{(0)}_W$ corresponds to $-|W|<\alpha-\beta<|W|$. 

As $W$ goes to zero from the positive direction, $\mcl V^{(1)}_W$ and $\mcl V^{(2)}_W$ approach $\tilde {\mcl W}_-$. This implies that $\Phi^{-1}\big(\mcl V^{(1)}_W\big)$ and $\Phi^{-1}\big(\mcl V^{(2)}_W\big)$ approach $\Phi^{-1}\big(\tilde{\mcl W}_-\big)$ as $W$ goes to zero from the positive side. This suggests that the metallic region between $\Phi^{-1}\big(\mcl V^{(1)}_W\big)$ and $\Phi^{-1}\big(\mcl V^{(2)}_W\big)$ is born out of $\Phi^{-1}\big(\tilde {\mcl W}_-\big)$ as $W$ takes positive values. Similar arguments hold for $\Phi^{-1}\big(\tilde {\mcl W}_+\big)$ when $W$ goes to zero from the negative direction.

We now discuss the $\Phi^{-1}\big(\mcl V^{(0)}_W\big)$ region. We note that $\mcl V^{(0)}_W$ approaches $(\alpha,\beta,g) = (0,0,0)$ as $W\to0$. Thus, $\Phi^{-1}\big(\mcl V^{(0)}_W\big)$ approaches $\Phi^{-1}(0,0,0)~( = \mcl A)$ as $W\to0$. Hence, this represents the boundary of the part of the metallic region born out of the set of critical points $\mcl A$.

In Appendix~\ref{appen:1d_UPN}, we construct a smooth one-to-one map from the UQCP surface $\Phi^{-1}(\widetilde{\mcl W}_+)$ onto each of the two outer parts of the metal boundary, $\Phi^{-1}(\mcl V^{(1)}_W)$ and $\Phi^{-1}(\mcl V^{(2)}_W)$ for every $W<0$. This map sends leaves that foliate $\Phi^{-1}(\widetilde{\mcl W}_+)$ to leaves that foliate $\Phi^{-1}(\mcl V^{(1,2)}_W)$. Also, this map reduces to the identity as $W\to0^-$. Therefore, the two outer parts of the metal boundary are foliated by copies of the DIII critical surface, exactly as the UQCP surface is, and these leaves deform continuously into those of the UQCP surface as $W\to0^-$. For $W>0$, the same argument holds with the DIII$'$ critical surface. 

The metallic region part $\Phi^{-1}(\mcl V^{(0)}_W)$ is different: it shrinks to the set of critical points, $\mcl A$ (see Eq.~\ref{eq:1d_UPN_def_of_apex}) as $W\to0$, so its leaves are not connected to the DIII critical surface, rather it evolves continuously from the critical set $\mcl A$. 

\begin{figure}
    \centering
    \includegraphics[width=\linewidth]{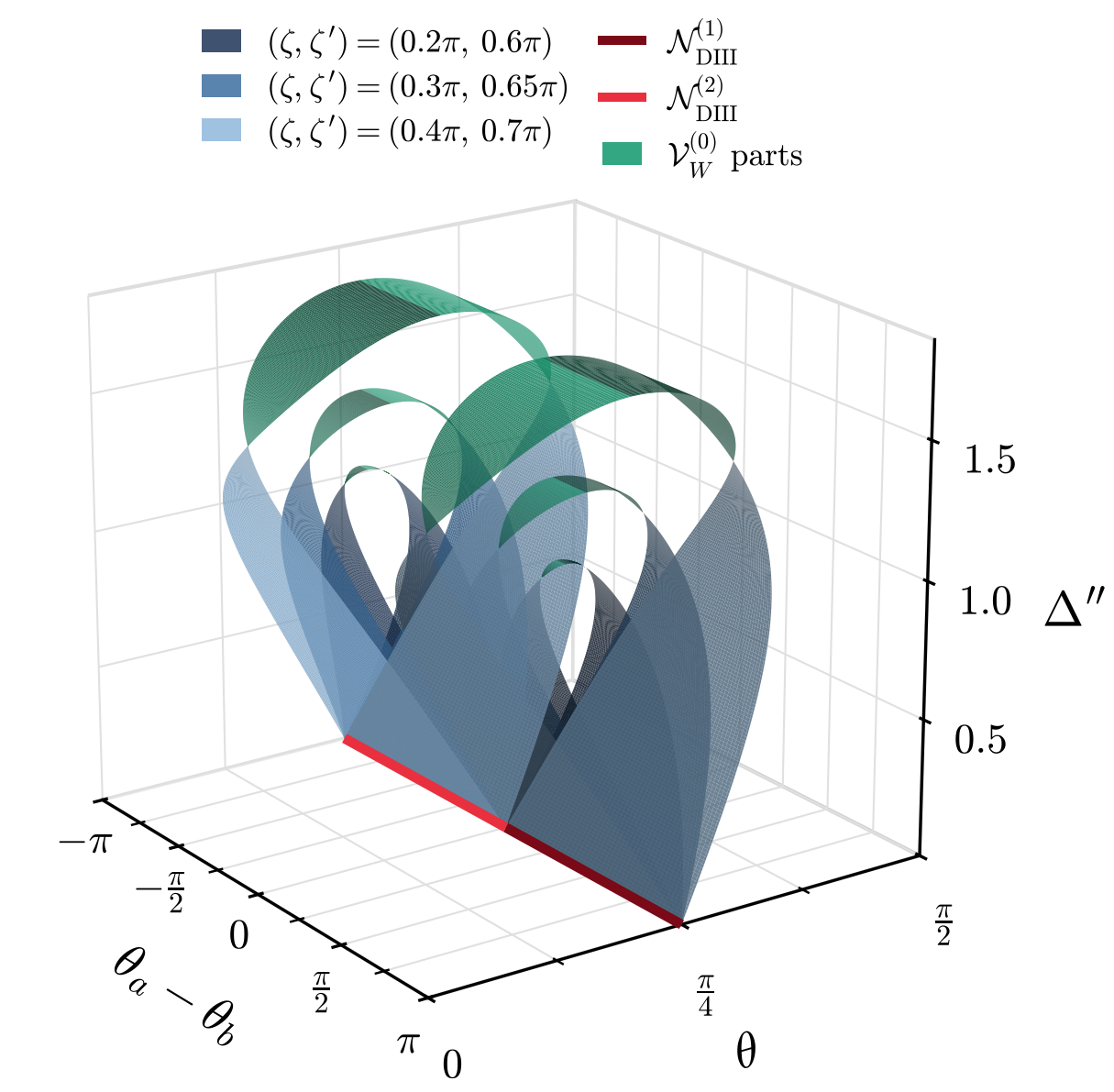}
    \caption{Pencil of metal--trivial boundaries ($\mcl E_1 = 0$, $\mcl E_2>0$) in the $\theta_a-\theta_b,\theta,\Delta''$ space. Here, $\Delta = 1$, $\phi_a = 3\pi/4$, $\phi_b = \pi/6$, $\phi = \pi/5$, and $(\zeta,\zeta') = (0.2\pi,0.6\pi)$, $(0.3\pi,0.65\pi)$, $(0.4\pi,0.7\pi)$ (dark to light blue), for which $W = \tfrac12\Delta''^2\sin^2\zeta\sin2\zeta'<0$. The blue sheets are the parts $\mcl V^{(1)}_W$ and $\mcl V^{(2)}_W$ of the boundary. All of them end on the DIII critical surface $\theta = \pi/4$, $\Delta'' = 0$ (dark and bright red: $\mcl N^{(1)}_\mathrm{DIII}$ and $\mcl N^{(2)}_\mathrm{DIII}$), which is the base locus of the pencil. The green caps are the parts $\mcl V^{(0)}_W$, which face the other trivial phase and do not reach $\Delta'' = 0$.}
    \label{fig:1d_UPN_pencil_2}
\end{figure}

\paragraph*{Pencil of the metal boundaries:}
The foliation of the boundary between the metal and the trivial phase in $P_\D$ can be easily visualized by viewing the boundary as a pencil. For that, we redefine some of the variables as
\begin{align}
    (w_A, w_B, \Delta') = \Delta''(\sin \zeta \cos \zeta', \sin \zeta \sin \zeta', \cos \zeta),
\end{align}
with $\Delta''\added{\geq} 0$, $\zeta'\in[0,2\pi)$, $\zeta \in [0,\pi/2]$\added{, so that $W = \tfrac12\Delta''^2\sin^2\zeta\,\sin2\zeta'$}. Then\added{, at $\Delta = 1$, we plot} the section of the metal boundary in the $\theta_a-\theta_b, \theta, \Delta''$ space for different fixed values of the coordinates $\phi_a, \phi_b, \phi, \zeta, \zeta'$. In every case with $\added{\sin(2\zeta')<0}$\added{ (i.e.\ $W<0$)}, the \added{parts $\mcl V^{(1)}_W$ and $\mcl V^{(2)}_W$ of the} surfaces in the $\theta_a-\theta_b, \theta, \Delta''$ space approach the DIII critical surface as $\added{\Delta''}\to 0$. Thus, the base locus of the pencil is the \added{DIII critical surface $\mcl N_\mathrm{DIII}$}. This is shown in Fig.~\ref{fig:1d_UPN_pencil_2}. \added{The parts $\mcl V^{(0)}_W$ (green in the figure) do not reach $\Delta'' = 0$.} Similarly, for $\added{\sin(2\zeta')>0}$, the surfaces form \added{a pencil} with the base locus being the \added{DIII$'$} critical surface\added{, when drawn in the $\phi_a-\phi_b,\phi,\Delta''$ space at fixed $\Delta' = 1$, with $(w_A,w_B,\Delta) = \Delta''(\sin\zeta\cos\zeta',\sin\zeta\sin\zeta',\cos\zeta)$}.

\subsection{Example 3: 2-dimensional system with $S' = \DIII$ and $S = \D$}\label{sec:UNP-2D}

In this section, we present the third example in favor of Proposition~1 
with $S' = \DIII$ and $S = \D$. For this purpose, we consider a system whose degrees of freedom are a four-component Dirac spinor $\psi(\vec x)$ in two spatial dimensions, which transforms under $\mcl T$, $\mcl C$ and $\mcl S$ as
\begin{align}\label{eq:2D_symmetries}
	\mcl T:&\quad \mcl T\,\psi^\dagger(\vec x)\,\mcl T^{-1} = \psi^\dagger(\vec x)\,(i\Gamma_{02}),\nonumber\\
	\mcl C:&\quad \mcl C\,\psi^\dagger(\vec x)\,\mcl C^{-1} = \psi^T(\vec x)\,\Gamma_{01},\\
	\mcl S:&\quad \mcl S\,\psi^\dagger(\vec x)\,\mcl S^{-1} = \psi^T(\vec x)\,\Gamma_{03},\nonumber
\end{align}

With this, we now consider the following D-symmetric Hamiltonian:
\begin{align}\label{eq:2D_HD}
	\mcl H_\D = \mcl H_0+\mcl H_m^{\mathrm{DIII}}+\mcl H_m',
\end{align}
where
\begin{align}
	\mcl H_0& = -i v_F\int d^2x\;\psi^\dagger\big(\alpha_x\partial_x+\alpha_y\partial_y\big)\psi,\label{eq:2D_H0}\\
	\mcl H_m^{\mathrm{DIII}}& = \int d^2x\;\psi^\dagger\big(m_{22}\Gamma_{22}+g_{21}\Gamma_{21}\big)\psi,\label{eq:2D_HmDIII}\\
	\mcl H_m'& = \int d^2x\;\psi^\dagger\big(m_{03}\Gamma_{03}+m_{33}\Gamma_{33}\nonumber\\
	&\qquad\qquad+g_{13}\Gamma_{13}+g_{20}\Gamma_{20}\big)\psi,\label{eq:2D_Hmprime}
\end{align}
\added{with $\alpha_x = -\Gamma_{01}$ and $\alpha_y = \Gamma_{32}$.}
Here, $\mcl H_0$ is a DIII-symmetric gapless Hamiltonian and $v_F$ is the Fermi velocity. In Appendix~\ref{appen:2d_UPN}, we provide a derivation of $\mcl H_0$ as a low-energy theory of a lattice model. We set $v_F = 1$ for our calculations.
$\mcl H_m^{\mathrm{DIII}}$ contains all possible \added{momentum-independent} DIII-symmetric bilinear terms, and similarly, $\mcl H_m'$ contains all possible bilinear terms that are symmetric only under the action of the $\mcl C$-symmetry.
Thus, the parameter space for the DIII-symmetric Hamiltonian is
\begin{align}
	P_{\mathrm{DIII}} = \mathbb R^2\ni(m_{22},g_{21}),
\end{align}
and that for the D-symmetric Hamiltonian is
\begin{align}
	P_\D = \mathbb R^6\ni(m_{22},g_{21},m_{03},m_{33},g_{13},g_{20}).
\end{align}
\added{We regard $P_{\mathrm{DIII}}$ as the subspace $m_{03} = m_{33} = g_{13} = g_{20} = 0$ of $P_\D$.}

\subsubsection{Critical surfaces and foliation}

\begin{figure}[!t]
		\centering
			\includegraphics[scale=0.5]{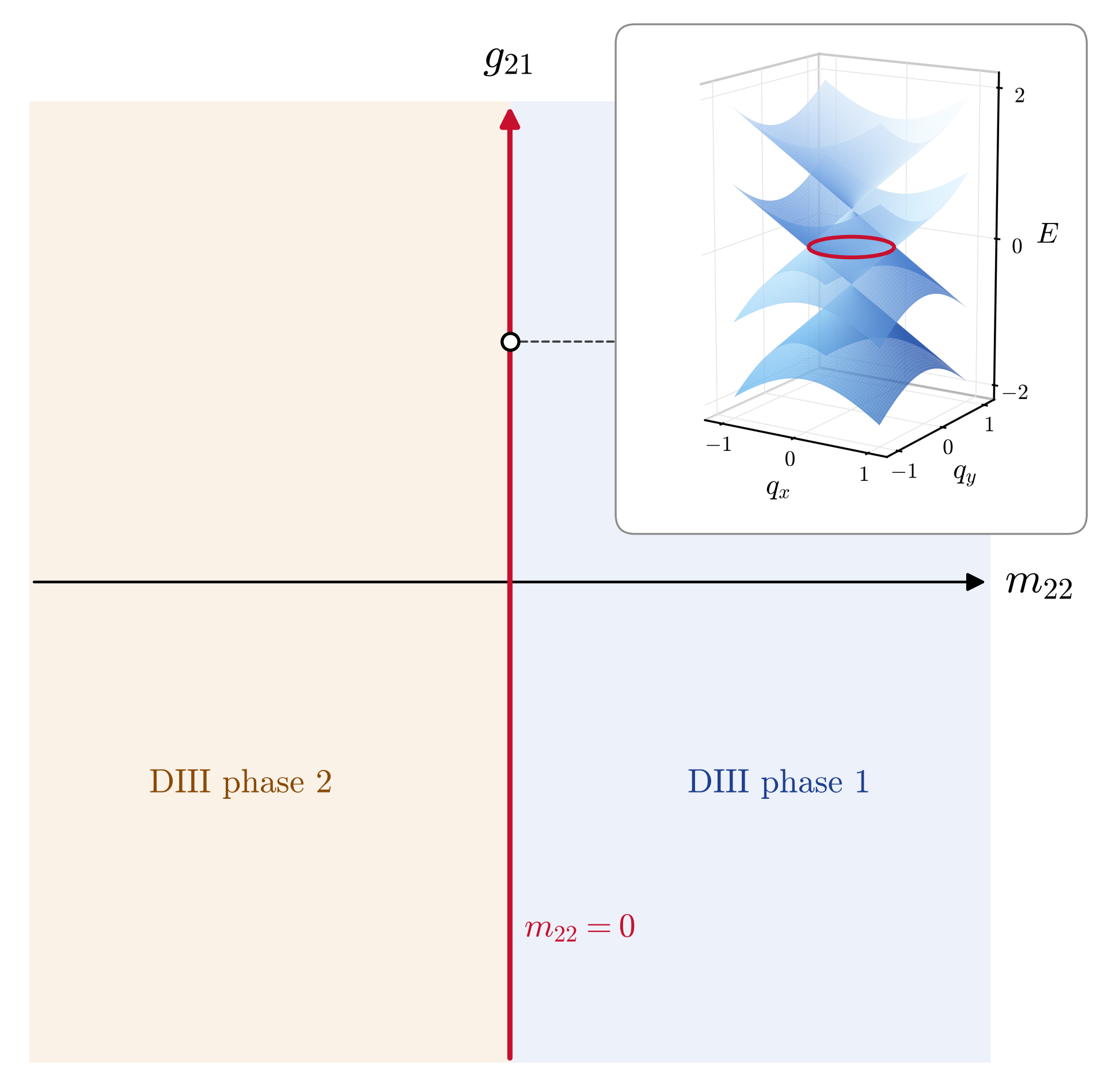}
		\caption{DIII phase diagram and spectrum at the phase boundary of DIII. The main panel shows the DIII parameter space and the two phases of DIII. The $m_{22}=0$ line (shown in red) is the phase boundary. The inset shows the spectrum at a general point on the phase boundary, marked by the open circle. This particular figure is for $m_{22}=0$, $g_{21}=\frac{1}{2}$, where the spectrum is $E=\pm\big(|\vec q|\pm g_{21}\big)$ and the gap closes on the Fermi circle $|\vec q|=g_{21}$ (shown in red).}
		\label{fig:2D_DIII_fig2}
\end{figure}

The set of critical points $\mcl N_{\mathrm{DIII}}$ of the DIII-symmetric Hamiltonian is
\begin{align}
	\mcl N_{\mathrm{DIII}} = \big\{(0,g_{21})\in P_{\mathrm{DIII}}\ \big|\ g_{21}\in \mathbb R\big\}.
\end{align}
This is shown in Fig.~\ref{fig:2D_DIII_fig2}. The $m_{22} = 0$ line divides the whole $P_{\mathrm{DIII}}$ into two gapped phases, and hence is a necessary critical surface in $P_\DIII$. One can show that at a generic point on the critical line, the spectrum has a Fermi circle, as shown by the inset in Fig.~\ref{fig:2D_DIII_fig2}.
\added{Explicitly, for $m_{22} = 0$ the spectrum is $E = \pm\big(|\vec q|\pm g_{21}\big)$, so the gap closes on the circle $|\vec q| = |g_{21}|$, which shrinks to a Dirac point at $g_{21} = 0$.}

To understand the critical surface of the $\D$-symmetric Hamiltonian, we first rewrite the parameters of $\mcl H_m'$ as
\begin{align}\label{eq:2D_param}
	(g_{13},g_{20})& = (g\cos\alpha,\ g\sin\alpha),\nonumber\\
	(m_{33},m_{03},g)& = \Delta'\,(\sin\phi_1\cos\phi_2,\ \sin\phi_1\sin\phi_2,\ \cos\phi_1),
\end{align}
\added{with $\Delta'\ge0$, $\alpha,\phi_2\in[0,2\pi)$ and $\phi_1\in[0,\pi/2]$.}

We now show that the set of unnecessary critical points ($\mcl U_\D$) and the boundary between the metallic and trivial phase ($\mcl B_\D$) are foliated by \added{copies of} $\mathbb R_+$ \added{and} $\mathbb R_-$.
For that, we first rewrite $\mcl N_{\mathrm{DIII}}$ as
\begin{align}
	\mcl N_{\mathrm{DIII}} = \mcl N_{\mathrm{DIII}}^+\cup \mcl N_{\mathrm{DIII}}^-\cup \mcl N_{\mathrm{DIII}}^{(0)},
\end{align}
where
\begin{align}
	\mcl N_{\mathrm{DIII}}^{+}& = \big\{(0,g_{21})\ \big|\ g_{21}>0\big\}\cong\mathbb R_+,\nonumber\\
	\mcl N_{\mathrm{DIII}}^{-}& = \big\{(0,g_{21})\ \big|\ g_{21}<0\big\}\cong\mathbb R_-,\\
	\mcl N_{\mathrm{DIII}}^{(0)}& = \big\{(0,0)\big\}.\nonumber
\end{align}

\paragraph{The case $\phi_1 = \pi/2$:}
First consider the special case $\phi_1 = \pi/2$ in Eq.~\eqref{eq:2D_param}. This implies $g_{13} = g_{20} = 0$. In this case, there are two types of critical surfaces in $P_\D$, depending on where in momentum space the energy gap closes. The points where the gap closes at $(q_x,q_y) = (0,0)$ are the necessary critical points of $P_\D$. This is because the Chern number of the ground state changes by one across such a transition. Thus, the set of necessary critical points in this case is
\begin{align}
	\mcl N_\D\cap\{\phi_1 = \pi/2\} = \big\{\,&m_{22}^2+g_{21}^2 = m_{33}^2-m_{03}^2,\nonumber\\
	&g_{13} = g_{20} = 0\,\big\}.
\end{align}
On the other hand, the set of UQCPs, where the energy gap closes at $(q_x,q_y)\neq(0,0)$, is
\begin{align}\label{eq:2D_UD_phi1}
	\mcl U_\D\cap\{\phi_1 = \pi/2\} = \big\{&\vec h\in P_\D\ \big|\ g_{21}^2>m_{33}^2,\nonumber\\
	&m_{22} = m_{03} = g_{13} = g_{20} = 0\big\},
\end{align}
where $\vec h = (m_{22},g_{21}, m_{03}, m_{33}, g_{13}, g_{20})$. 

Although the points of $\mcl U_\D$ are UQCPs and do not separate different phases, they are not accidental. Within the subspace $\phi_1 = \pi/2$, where $\mcl U_\D$ has co-dimension two, they are encircled by loops of gapped Hamiltonians that carry a nontrivial topological index (see Appendix~\ref{appen:winding_number_2d_UPN}). Since this index cannot change while the gap stays open, such a loop cannot be contracted without crossing gapless points. Hence, the UQCPs cannot be removed by small $\mcl C$-preserving perturbations, even though they do not separate phases. In the full parameter space, $\mcl U_\D$ lies on the boundary of the metallic region, and the same loops enclose the metallic region instead.

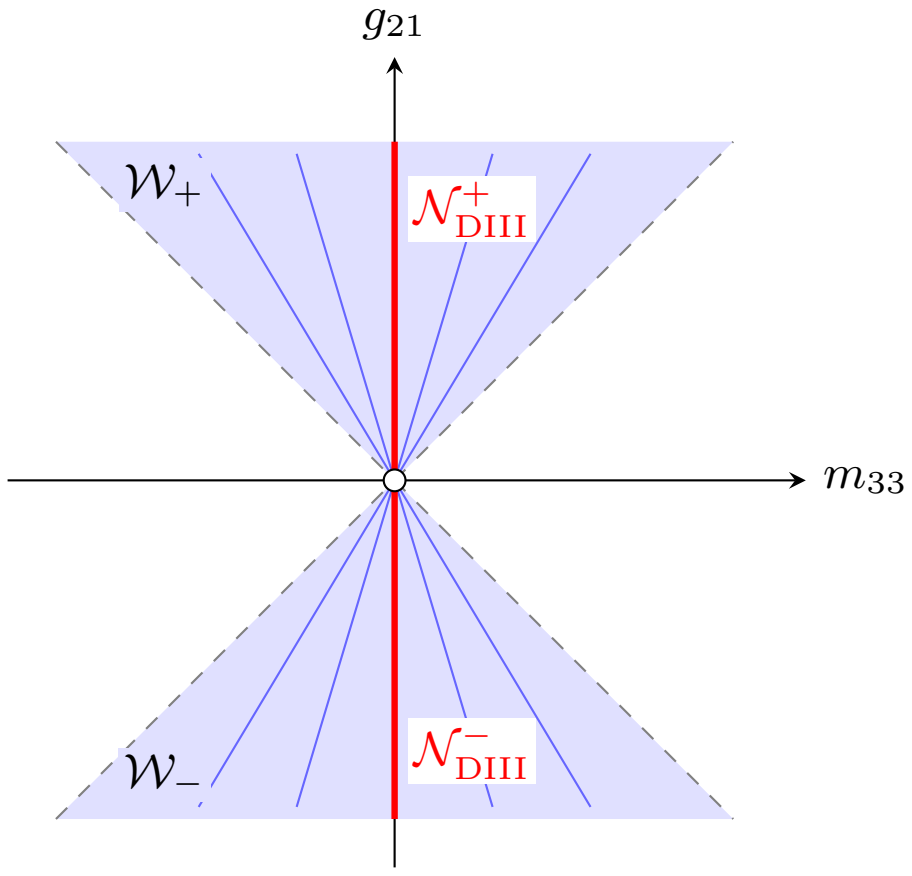
\begin{figure}[h!]
	\centering
	\begin{tikzpicture}[scale=1.6,>=stealth]
		\fill[blue!12] (0,0) -- (1.4,1.4) -- (-1.4,1.4) -- cycle;
		\fill[blue!12] (0,0) -- (1.4,-1.4) -- (-1.4,-1.4) -- cycle;
		\draw[gray,dashed] (-1.4,-1.4) -- (1.4,1.4);
		\draw[gray,dashed] (-1.4,1.4) -- (1.4,-1.4);
		\foreach \s in {-0.6,-0.3,0.3,0.6}{
			\draw[blue!60,thin] (0,0) -- ({1.35*\s},1.35);
			\draw[blue!60,thin] (0,0) -- ({1.35*\s},-1.35);}
		\draw[->] (-1.6,0) -- (1.7,0) node[right] {$m_{33}$};
		\draw[->] (0,-1.6) -- (0,1.75) node[above] {$g_{21}$};
		\draw[red,very thick] (0,0.03) -- (0,1.4);
		\draw[red,very thick] (0,-0.03) -- (0,-1.4);
		\fill[white] (0,0) circle (0.045); \draw[black] (0,0) circle (0.045);
		\node[red,fill=white,inner sep=1pt] at (0.32,1.12) {$\mcl N^+_{\mathrm{DIII}}$};
		\node[red,fill=white,inner sep=1pt] at (0.32,-1.12) {$\mcl N^-_{\mathrm{DIII}}$};
		\node[fill=blue!12,inner sep=1pt] at (-0.95,1.22) {$\mcl W_+$};
		\node[fill=blue!12,inner sep=1pt] at (-0.95,-1.22) {$\mcl W_-$};
	\end{tikzpicture}
	\caption{The wedge $\mcl W$ (shaded) in the $(g_{21},m_{33})$ plane. The rays $\mcl L_s^\pm$, $s\in(-1,1)$, are the leaves of the foliation; the leaves $s = 0$ (red) are $\mcl N_{\mathrm{DIII}}^\pm$. The origin $\mcl N_{\mathrm{DIII}}^{(0)}$ (open circle) is not part of $\mcl W$.}
	\label{fig:wedge}
\end{figure}

Coming back to the structure of the UQCP set,  we note that the $\mcl U_\D\cap\{\phi_1 = \pi/2\}$ region lies entirely in the $(g_{21},m_{33})$ plane (see Fig.~\ref{fig:wedge}), hence this is a 2-dimensional region of $P_\D$. This region contains $\mcl N_{\mathrm{DIII}}^+$ and $\mcl N_{\mathrm{DIII}}^-$ as shown in Fig.~\ref{fig:wedge}.

We now define this wedge-shaped region in the $(g_{21},m_{33})$ plane as
\begin{align}
	\mcl W = \big\{(g_{21},m_{33})\in\mathbb R^2\ \big|\ g_{21}^2>m_{33}^2\big\},
\end{align}
so that $\mcl U_\D\cap\{\phi_1 = \pi/2\} = \mcl W\times\{0\}$, where $0$ stands for $m_{22} = m_{03} = g_{13} = g_{20} = 0$. Clearly, $\mcl W$ has two connected parts,
\begin{align}
	\mcl W_+ = \{g_{21}>|m_{33}|\}\qquad\text{and}\qquad \mcl W_- = \{g_{21}<-|m_{33}|\}.
\end{align}
The coordinates on $\mcl W_+$ can be written as
\begin{align}
	\mcl W_+ = \big\{(t,\,st)\ \big|\ t\in\mathbb R_+,\ s\in(-1,1)\big\},
\end{align}
and similarly,
\begin{align}
	\mcl W_- = \big\{(t,\,st)\ \big|\ t\in\mathbb R_-,\ s\in(-1,1)\big\}.
\end{align}
With this parametrization, we clearly see that $\mcl W_+$ is foliated by the rays
\begin{align}
	\mcl L_s^+ = \big\{(t,\,st)\ \big|\ t\in\mathbb R_+\big\}\cong\mathbb R_+,\qquad s\in(-1,1),
\end{align}
and $\mcl N_{\mathrm{DIII}}^+\ (\cong\mathbb R_+)$ is one of the leaves. The leaves of this foliation are parametrized by $s$, and $\mcl N_{\mathrm{DIII}}^+ = \mcl L_0^+$ corresponds to $s = 0$.
Similarly, $\mcl W_-$ is foliated by the rays $\mcl L_s^-\cong\mathbb R_-$, and the leaf $\mcl N_{\mathrm{DIII}}^- = \mcl L_0^-$ appears at $s = 0$ (see Fig.~\ref{fig:wedge}).
\added{The point $\mcl N^{(0)}_{\mathrm{DIII}}$ is not in $\mcl W$; it lies on $\tilde{\mcl N}_\D$. The edges $s = \pm1$ of the wedge, $|g_{21}| = |m_{33}|$, also lie on $\tilde{\mcl N}_\D$: there the Fermi circle shrinks to $\vec q = 0$.}

\paragraph{The case $\phi_1\neq\pi/2$:}
Now we move on to discuss the case $\phi_1\neq\pi/2$. In this case as well, we get two kinds of gapless points in $P_\D$. The $(q_x,q_y) = (0,0)$ gap-closing points are the necessary critical points. But, unlike the previous case, the points that are gapless at a momentum $(q_x,q_y)\neq(0,0)$ form a metallic region in $P_\D$. Interestingly, part of the critical points with the gap closing at $(q_x,q_y) = (0,0)$ lies within the metallic region. 

The points where the gap closes at $(q_x,q_y) = (0,0)$ satisfy the equation
\begin{align}
	m_{22}^2+m_{03}^2+g_{21}^2 = g_{13}^2+g_{20}^2+m_{33}^2 .
\end{align}
The \added{metallic} region, on the other hand, is
\begin{align}
	\big\{\, \vec h \in P_\D ~\mathrm{s.t.}~g^2>m_{22}^2+m_{03}^2\ \text{ and }\ g_{21}^2>m_{33}^2\,\big\}.
\end{align}
The boundary between the trivial and the metallic phase is given by
\begin{align}
	\mcl B_\D = \big\{\,\vec h\in P_\D ~\mathrm{s.t.}~g^2 = m_{22}^2+m_{03}^2\ \text{ and }\ g_{21}^2>m_{33}^2\,\big\}.
\end{align}


\paragraph{Foliation of $\mcl B_\D$:}
We now show that the boundary $\mcl B_\D$ is foliated by \added{copies of} $\mathbb R_+$ ($\cong \mcl N_\DIII^+$) \added{and} $\mathbb R_-$ ($\cong \mcl N_\DIII^-$).
For that, we notice that $\mcl B_\D$ can be written as
\begin{align}
	\mcl B_\D = \mcl W\times \mcl K,
\end{align}
where $\mcl W$ is the region in the $(g_{21},m_{33})$ plane defined before (Fig.~\ref{fig:wedge}) and
\begin{align}
	\mcl K = \big\{(m_{03},g_{13},g_{20},m_{22})\ \big|\ g_{13}^2+g_{20}^2 = m_{03}^2+m_{22}^2\big\}.
\end{align}
\added{($\mcl K$ is a cone over a torus $T^2$, with its apex at the origin.)}
Then we can set coordinates on $\mcl B_\D$ as
\begin{align}
	\mcl B_\D = \big\{(t,\,st,\,k)\ \big|\ t\in\mathbb R\setminus\{0\},\ s\in(-1,1),\ k\in \mcl K\big\}.
\end{align}
It is then clear that $\mcl B_\D$ is foliated by the \added{rays}
\begin{align}
	\added{\mcl L^\pm_{s,k} = \big\{(t,\,st,\,k)\ \big|\ t\in\mathbb R_\pm\big\}\cong\mathbb R_\pm,}\nonumber\\
	\added{(s,k)\in(-1,1)\times\mcl K .}
\end{align}
\added{The leaves $\mcl L^\pm_{0,0}$, at $s = 0$ and at the apex $k = 0$ of $\mcl K$, are $\mcl N^+_{\mathrm{DIII}}$ and $\mcl N^-_{\mathrm{DIII}}$.}
Hence, we prove our proposition in this case.

\subsubsection{Pencil viewpoint}
The foliation can be visualized by viewing the critical surfaces in the $(m_{22},g_{21},\Delta')$ space for different values of $(\phi_1,\phi_2)$.
When $\phi_1 = \pi/2$, we see that, depending on $\phi_2$, we get necessary and unnecessary critical points.
The UQCP surface \added{$\{m_{22} = 0,\ |g_{21}|\ge\Delta'\}$ (at $\phi_2 = 0,\pi$)} approaches the $g_{21}$ axis as $\Delta'\to0$ and falls on it. Thus, the foliation picture is clear in this case.
\begin{figure*}[!t]
  \centering
  \begin{tabular}{ccc}
    \includegraphics[width=0.31\textwidth]{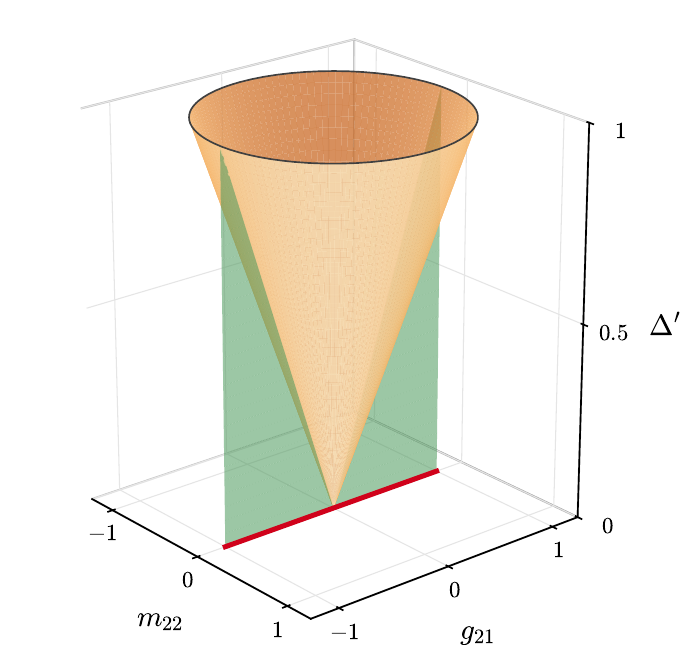} &
    \includegraphics[width=0.31\textwidth]{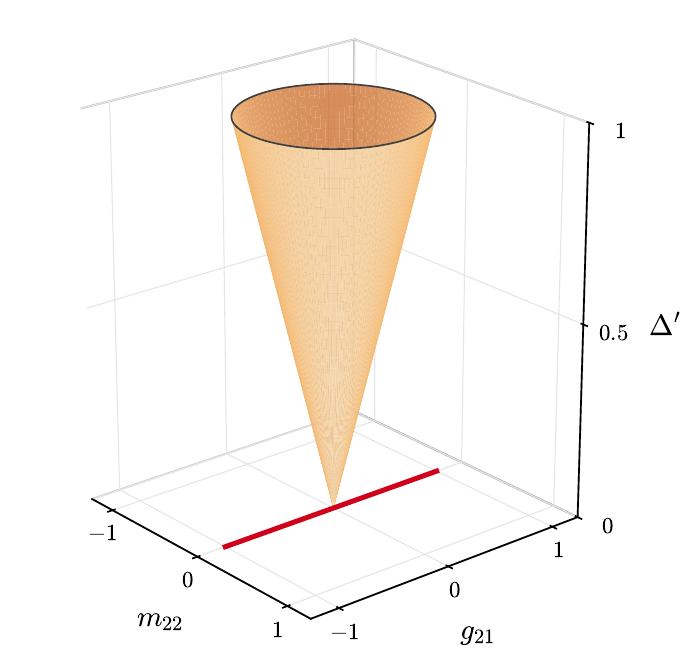} &
    \includegraphics[width=0.31\textwidth]{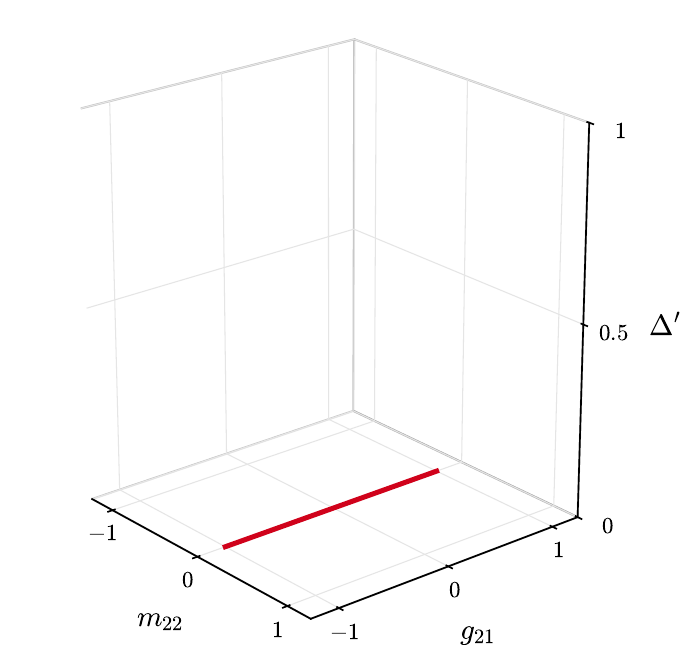} \\
    (a) & (b) & (c) \\[4pt]
    \includegraphics[width=0.31\textwidth]{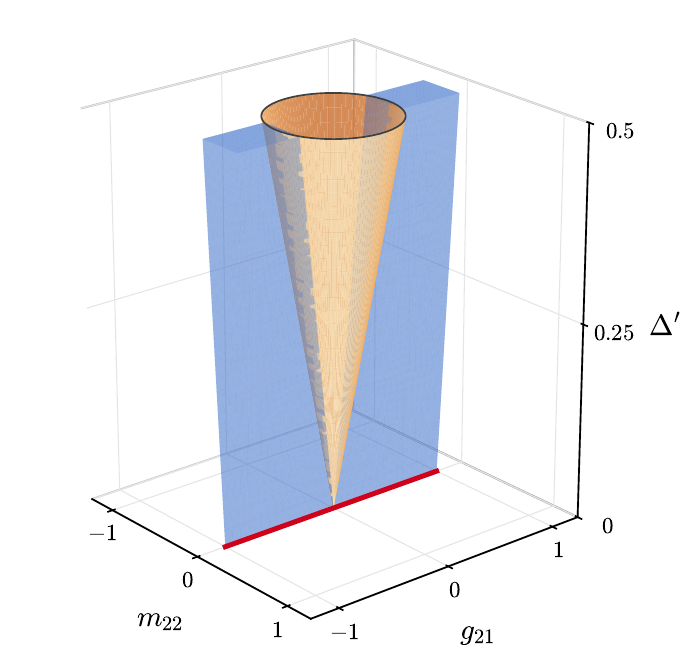} &
    \includegraphics[width=0.31\textwidth]{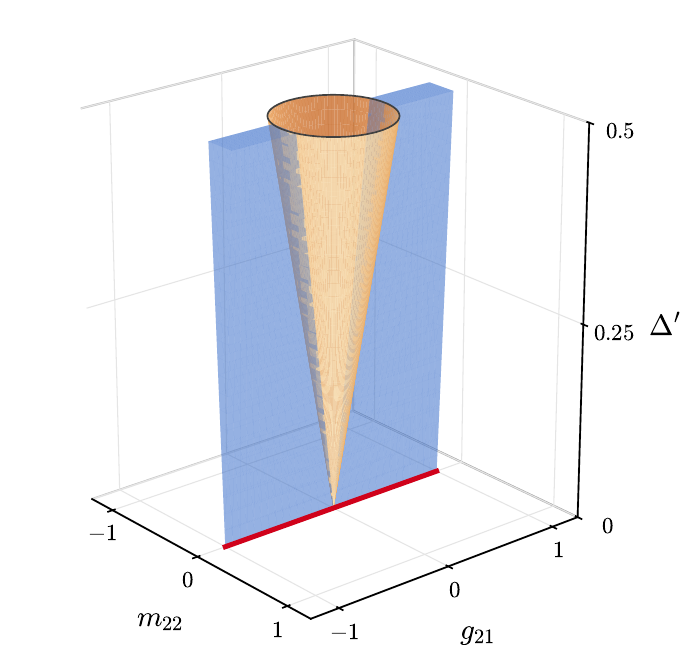} &
    \includegraphics[width=0.31\textwidth]{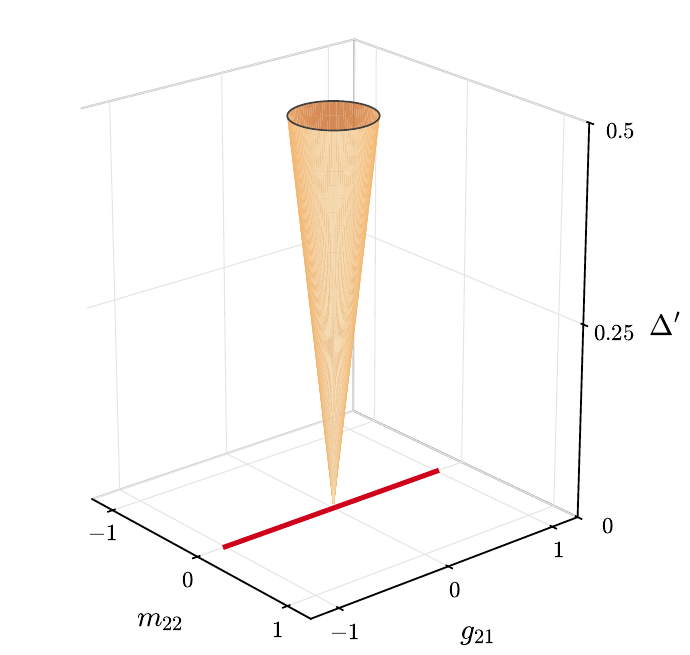} \\
    (d) & (e) & (f)
  \end{tabular}
  \caption{Phase diagram of the D-symmetric system in the $(m_{22},g_{21},\Delta')$ space.
(a)--(c) Phase diagram for $\phi_1 = \frac{\pi}{2}$.
(a) Phase diagram for $\phi_2 = 0$. This shows the conical phase boundary of D (orange) and the unnecessary critical points of D (green). The surface of unnecessary critical points contains the DIII phase boundary (shown by red line).
(b) Phase diagram for $\phi_2 = \frac{\pi}{6}$. There are no unnecessary critical points in this case.
(c) Phase diagram for $\phi_2 = \frac{\pi}{3}$. In this case, the full phase diagram is gapped, except the points on the DIII phase boundary.
(d)--(f) Phase diagram for $\phi_1 = \frac{3\pi}{8}$, $\alpha = 0$, while the value of $\phi_2$ differs. (d), (e), (f) correspond to $\phi_2 = 0,\frac{\pi}{10},\frac{2\pi}{10}$, respectively. The orange conical surfaces in (d), (e), (f) are necessary phase boundaries of the D-symmetric system (in (d), (e), outside the metallic region). The wedge-shaped region in (d), (e) represents the metallic phase in the phase diagram; in (f), there is no metallic region.}
  \label{fig:2D_UPN_Pencil}
\end{figure*}

For $\phi_1\neq\pi/2$, Fig.~\ref{fig:2D_UPN_Pencil}(d),(e) show that we get different metallic regions along with necessary phase boundaries, and in (f), the metallic region is absent. The width of the metallic region changes with the values of $(\phi_1,\phi_2)$.
\added{In the $(m_{22},g_{21},\Delta')$ space, the boundary $\mcl B_\D$ consists of the side walls
\begin{align}
	&m_{22} = \pm a\,\Delta',\qquad |g_{21}|>b\,\Delta',\nonumber\\
	&a = \sqrt{\cos^2\phi_1-\sin^2\phi_1\sin^2\phi_2},\quad b = \sin\phi_1|\cos\phi_2| .
\end{align}}
But in all the cases, the \added{side walls of these regions (the boundaries $\mcl B_\D$ with the trivial phase)} meet the $g_{21}$ axis, \added{since every plane $m_{22} = \pm a\Delta'$ contains the line $m_{22} = \Delta' = 0$}. This makes \added{the $g_{21}$ axis} the base locus of the pencil of \added{planes $m_{22} = \pm a\Delta'$, $a\in[0,1]$, which contain these boundaries. The member $a = 0$ is the UQCP plane of the $\phi_1 = \pi/2$ case.}
Thus, it is clear that the \added{boundaries between the metallic and trivial phases form a pencil whose base locus is the $g_{21}$ axis, $\mcl N_{\mathrm{DIII}}$, and $\mcl N^\pm_{\mathrm{DIII}}$ are leaves of their foliation.}

\section{\caseP}\label{sec:NPU}

In this section, we discuss examples in favor of Proposition~2 stated in Sec.~\ref{sec:intro}. We discuss three examples in the context of 0-, 1-, and 2-dimensional systems. 

\subsection{Example 1: 0-dimensional system with $S' = \DIII$ and $S = \D$}\label{sec:NPU-0D}
We now consider an example to demonstrate Proposition~2 with $S' = \DIII$ and the lower-symmetry class $S = \D$. For this, we take a quantum dot with four single-particle states and keep the system at half filling. The 4-component creation operator $\Psi^\dagger$ transforms under $\mcl{T}$, $\mcl{C}$ and $\mcl{S}$ as described by Eq.~\added{\eqref{eq:general_symmetry_conditions}}, where the matrices $\mathbf{U_T}$, $\mathbf{U_C}$ and $\mathbf{U_S}$ are given by
\begin{align}\label{eq:DIII_symmetry_matrices}
  &\mathbf{U_T} = i\Gamma_{20}, \nonumber\\
  &\mathbf{U_C} = \Gamma_{10}, \nonumber\\
  &\mathbf{U_S} = \Gamma_{30}.
\end{align}
The generic form of the non-interacting Hamiltonian in class D for such a system is
\begin{align}
  \mcl{H}_\text{D} = \mcl{H}_\text{DIII} + \mcl{H}',
\end{align}
where $\mcl{H}_\text{DIII}$ is the part of the Hamiltonian which is DIII-symmetric and $\mcl{H}'$ is symmetric only under the $\mcl{C}$ symmetry. For the system under consideration, the most general forms of these are
\begin{align}
  \mcl{H}_\text{DIII} & = \Psi^\dagger\left(h_{12}\Gamma_{12} + h_{22}\Gamma_{22}\right)\Psi, \label{eq:0D_DIII_Hamiltonian}\\
  \mcl{H}' & = \Psi^\dagger\left(h'_{30}\Gamma_{30} + h'_{31}\Gamma_{31} + h'_{02}\Gamma_{02} + h'_{33}\Gamma_{33}\right)\Psi, \label{eq:0D_D_Hamiltonian}
\end{align}
where $\vec h \equiv (h_{12}, h_{22}) \in \mathbb R^2$ and $\vec h' \added{\equiv} (h'_{30}, h'_{31}, h'_{02}, h'_{33}) \in \mathbb R^4$ are the parameters of the Hamiltonian. Thus, the parameter space, $P_\text{DIII}$, for the DIII-symmetric Hamiltonian is
\begin{align}
  P_\DIII = \{\vec h~\mathrm{s.t.}~ \vec h\in\mathbb{R}^2\},
\end{align}
and the parameter space for the D-symmetric Hamiltonian is
\begin{align}
  P_\D = \{(\vec h, \vec h') ~\mathrm{s.t.}~ \vec h \in\mathbb R^2, \vec h' \in \mathbb R^4\}.
\end{align}

\subsubsection{Critical points in $P_\DIII$ and $P_\D$}
\begin{figure}
    \centering
    \includegraphics[width=\linewidth]{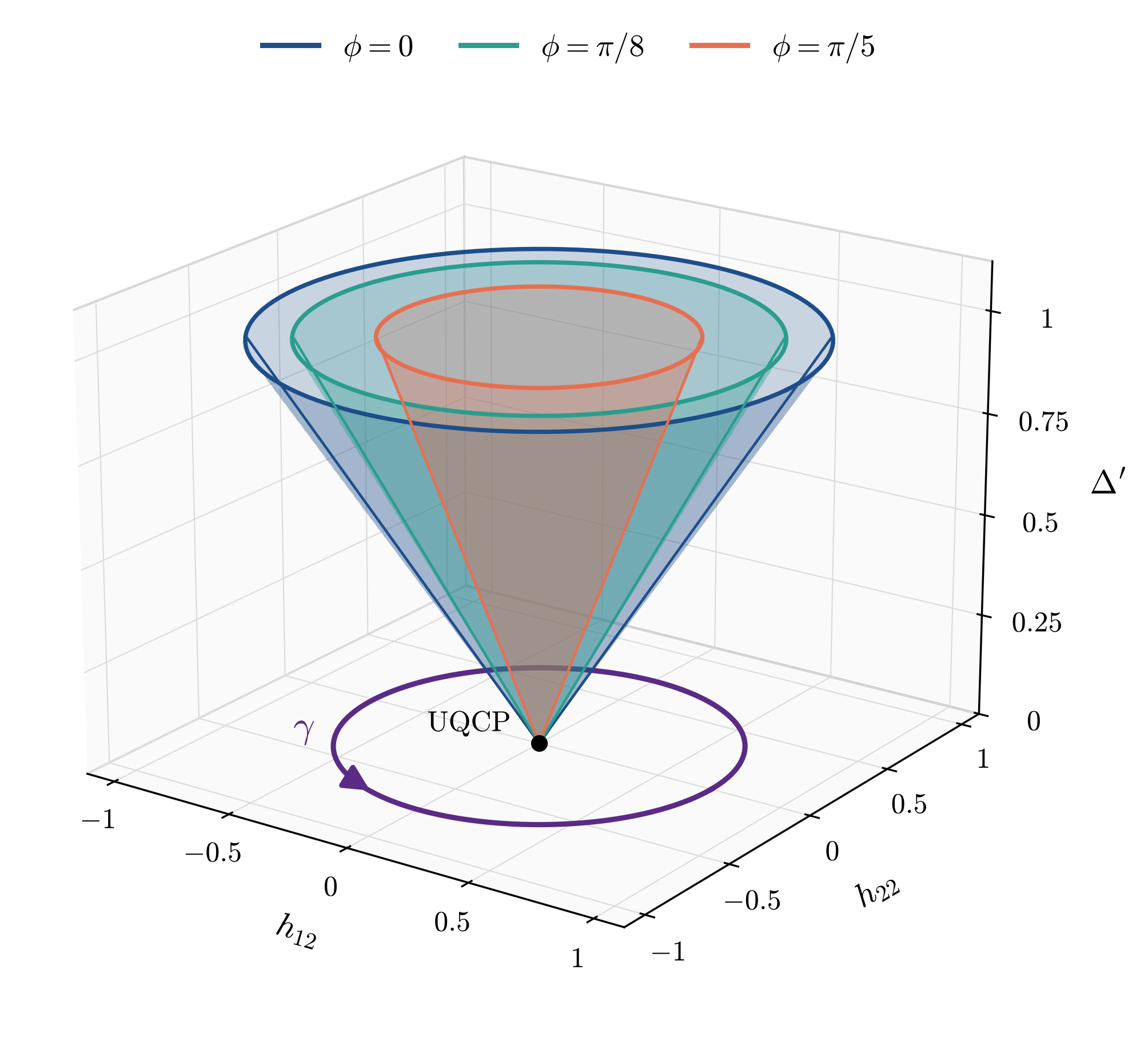}
    \caption{Pencil of necessary critical surfaces of the D-symmetric Hamiltonian in the $(\added{h_{12}},h_{22},\Delta')$ space, for $\phi = 0$, $\pi/8$, and $\pi/5$. The common tip of the cones is the DIII UQCP.}
    \label{fig:0D_D_pencil}
\end{figure}

The two matrices, $\Gamma_{12}$ and $\Gamma_{22}$, that appear in $\mcl{H}_\text{DIII}$ anticommute. \added{Hence, the single-particle energies are $\pm\sqrt{h_{12}^2+h_{22}^2}$, each doubly degenerate, and the} only critical point in $P_\text{DIII}$ is the origin $h_{12} = h_{22} = 0$. Thus,
\begin{align}
  \mcl{U}_\text{DIII} = \left\{ \vec h = (0,0) \right\}\added{\subset P_\DIII}.
\end{align}
Thus, $P_\text{DIII}$ hosts a single UQCP. This UQCP implies the existence of a topologically nontrivial family of Hamiltonians in $P_\DIII$. Indeed, the circular paths (shown in Fig.~\ref{fig:0D_D_pencil}) in the $\vec h$ plane around the UQCP are non-contractible. One can assign a topological invariant to such loops. These invariants are $2\mathbb Z$-valued~\cite{TeoKanePRB2010}. The invariant around the loop shown in Fig.~\ref{fig:0D_D_pencil} is 2 (see Appendix~\ref{appen:winding_number_0d_NPU}).

In the D-symmetric parameter space, on the other hand, \added{the single-particle energies of $\mcl H_\D$ are
\begin{align}
  \pm\left[\sqrt{h_{12}^2 + h_{22}^2 + h_{30}^{\prime 2}} \pm \sqrt{h_{31}^{\prime 2} + h_{02}^{\prime 2} + h_{33}^{\prime 2}}\,\right],
\end{align}
and hence} the set of critical points in $P_\D$ \added{is}
\begin{align}\label{eq:0D_D_critical_surface}
&\mcl N_\D = \{(\vec h, \vec h')\in P_\D \nonumber\\
& \qquad ~\mathrm{s.t.}~
  h_{12}^2 + h_{22}^2 + h_{30}^{\prime 2} = h_{31}^{\prime 2} + h_{02}^{\prime 2} + h_{33}^{\prime 2}\}.
\end{align}
To understand the geometry of this surface, we can look at the section of $\mcl N_\D$ with \added{the} $|\vec h|^2 + |\vec h'|^2 = \added{r^2}$ surface (with $r\geq 0$). Clearly, this section is $S^2\times S^2$ which \added{has} the equations
\begin{align}
    h_{12}^2 + h_{22}^2 + h_{30}^{\prime 2} = h_{31}^{\prime 2} + h_{02}^{\prime 2} + h_{33}^{\prime 2} = \added{r^2/2}.
\end{align}
\added{Each of these equations describes a two-sphere of radius $r/\sqrt2$, one in the $(h_{12},h_{22},h'_{30})$ space and the other in the $(h'_{31},h'_{02},h'_{33})$ space.}
Thus, the section of $\mcl N_\D$ at $r\neq0$ is $S^2\times S^2$, which, at $r = 0$, contracts to the point $(\vec h ,\vec h') = 0$. Thus, the critical surface $\mcl N_\D$ is $\mathrm{Cone}(S^2\times S^2)$. Clearly, $\mcl N_\D$ divides $P_\D$ into two disconnected parts which correspond to $h_{12}^2 + h_{22}^2 + h_{30}^{\prime 2} > h_{31}^{\prime 2} + h_{02}^{\prime 2} + h_{33}^{\prime 2}$ and $h_{12}^2 + h_{22}^2 + h_{30}^{\prime 2} < h_{31}^{\prime 2} + h_{02}^{\prime 2} + h_{33}^{\prime 2}$. Thus, $\mcl N _\D$ is a necessary critical surface in $P_\D$.

Now we note that the vertex of the cone is the UQCP of $\added{P_\DIII}$\added{, i.e., $\mcl U_\DIII$ embedded in $P_\D$ as $(\vec h,\vec h') = 0$}. Thus, we clearly see the ``pinching'' of $\mcl N_\D$ at $\mcl U_\DIII$, showing that Proposition~2 holds for this system.

\subsubsection{Pencil viewpoint}
The pinching phenomenon can be visualized by viewing the $\mcl{N}_\D$ surface as a pencil. For that, we first rewrite the parameters in $\mcl H'$ as
\begin{align}
  (h'_{31}, h'_{02}, h'_{33}) & = \Delta''\left(\cos\phi_1 \sin\phi_2,\, \sin\phi_1 \sin\phi_2,\, \cos\phi_2\right), \nonumber\\
  (\Delta'', h'_{30}) & = \Delta'\left(\cos\phi,\, \sin\phi\right),
\end{align}
where $\Delta'\geq0$, $\added{\phi_1\in [0,2\pi)}$\added{, $\phi_2\in[0,\pi]$} and $\phi \in \added{[-\pi/2,\pi/2]}$\added{, so that $\Delta''\geq 0$}. The section of $\mcl N_\D$ in the $(\vec h, \Delta')$ space for different values of the angles $(\phi_1, \phi_2, \phi)$ form\added{s} a conical surface with the \added{equation}
\begin{align}\label{eq:0D_D_pencil}
  h_{12}^2 + h_{22}^2 = \Delta'^2 \cos 2\phi.
\end{align}
\added{Note that Eq.~\eqref{eq:0D_D_pencil} does not depend on $\phi_1$ and $\phi_2$. Moreover, the cone is non-degenerate only for $|\phi|<\pi/4$; at $|\phi| = \pi/4$ it collapses to the line $\vec h = 0$, and for $\pi/4<|\phi|\leq\pi/2$ it reduces to the single point $\vec h = 0,~\Delta' = 0$.}
Thus, the set of critical surfaces in $(\vec h, \Delta')$ space form\added{s} a pencil where each member of the pencil is parametrized by $\added{\phi}$.
All these \added{members} are conical surfaces which have the vertex at $\vec h = 0, \Delta' = 0$. Thus, the base locus of the pencil is the UQCP of $P_\DIII$. Also, all the members of the pencil have pinching which reflects the pinching of $\mcl N_\D$.

\subsection{Example 2: 1-dimensional system with $S' = \CI$ and $S = \AIII$}\label{sec:NPU-1D}
For the second example in favor of Proposition~2, we take $S' = \CI$ and $S = \AIII$ to be the higher and lower symmetry classes. We consider a 1-dimensional lattice with two orbitals at each site. The creation operator, $\Psi^\dagger_I$, corresponding to the two states at the site $I$ has the transformation as shown in Eq.~\eqref{eq:general_symmetry_conditions}, with the symmetry matrices given by
\begin{align}
	\mathbf{U_T} = \sigma_1,\qquad
	\mathbf{U_C} = i\sigma_2,\qquad
	\mathbf{U_S} = \sigma_3 .
\end{align}
The generic form of a non-interacting Hamiltonian with translation symmetry for such a system in class AIII is
\begin{align}\label{eq:1D_AIII_Hamiltonian}
	\mcl H_{\mathrm{AIII}} = \mcl H_{\mathrm{CI}}+\mcl H',
\end{align}
where $\mcl H_{\mathrm{CI}}$ is the part of the Hamiltonian which is symmetric under $\mcl T$, $\mcl C$, $\mcl S$ symmetries and $\mcl H'$ is symmetric only under $\mcl S$ symmetry. For this system, the most general form of $\mcl H_{\mathrm{CI}}$ with translation symmetry by one lattice unit and with up to nearest-neighbor hopping is
\begin{align}\label{eq:CI_Hamiltonian}
	\mcl H_{\mathrm{CI}}& = \sum_I\Big\{\Psi^\dagger_I\left(\mu_1\sigma_1+\mu_2\sigma_2\right)\Psi_I
	+ \nonumber\\
&\qquad \qquad\left[\Psi^\dagger_{I+1}\left(t_1\sigma_1+t_2\sigma_2\right)\Psi_I+\text{h.c.}\right]\Big\},
\end{align}
and
\begin{align}\label{eq:Hprime_AIII}
	\mcl H' = \sum_I\left[\Psi^\dagger_{I+1}\left(it_1'\sigma_1+it_2'\sigma_2\right)\Psi_I+\text{h.c.}\right],
\end{align}
where $\vec \mu \equiv (\mu_1,\mu_2)$, $\vec t \equiv (t_1, t_2)$, $\vec t' \equiv (t_1',t_2') \in \mathbb R^2$ are the parameters of the Hamiltonian.

It is interesting to note that we can make an on-site unitary transformation on $\mcl H_\AIII$ so that $t_2 = 0$ after the transformation\added{ (for $\vec t\neq0$, the transformation $\Psi_I\to e^{i\phi\sigma_3/2}\Psi_I$ rotates $\vec\mu$, $\vec t$ and $\vec t'$ by the same angle $\phi$ and commutes with $\mathbf{U_S}$)}. Thus, without loss of generality, we take $t_2 = 0$. Also, we set $t_1 = 1$ as the overall energy scale. Thus, we set
\begin{align}\label{eq:1d_NPU_gauge_choice}
    \vec t = (1,0),
\end{align}
for all the calculations. With this, the parameter space for the CI-symmetric Hamiltonian is
\begin{align}
	P_{\mathrm{CI}} = \mathbb R^2 \ni \vec \mu,
\end{align}
and that for the AIII-symmetric Hamiltonian is
\begin{align}
	P_{\mathrm{AIII}} = \{(\vec \mu, \vec t')~\mathrm{s.t.}~ \vec \mu, \vec t' \in \mathbb R^2\} \cong \mathbb R^4.
\end{align}
\added{We identify $P_\CI$ with the slice $\vec t' = 0$ of $P_\AIII$.}

\subsubsection{Critical points in $P_\CI$ and $P_\AIII$ and pinching}
\begin{figure}
    \centering
    \includegraphics[width=\linewidth]{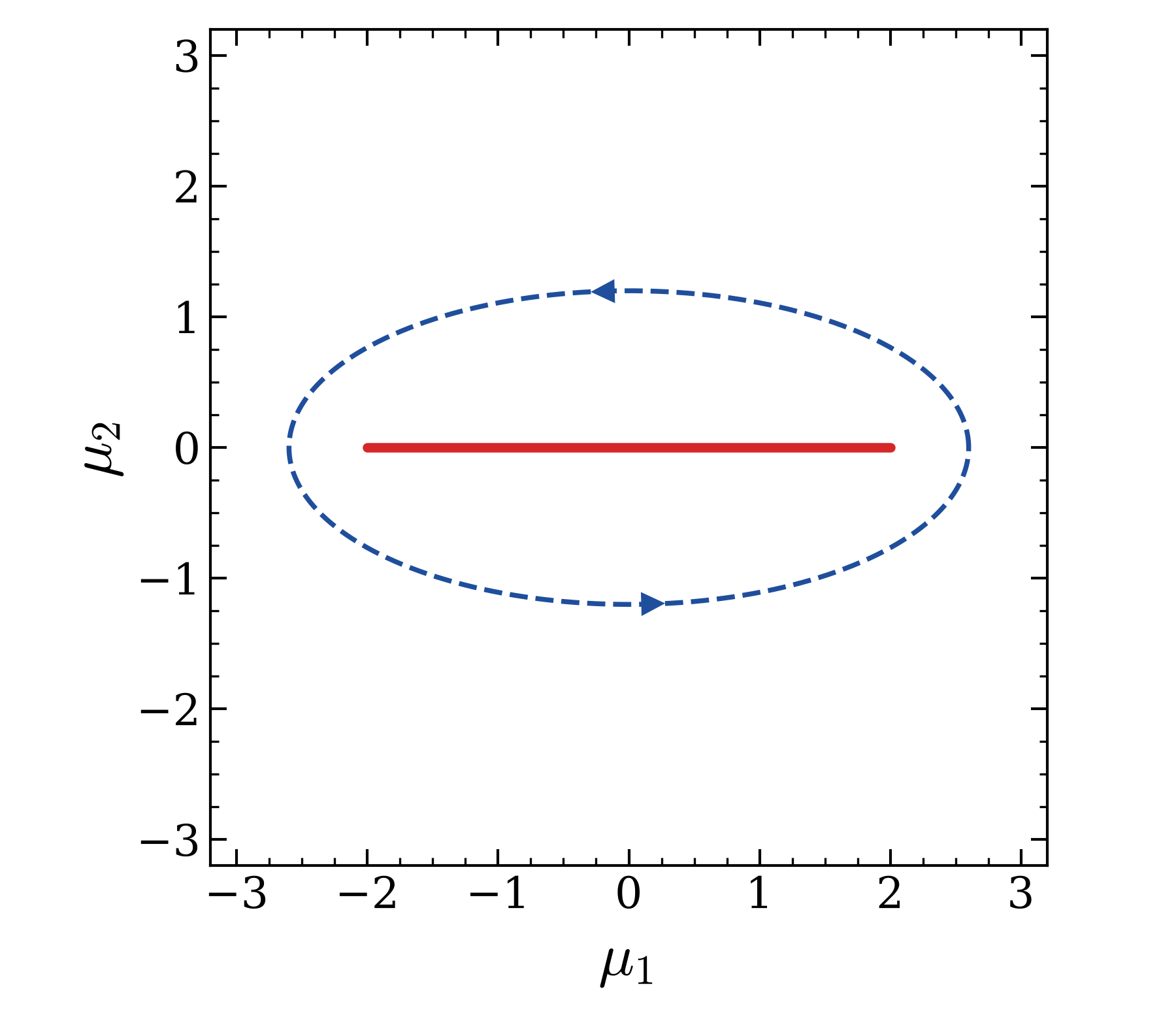}
    \caption{CI critical line in the $(\mu_1,\mu_2)$ plane for $t_1 = 1,t_2 = 0$. The whole line resides in a single gapped phase of the CI system.}
    \label{fig:CI_line}
\end{figure}

The set of critical points of $\mcl H_{\mathrm{CI}}$ is (Appendix~\ref{appen:1d_NPU})
\begin{align}\label{eq:U_CI}
	\mcl U_{\mathrm{CI}} = \left\{(\mu_1,0)\in P_\CI ~\mathrm{s.t.}~\mu_1^2\le4\right\}.
\end{align}
This represents a co-dimension-1, but bounded manifold in $P_{\mathrm{CI}}$ (Fig.~\ref{fig:CI_line}). Clearly, $\mcl U_\CI$ are unnecessary critical points. The loops in the $(\mu_1,\mu_2)$ plane enclosing this line thus represent a topologically nontrivial family of Hamiltonians. This is indeed the case since the invariant around the loop shown in Fig.~\ref{fig:CI_line} is $N$, where $N$ is the number of lattice sites in the 1-dimensional lattice (Appendix~\ref{appen:winding_number_1d_NPU}).

The condition for criticality in $P_\AIII$ depends on the value of $|\vec t\times \vec t'|$. To make this apparent, we write the critical points in $P_\AIII$ as (see Appendix~\ref{appen:1d_NPU} for details)
\begin{align}
    \mcl N_\AIII = \mcl N_\AIII^{(1)} \cup \mcl N_\AIII^{(2)},
\end{align}
where
\begin{align}
	 \mcl N_\AIII^{(1)} & =
    \{(\vec \mu, \vec t')~\mathrm{s.t.}~\left|\vec\mu\times\vec t\right|^2+\left|\vec\mu\times\vec t'\right|^2 = 4\left|\vec t\times\vec t'\right|^2 \nonumber\\
    & \qquad \qquad \mathrm{~and~} |\vec t \times \vec t'|\neq 0\},
\end{align}
is the set of critical points with $|\vec t  \times \vec t'| \neq 0$ and
\begin{align}
	 \mcl N_\AIII^{(2)} & =
    \{(\vec \mu, \vec t')~\mathrm{s.t.}~ |\vec t\times \vec t'| = |\vec \mu\times \vec t| = |\vec \mu\times \vec t'| = 0 \nonumber \\
    &\qquad \qquad \mathrm{and}~ |\vec\mu|^2 \leq 4(|\vec t|^2 + |\vec t'|^2)\}
\end{align}
are the critical points when $|\vec t \times \vec t'| = 0$.
For the choice of $\vec t$ in Eq.~\eqref{eq:1d_NPU_gauge_choice}, $\mcl N_\AIII^{(2)}$ can be written as
\begin{align}
	 \mcl N_\AIII^{(2)} & =
    \{(\vec \mu, \vec t')~\mathrm{s.t.}~ \mu_2 = t_2' = 0 ~\mathrm{and}~ |\mu_1| \leq 2\sqrt{1+t_1^{\prime 2}}\}.
\end{align}
Note that $\mcl U_\CI \subset \mcl N_\AIII^{(2)}$\added{; it is the $t_1' = 0$ section of $\mcl N_\AIII^{(2)}$}.

\begin{figure}[t]
    \centering
    \includegraphics[width=\linewidth]{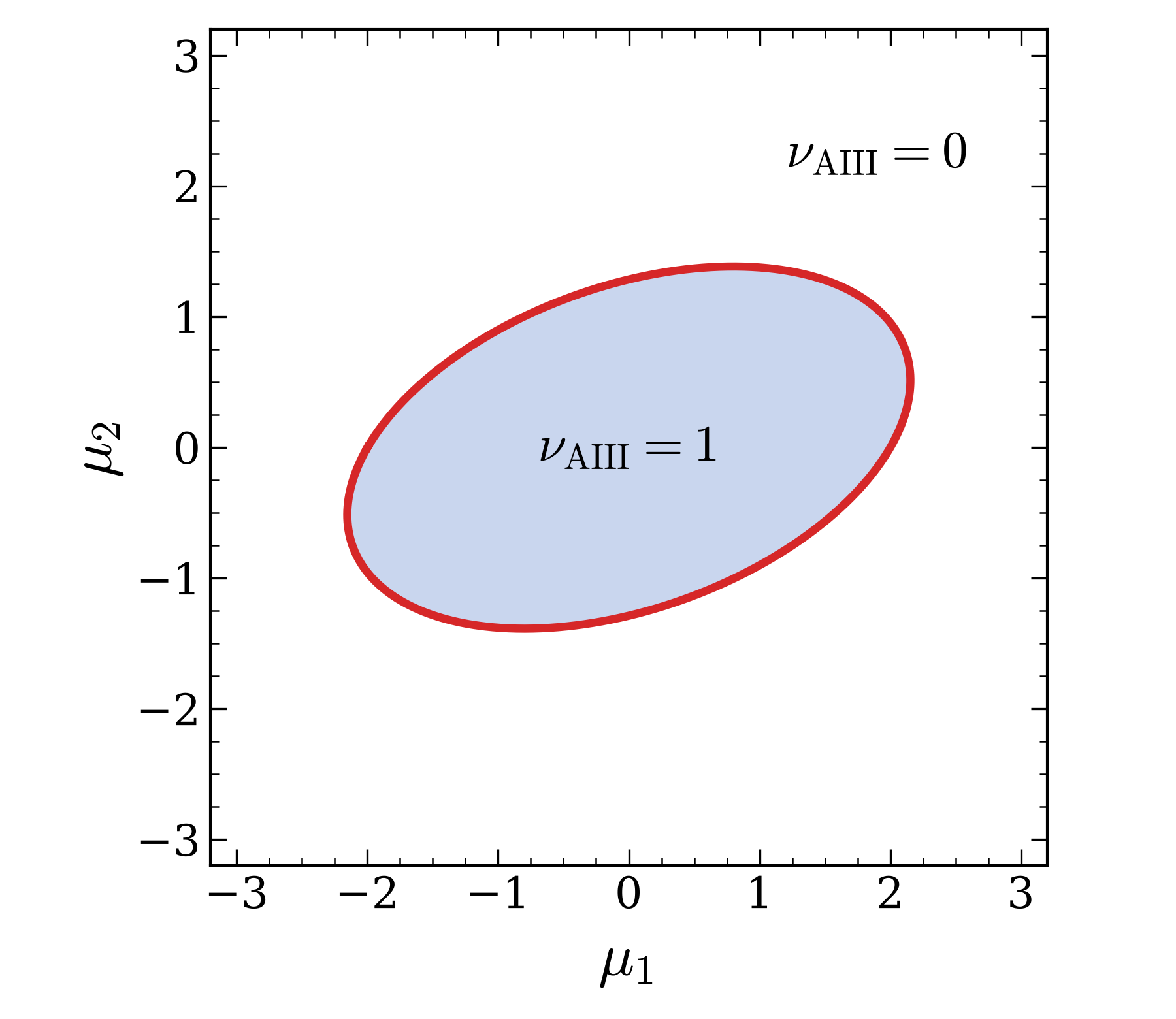}
    \caption{Section of the phase diagram in $(\mu_1,\mu_2)$ plane for $\Delta' = 0.8$,
    $\beta = \pi/3$. There are two types of gapped phases separated by the (red) elliptic critical boundary. The gapped phases have different topological invariants $\nu_\AIII$ (see Appendix~\ref{appen:1d_NPU} for details).}
    \label{fig:1d_NPU_elliptic_boundary}
\end{figure}

For each fixed $\vec t,\vec t'$ with $\left|\vec t\times\vec t'\right|\neq0$, the section of the critical surface in the $(\mu_1,\mu_2)$ plane is an ellipse (see Fig.~\ref{fig:1d_NPU_elliptic_boundary}). The inside part of the ellipse is a topologically nontrivial gapped phase of $\mcl H_\AIII$ and the outside part is the trivial phase.

As $\left|\vec t\times\vec t'\right|\to0$, the ellipse in the $\mu_1,\mu_2$ plane shrinks to a line segment $|\mu_1|\leq 2\sqrt{1+t_1^{\prime 2}}$\added{, $\mu_2 = 0$ (which is $|\mu_1|\leq2$, i.e.\ $\mcl U_\CI$, for $\vec t'\to0$)}. This represents a pinching of the critical surface along the $\mu_2$ direction. Thus, the set $\mcl N_\AIII^{(2)}$ is the set of singular points of $\mcl N_\AIII$.
In Appendix~\ref{appen:1d_NPU}, we calculate the gradients of the surface to prove the singularity rigorously. Since $\mcl U_\CI\subset \mcl N_\AIII^{(2)}$, $\mcl N_\AIII$ has pinching singularity on it, proving Proposition~2.

Interestingly, on the whole set of points of $\mcl N_\AIII^{(2)}$, the Hamiltonian has an extra U(1) symmetry:
\begin{align}
    \Psi_I \to e^{i \sigma_1 \theta} \Psi_I,
\end{align}
with $\theta\in [0,2\pi)$ being the parameter for the U(1) symmetry transformation. Thus, we see that the singular set of the critical surface $\mcl N_\AIII$ has extra microscopic symmetry.
\added{(On $\mu_2 = t_2' = 0$ every term of $\mcl H_\AIII$ is proportional to $\sigma_1$, which is why this U(1) is present; for a general $\vec t$ its generator is $\hat t\cdot\vec\sigma$. The symmetry holds on the whole plane $\mu_2 = t_2' = 0$, so it is necessary but not sufficient for a point to lie on $\mcl N_\AIII^{(2)}$.)}

\subsubsection{Pencil viewpoint}
To visualize the pinching of $\mcl N_\AIII$ at $\mcl U_\CI$, view the critical surface as a pencil. For that, we rewrite $\vec t'$ as
\begin{align}
	t_1',t_2' = \Delta'\cos\beta,\ \Delta'\sin\beta,
\end{align}
and view the section of $\mcl N_\AIII$ in the $(\mu_1,\mu_2,\Delta')$ space for different fixed values of $\beta$.
\begin{figure}
    \centering
    \includegraphics[width=\linewidth]{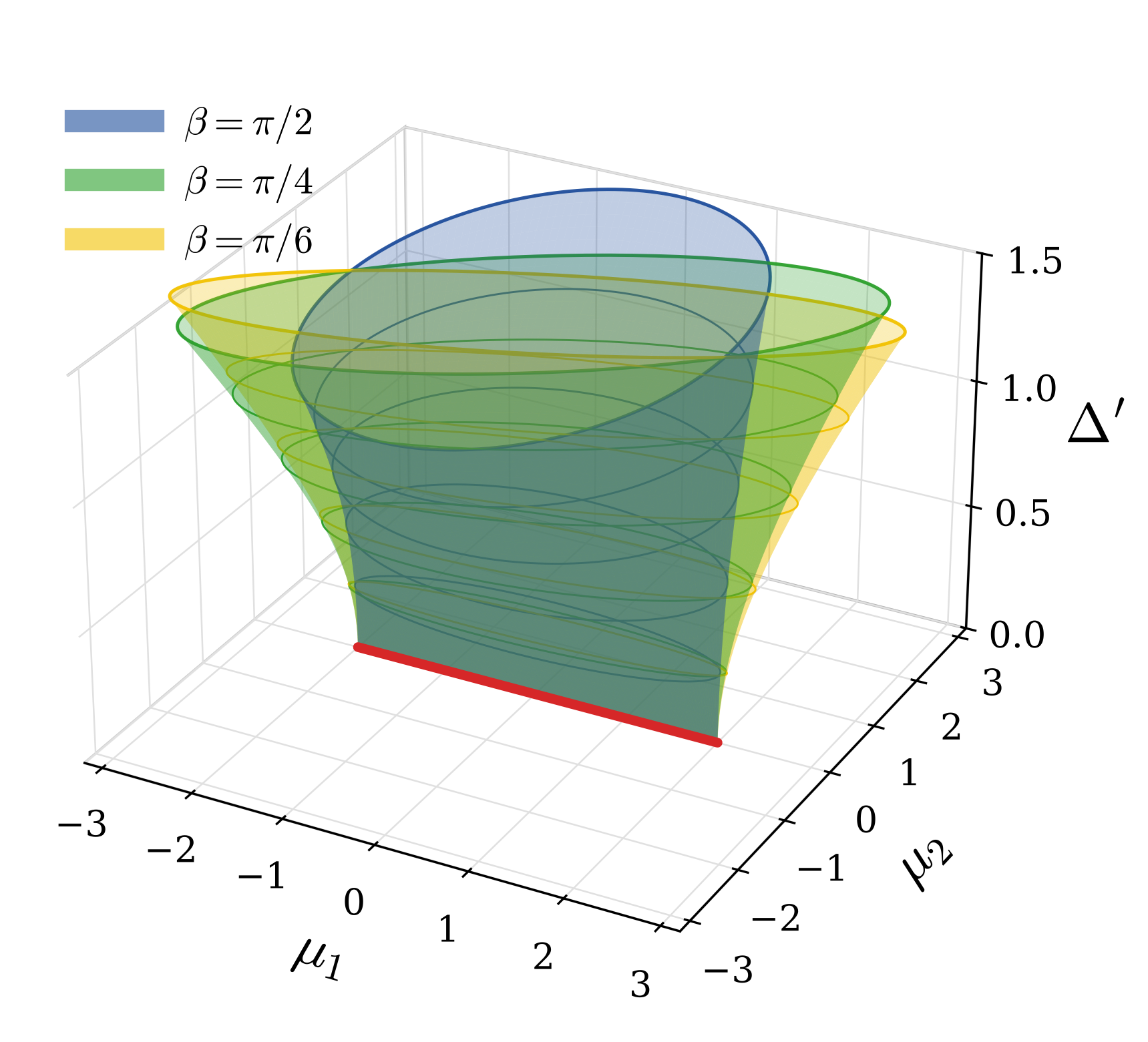}
    \caption{Pencil of AIII necessary critical surfaces in the
$(\mu_1,\mu_2,\Delta')$ space for $t_1 = 1, t_2 = 0$. The blue, green,
and yellow surfaces correspond to $\beta = \frac{\pi}{2},\frac{\pi}{4}$, and
$\frac{\pi}{6}$, respectively. The red line in the $(\mu_1,\mu_2)$ plane is
the CI critical line.}
    \label{fig:AIII_pencil}
\end{figure}
The set of such surfaces, parametrized by $\beta$, forms a pencil of critical surfaces. All the members of this pencil meet $\mcl U_\CI$ as $\Delta' \to 0$. Thus, the base locus of the pencil is $\mcl U_\CI$. Fig.~\ref{fig:AIII_pencil} shows such surfaces for different values of the angle $\beta$ when $t_1 = 1$, $t_2 = 0$.
We clearly see that these surfaces are pinched at $\mcl U_\CI$.

\subsection{Example 3: 2-dimensional system with $S' = \BDI$ and $S = \A$}\label{sec:NPU-2D}

As another example in support of Proposition~2, we consider a 2D system where the higher symmetry class is $S' = \BDI$ and the lower symmetry class is $S = \A$. As a realization of such a system, we consider a Dirac Hamiltonian in 2D, with the form of the Hamiltonian being
\begin{equation}\label{eq:2D_A_Hamiltonian}
	\mcl H_\A = \mcl H_0 + \mcl H_m^{\text{BDI}} + \mcl H'_m ,
\end{equation}
where
\begin{equation}\label{eq:2D_BDI_H0}
	\mcl H_0 = -i\int d^2x~ \psi^\dagger(\mathbf x)\left(\alpha_x\partial_x + \alpha_y\partial_y\right)\psi(\mathbf x)
\end{equation}
is the BDI-symmetric gapless Dirac Hamiltonian with the velocity set to 1. Here, $\psi(\mathbf x)$ are 4-component spinors, and $\alpha_x,\alpha_y$ are anticommuting matrices with
\begin{equation}
	\alpha_x = \Gamma_{02}, \qquad \alpha_y = -\Gamma_{21}\added{,}
\end{equation}
This Hamiltonian can be obtained as a low-energy theory of the $\pi$-flux lattice model on a square lattice (Appendix~\ref{appen:2d_NPU}).
The transformations of $\psi(\mathbf x)$ under the action of $\mcl T$ and $\mcl S$ symmetries are
\begin{align}
	&\mcl T~:~\mcl T \psi^\dagger(\mathbf x)\mcl T^{-1} = \psi^\dagger(\mathbf x),\\
	&\mcl S~:~\mcl S \psi^\dagger(\mathbf x)\mcl S^{-1} = \psi^T(\mathbf x)\Gamma_{03}.
\end{align}

The term $\mcl H_m^{\text{BDI}}$ in $\mcl H_\A$ contains mass terms which open up a gap in the spectrum and are BDI symmetric. The general form of this Hamiltonian is
\begin{equation}
	\mcl H_m^{\text{BDI}} = \int d^2x~ \psi^\dagger\left(m_{11}\Gamma_{11} + m_{31}\Gamma_{31}\right)\psi .
\end{equation}
Similarly, $\mcl H'_m$ contains the masses which \added{together} break all the symmetries, and has the form
\begin{equation}
	\mcl H'_m = \int d^2x~ \psi^\dagger\left(m_{03}\Gamma_{03} + m_{23}\Gamma_{23}\right)\psi .
\end{equation}
\added{Individually, the $\Gamma_{03}$ term preserves $\mcl T$ but breaks $\mcl S$, while the $\Gamma_{23}$ term preserves $\mcl S$ but breaks $\mcl T$; together they reduce the symmetry class to A.}
Thus, we have $P_{\text{BDI}} = \mathbb R^2 \ni (m_{11}, m_{31})$ as the parameter space for the BDI-symmetric Hamiltonian, and that for the A-symmetric Hamiltonian is $P_\A = \mathbb R^4 \ni (m_{11}, m_{31}, m_{03}, m_{23})$.

\textcolor{black}{Note that many other terms of the form $\psi^\dagger M\psi$ can be added to the BDI- and A-symmetric Hamiltonians, where $M$ does not anticommute with \added{at least one of} $\alpha_x$ and $\alpha_y$. The presence of these terms does not create new gapped phases in the system \added{near the UQCP discussed below; it can, however, open extended gapless regions. For example, the BDI-symmetric terms $\psi^\dagger(g_{01}\Gamma_{01}+g_{22}\Gamma_{22})\psi$ produce a gapless (Dirac semimetal) region $m_{11}^2+m_{31}^2<g_{01}^2+g_{22}^2$}. We do not consider the effect of such terms in our analysis; a short discussion of their effect is given in Appendix~\ref{appen:2d_NPU}.}

\subsubsection{Critical points and pinching}
The only critical point for the $\BDI$-symmetric Hamiltonian is
\begin{align}
    \mcl U_\BDI = \{(m_{11},m_{31}) = (0,0)\}.
\end{align}
Thu\added{s}, this is a UQCP in $P_\BDI$. The family of Hamiltonians along a loop around this critical point \added{is} thus topologically nontrivial. Such loops are characterized by a winding number of the map from $S^1$ to the space of 2-dimensional $\BDI$-symmetric gapped ground states. In Appendix~\ref{appen:winding_number_2d_NPU}, we show that the topological invariant for the loop shown in Fig\added{.}~\ref{fig:2D_BDI_fig_3} \added{is nontrivial}.

The equation for the critical surface of $\mcl H_\A$ is
\begin{equation}\label{eq:2D_A_critical}
	m_{11}^2 + m_{31}^2 + m_{03}^2 = m_{23}^2 .
\end{equation}
This is \added{a double cone, i.e., two copies of} $\mathrm{Cone}(S^2)$ \added{(one for $m_{23}>0$ and one for $m_{23}<0$)} with the vertex of that cone being the $m_{11} = m_{31} = m_{03} = m_{23} = 0$ point, which is also the UQCP of $P_\BDI$. Thus, we naturally see that the necessary critical surface is pinched at the UQCP of the BDI parameter space, verifying Proposition\added{~2} in this case.

\subsubsection{Pencil viewpoint}
The pinching can also be understood by viewing $\mcl N_\A$ \added{(the necessary critical surface in Eq.~\eqref{eq:2D_A_critical})} as a pencil, where the components of the pencil have a pinching singularity at $\mcl U_{\text{BDI}}$. For that, we redefine some of the parameters as
\begin{equation}\label{eq:2D_BDI_A_polar}
	(m_{23}, m_{03}) = \Delta'(\cos\phi, \sin\phi) \added{,\qquad \Delta'\geq 0,~\phi\in[0,2\pi)}.
\end{equation}
With this, we now view the $\mcl N_\A$ surface in the $(m_{11}, m_{31}, \Delta')$ space for different values of $\phi$. The equation for $\mcl N_\A$ in this space is
\begin{equation}\label{eq:2D_BDI_A_cone}
	m_{11}^2 + m_{31}^2 = \Delta'^2 \cos 2\phi .
\end{equation}
\begin{figure}
    \centering
    \includegraphics[width=\linewidth]{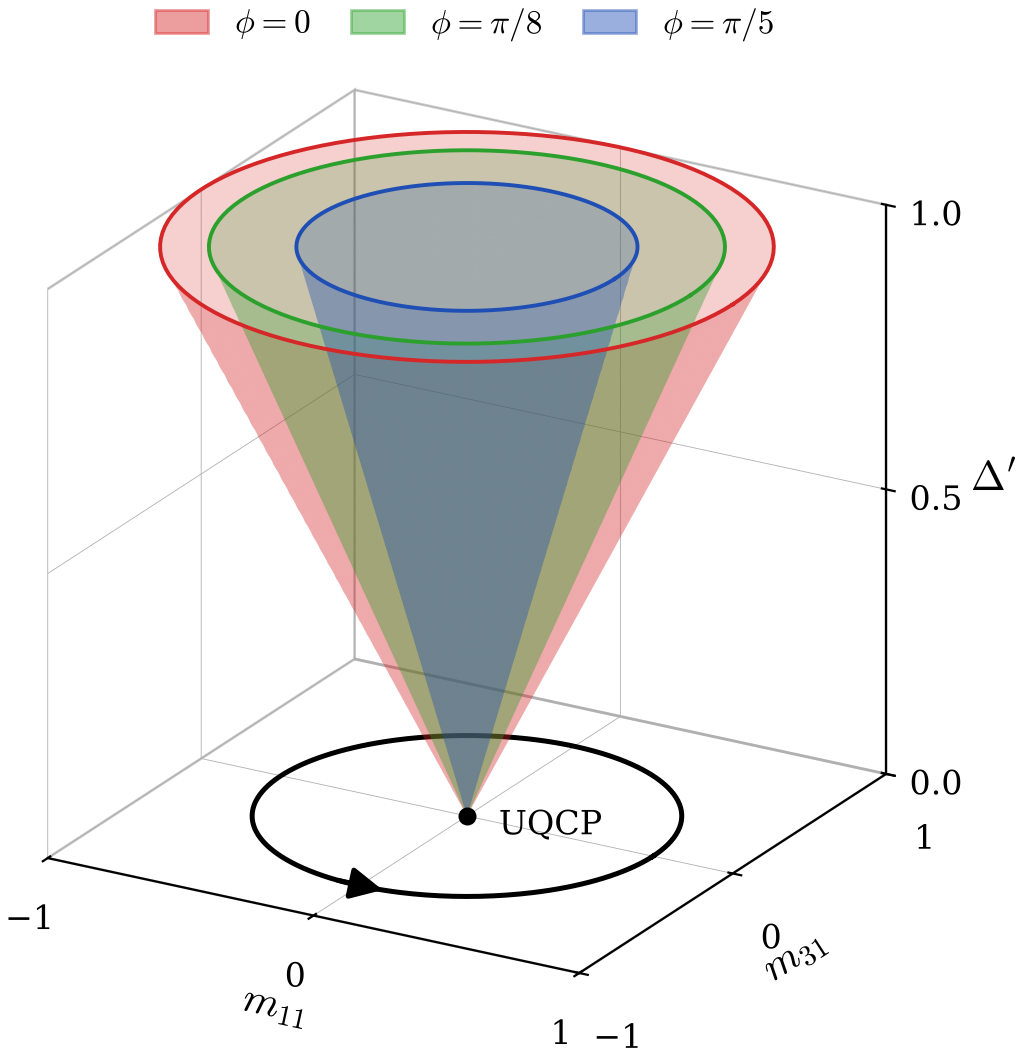}
    \caption{Pencil of necessary critical surfaces of the class-A Hamiltonian in the $(m_{11},m_{31},\Delta')$ space for $\phi = 0$, $\pi/8$, and $\pi/5$. The common tip of the cones is the BDI UQCP.}
    \label{fig:2D_BDI_fig_3}
\end{figure}
Thus, for all values of $\phi$ such that $\cos 2\phi > 0$, we get a conical surface in the $(m_{11}, m_{31}, \Delta')$ space, where each cone has its vertex at $m_{11} = m_{31} = \Delta' = 0$. \added{For $\cos2\phi = 0$ the surface degenerates to the $\Delta'$ axis, and for $\cos2\phi<0$ only the point $(m_{11}, m_{31}, \Delta') = (0,0,0)$ is critical. The values $\phi$ and $\phi+\pi$ give the two components of the double cone in Eq.~\eqref{eq:2D_A_critical}.)} Thus, each member of the pencil has a pinching at $\mcl U_{\text{BDI}}$. This is shown in Fig.~\ref{fig:2D_BDI_fig_3}.

\section{Discussion}\label{sec:discussion}
This work reveals deep connections between necessary and unnecessary
critical points, illustrated using free fermion systems, particularly the
geometry of critical surfaces in the parameter spaces. We believe that many
of the features found here are likely generic and will apply equally well
to systems with other UV degrees of freedom (not just fermions), to systems
with interactions, and even to phases and phase transitions involving
long-range entangled (topologically ordered) states. Exploring these ideas
is likely a fruitful and illuminating direction.

A point to be kept in mind is that although we have used examples from
``strong'' topological phases protected by stable homotopy, our results
should be equally well applicable to phases stabilized by unstable
homotopy~\cite{MooreRanWen2008PRL}.
Another interesting direction to explore is the application of these ideas
to average topological
phases~\cite{MaWang2023PRX,MaZhangBiChengWang2025PRX}. An important aspect not addressed in this work is the
presence of necessary multicritical points and how related unnecessary
critical points are connected with these; a direction well worth
exploring.

\begin{acknowledgments}
The authors thank Abhishodh Prakash and Siddharth Parameswaran for
illuminating discussions. This work is supported by ANRF, India.
\end{acknowledgments}

\clearpage
\onecolumngrid
\appendix

\section{Symmetry classes and the periodic table}
\label{app:table}
\setcounter{figure}{0}\renewcommand{\thefigure}{A\arabic{figure}}
\setcounter{table}{0}\renewcommand{\thetable}{A\arabic{table}}

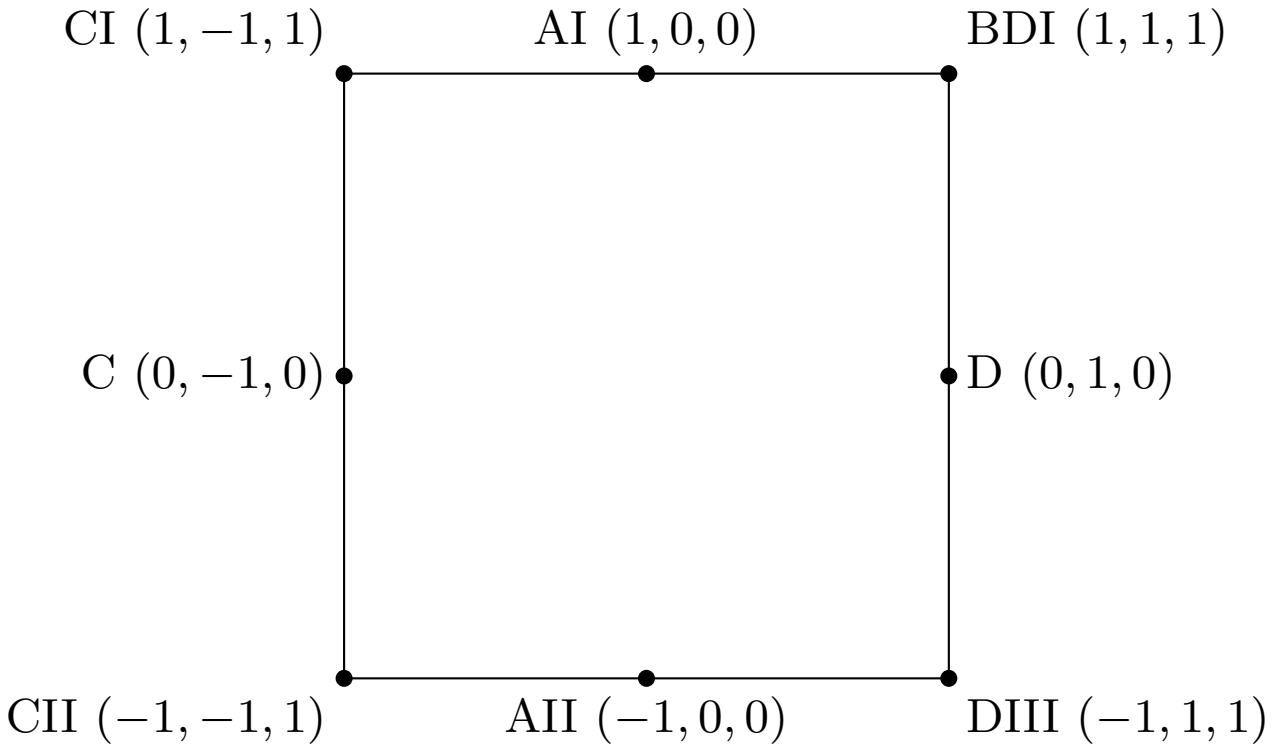
\begin{figure}[!htb]
\centering
\begin{tikzpicture}[scale=1.0,
  every node/.style={font=\small}]
  \draw (0,0) rectangle (4,4);
  \foreach \p in {(0,0),(2,0),(4,0),(0,2),(4,2),(0,4),(2,4),(4,4)}
    \fill \p circle (1.6pt);
  \node[above left]  at (0,4) {CI $(1,-1,1)$};
  \node[above]       at (2,4) {AI $(1,0,0)$};
  \node[above right] at (4,4) {BDI $(1,1,1)$};
  \node[right]       at (4,2) {D $(0,1,0)$};
  \node[below right] at (4,0) {DIII $(-1,1,1)$};
  \node[below]       at (2,0) {AII $(-1,0,0)$};
  \node[below left]  at (0,0) {CII $(-1,-1,1)$};
  \node[left]        at (0,2) {C $(0,-1,0)$};
\end{tikzpicture}
\caption{The eight real symmetry classes with their signatures
$(\mathcal{T}^2,\mathcal{C}^2,\mathcal{S})$; a zero means that the
corresponding symmetry is absent. The two complex classes are A $(0,0,0)$
and AIII $(0,0,1)$.}
\label{fig:classes}
\end{figure}

Of the ten classes, two are complex classes, A $(0,0,0)$ and AIII
$(0,0,1)$. The remaining eight real symmetry classes and their signatures
are shown in Fig.~\ref{fig:classes}. The classification of gapped free
fermion phases in each class is summarized in Table~\ref{tab:periodic}.

\begin{table}[!htb]
\caption{The ten Altland--Zirnbauer symmetry classes, their signatures
$(\mathcal{T}^2,\mathcal{C}^2,\mathcal{S})$ (a zero means that the
symmetry is absent), and the classification of gapped free fermion phases
in spatial dimensions $d = 0,\dots,3$~\cite{Kitaev2009AIPConference,Schnyder1008PRB,Ryu2010NJP}.
The pattern repeats with period 2 in $d$ for the complex classes and
period 8 for the real classes.}
\label{tab:periodic}
\begin{ruledtabular}
\begin{tabular}{lccccccc}
Class & $\mathcal{T}^2$ & $\mathcal{C}^2$ & $\mathcal{S}$
      & $d = 0$ & $d = 1$ & $d = 2$ & $d = 3$ \\
\hline
A    &  0 &  0 & 0 & $\mathbb{Z}$   & 0 & $\mathbb{Z}$ & 0 \\
AIII &  0 &  0 & 1 & 0 & $\mathbb{Z}$ & 0 & $\mathbb{Z}$ \\
\hline
AI   & $+1$ &  0   & 0 & $\mathbb{Z}$   & 0 & 0 & 0 \\
BDI  & $+1$ & $+1$ & 1 & $\mathbb{Z}_2$ & $\mathbb{Z}$ & 0 & 0 \\
D    &  0   & $+1$ & 0 & $\mathbb{Z}_2$ & $\mathbb{Z}_2$ & $\mathbb{Z}$ & 0 \\
DIII & $-1$ & $+1$ & 1 & 0 & $\mathbb{Z}_2$ & $\mathbb{Z}_2$ & $\mathbb{Z}$ \\
AII  & $-1$ &  0   & 0 & $2\mathbb{Z}$ & 0 & $\mathbb{Z}_2$ & $\mathbb{Z}_2$ \\
CII  & $-1$ & $-1$ & 1 & 0 & $2\mathbb{Z}$ & 0 & $\mathbb{Z}_2$ \\
C    &  0   & $-1$ & 0 & 0 & 0 & $2\mathbb{Z}$ & 0 \\
CI   & $+1$ & $-1$ & 1 & 0 & 0 & 0 & $2\mathbb{Z}$ \\
\end{tabular}
\end{ruledtabular}
\end{table}

\section{Critical points for the 1D system in class D}
\setcounter{figure}{0}\renewcommand{\thefigure}{D\arabic{figure}}
\setcounter{table}{0}\renewcommand{\thetable}{D\arabic{table}}
\label{appen:1d_UPN}

In terms of the Fourier space variables defined as
\begin{align}
	\Psi^\dagger_{k,s}\equiv\frac{1}{\sqrt N}\sum_I e^{+ikI}\,\Psi^\dagger_{I,s}\qquad(\text{for } s = A,B),
\end{align}
the Hamiltonian $\mcl H_\D$ can be written as
\begin{align}
	\mcl H_\D = \sum_{k\in(-\pi,\pi]}\big[\Psi^\dagger_{k,A}\ \ \Psi^\dagger_{k,B}\big]\,h_D(k)\begin{bmatrix}\Psi_{k,A}\\ \Psi_{k,B}\end{bmatrix},
\end{align}
where
\begin{align}
	h_D(k) = \begin{bmatrix} w_A\sigma_3 & \mathbf Q(k)\\ \mathbf Q^\dagger(k) & w_B\sigma_3\end{bmatrix},
\end{align}
with
\begin{align}
	&\mathbf Q(k) = \mathbf M_a+\mathbf M_b\,e^{-ik},\nonumber\\
	&\mathbf M_a = it_1^{(a)}\sigma_1+it_2^{(a)}\sigma_2+t_3^{(a)}\sigma_3+it_0^{(a)}\sigma_0,\nonumber\\
	&\mathbf M_b = it_1^{(b)}\sigma_1+it_2^{(b)}\sigma_2+t_3^{(b)}\sigma_3+it_0^{(b)}\sigma_0 .
\end{align}
Then,
\begin{align}
	\det\big(h_D(k)\big) = \big|\det\mathbf Q(k)\big|^2+w_A^2w_B^2-w_Aw_B\,\mathrm{Tr}\big(\sigma_3\mathbf Q^\dagger\sigma_3\mathbf Q\big).
\end{align}
In terms of
\begin{align}
	&\alpha = \Big[\big(t_1^{(a)}\big)^2+\big(t_2^{(a)}\big)^2\Big]-\Big[\big(t_3^{(a)}\big)^2+\big(t_0^{(a)}\big)^2\Big],\nonumber\\
	&\beta = \Big[\big(t_1^{(b)}\big)^2+\big(t_2^{(b)}\big)^2\Big]-\Big[\big(t_3^{(b)}\big)^2+\big(t_0^{(b)}\big)^2\Big],\nonumber\\
	&g = t_1^{(a)}t_1^{(b)}+t_2^{(a)}t_2^{(b)}-t_3^{(a)}t_3^{(b)}-t_0^{(a)}t_0^{(b)},\nonumber\\
	&W = w_Aw_B,\nonumber\\
    &S = \alpha+\beta+W,
\end{align}
we have
\begin{align}
	\det\big(h_D(k)\big)& = W^2+2W\big(\alpha+\beta+2g\cos k\big)+\big|\alpha+2g\,e^{-ik}+\beta\,e^{-2ik}\big|^2\nonumber\\
	& = \big(2g+S\cos k\big)^2-\mcl E_1\sin^2k,
	\label{eq:det_hD}
\end{align}
where $\mcl E_1\equiv4\alpha\beta-S^2$.

\subsection{Gaplessness condition for $w_A = w_B = 0$}
For $W = 0$, the gap closes when $\det\mathbf Q(k) = 0$, i.e.\ when
\begin{align}
	\alpha+2g\,e^{-ik}+\beta\,e^{-2ik} = 0 .
\end{align}
For gapless points at $k = 0,\pi$, we have
\begin{align}
	k = 0:&\quad \alpha+\beta+2g = 0,\nonumber\\
	k = \pi:&\quad \alpha+\beta-2g = 0 .
\end{align}
For $k\neq0,\pi$, we have
\begin{align}
	\alpha+2g\cos k+\beta\cos2k& = 0,\nonumber\\
	2g\sin k+\beta\sin2k& = 0 .
\end{align}
This implies (for $\beta \neq 0$)
\begin{align}
	\cos k = -\frac{g}{\beta}\qquad\text{and}\qquad \alpha = \beta .
\end{align}
Then, $\alpha = \beta$ and $|g|<|\alpha|$. This produces the condition for the gapless points at $k\neq0,\pi$. If $\beta = 0$, this implies $\alpha = g = 0$. The whole spectrum is gapless at this point.

\subsection{Gaplessness condition for $w_Aw_B\neq0$}
In this case, for gaplessness at $k\neq0,\pi$, we need $\mcl E_1\geq0$, since otherwise $\det\big(h(k)\big)$ is never zero. Also, for $\mcl E_1\geq0$, we have
\begin{align}
	\det\big(h_D(k)\big) = \Big(2g+S\cos k-\sqrt{\mcl E_1}\sin k\Big)\Big(2g+S\cos k+\sqrt{\mcl E_1}\sin k\Big).
\end{align}
Writing $S = \Lambda\cos A$ and $\sqrt{\mcl E_1} = \Lambda\sin A$, with $\Lambda = \sqrt{S^2+\mcl E_1} = 2\sqrt{\alpha\beta}$, we have
\begin{align}
	\det\big(h_D(k)\big) = \big(2g+\Lambda\cos(k+A)\big)\big(2g+\Lambda\cos(k-A)\big).
\end{align}
Thus, for a gapless point we need
\begin{align}
	\cos(k\pm A) = -\frac{2g}{\Lambda}.
\end{align}
This implies the necessary and sufficient condition
\begin{align}
	4g^2\leq\Lambda^2\ \Rightarrow\ \mcl E_2\equiv\alpha\beta-g^2\geq0 .
\end{align}
Thus, for gaplessness at a generic momentum, we need
\begin{align}
	\mcl E_1\geq0\qquad\text{and}\qquad\mcl E_2\geq0 .
\end{align}

\subsection{Calculation of topological invariant of gapped phases}
To calculate the topological invariant of the gapped phases of the D-symmetric Hamiltonian, we first make a unitary basis change.
We define $\tilde\Psi_I = T\Psi_I$, where
\begin{align}
	T = \frac{1}{\sqrt2}\begin{pmatrix}1&1\\ i&-i\end{pmatrix}.
\end{align}
With this transformation, $\mcl C\tilde\Psi^\dagger_I\mcl C^{-1} = \tilde\Psi^T_I$, and the Hamiltonian takes the form
\begin{align}
	\mcl H_\D = \sum_k\big(\tilde\Psi^\dagger_{k,A},\tilde\Psi^\dagger_{k,B}\big)\big(i\mcl A(k)\big)\begin{pmatrix}\tilde\Psi_{k,A}\\ \tilde\Psi_{k,B}\end{pmatrix},
\end{align}
where $i\mcl A(k)$ is Hermitian and $\mcl A(k)$ is real antisymmetric at $k = 0,\pi$. The invariant is $\nu = \mathrm{sgn}\big[\mathrm{Pf}\,\mcl A(0)\,\mathrm{Pf}\,\mcl A(\pi)\big]$.

Here,
\begin{align}
	\mathrm{Pf}\big(\mcl A(k = 0)\big)& = \alpha+\beta+W+2g,\nonumber\\
	\mathrm{Pf}\big(\mcl A(k = \pi)\big)& = \alpha+\beta+W-2g .
\end{align}
Thus, the gapped part of the parameter space splits into four parts, depending on the signs of the two Pfaffians. Note that the strong invariant is given by the product of the signs. Thus, there are two trivial regions, where both Pfaffians have the same sign, and two topological regions, where they have opposite signs.

\subsection{Foliation}
Consider the $W = 0$ case. To get a geometric picture of the critical surface, we define the inner product $\eta(m_a,m_b)$ between two vectors in $\mathbb R^{2,2}$ as
\begin{align}
	\eta(m_a,m_b) = m_a^{(1)}m_b^{(1)}+m_a^{(2)}m_b^{(2)}-m_a^{(3)}m_b^{(3)}-m_a^{(4)}m_b^{(4)}\added{,}
	\label{eq:eta}
\end{align}
\added{where $m_{a} = (t_1^{(a)},t_2^{(a)},t_3^{(a)},t_0^{(a)})$ and $m_b = (t_1^{(b)},t_2^{(b)},t_3^{(b)},t_0^{(b)})$ collect the hoppings on the two bonds.} Then, \added{the variables $\alpha$, $\beta$ and $g$ are} given by
\begin{align}
	\eta(m_a,m_a) = \alpha,\qquad \eta(m_b,m_b) = \beta\qquad\text{and}\qquad \eta(m_a,m_b) = g\added{,}
	\label{eq:Gram}
\end{align}
\added{and the UQCPs are the points with $\alpha = \beta$ and $g^2<\alpha^2$.}
For $\alpha\beta-g^2\added{>0}$ \added{and $\alpha>0$}, $(m_a,m_b)$ then define a 2d plane in $\mathbb R^{2,2}$ with \added{positive} signature\added{, i.e.\ $\eta(f,f)>0$ for every nonzero $f$ in the plane spanned by $m_a$ and $m_b$.}

Thus, for a given $(\alpha,\beta,g)$ with $\alpha\beta-g^2>0$, the set of $(m_a,m_b)\in\mathbb R^{2,2}\times\mathbb R^{2,2}\cong\mathbb R^8$ \added{satisfying Eq.~\eqref{eq:Gram}, i.e.\ $\Phi^{-1}(\alpha,\beta,g)$,} is diffeomorphic to the set of transformations that keep Eq.~\eqref{eq:Gram} invariant. The most general such transformation is
\begin{align}
	m_a\to\Lambda m_a\qquad\text{and}\qquad m_b\to\Lambda m_b,
\end{align}
with $\Lambda\in O(2,2)$. Any two solutions of Eq.~\eqref{eq:Gram} are related by such a $\Lambda$.
But there is an $O(2)$ subgroup of $O(2,2)$ that \added{does not change $m_a$ and $m_b$: it acts only on the $\eta$-orthogonal complement of} the plane spanned by $m_a,m_b$\added{, which is a negative-definite plane}. Thus, the set of allowed transformations is $O(2,2)/O(2)$\added{, and $\Phi^{-1}(\alpha,\beta,g)\cong O(2,2)/O(2)$}.

We can actually set coordinates on $\Phi^{-1}(\alpha,\beta,g)$. For that, we note that any element $(m_a,m_b)$ in $\Phi^{-1}(\alpha,\beta,g)$ can be written as
\begin{align}
	m_a = (x_a,\,Ax_a),\qquad m_b = (x_b,\,Ax_b),
	\label{eq:graph}
\end{align}
\added{where $x_{a,b}\in\mathbb R^2$ are the $(t_1,t_2)$ components, $A$ is a real $2\times2$ matrix,}
with $\|A\|<1$ and
\begin{align}
	x_a^T(1-A^TA)\,x_a = \alpha,\qquad x_b^T(1-A^TA)\,x_b = \beta\added{,\qquad x_a^T(1-A^TA)\,x_b = g}.
	\label{eq:xGram}
\end{align}
\added{Here is why. A nonzero vector of the form $(0,y)$ has $\eta = -|y|^2<0$, so it cannot lie in the positive plane spanned by $m_a,m_b$. Hence two points of this plane cannot have the same $(t_1,t_2)$ components, and in the plane the $(t_3,t_0)$ components are a linear function of the $(t_1,t_2)$ components, $y = Ax$. Explicitly, $A = F_NF_P^{-1}$ with $F_P = [x_a\ x_b]$ and $F_N = [y_a\ y_b]$. Positivity, $\eta = |x|^2-|Ax|^2>0$ for all $x\neq0$, is the condition $\|A\|<1$. Equations~\eqref{eq:xGram} are Eq.~\eqref{eq:Gram} written with $\eta\big((x,Ax),(x',Ax')\big) = x^T(1-A^TA)\,x'$.}
Defining $z_a = \sqrt{1-A^TA}\;x_a$ and $z_b = \sqrt{1-A^TA}\;x_b$, we see that
\begin{align}
	z_a\cdot z_a = \alpha,\qquad z_b\cdot z_b = \beta,\qquad z_a\cdot z_b = g,
\end{align}
for $z_a,z_b\added{\in\mathbb R^2}$\added{, where $\cdot$ is the Euclidean dot product}.
Thus, for every $A$ with $\|A\|<1$, these equations define an $O(2)$ \added{worth of solutions: $z_a$ is any vector of length $\sqrt\alpha$ (a circle), and $z_b$ is one of the two vectors of length $\sqrt\beta$ at angle $\arccos\big(g/\sqrt{\alpha\beta}\big)$ from $z_a$. Equivalently, $[z_a\ z_b] = R\,G^{1/2}$ with $R\in O(2)$ and $G = \begin{pmatrix}\alpha&g\\ g&\beta\end{pmatrix}$}. Also, $A\in B^{4}$\added{, since the set of real $2\times2$ matrices with $\|A\|<1$ is an open, bounded, convex subset of $\mathbb R^4$, and hence diffeomorphic to the open 4-ball}. Hence,
\begin{align}
	\Phi^{-1}(\alpha,\beta,g)\cong B^4\times O(2).
\end{align}

Now for the UQCP surface $\mcl U_\D\cap\{\added{w_A = w_B = 0}\}$, we need $\Phi^{-1}(\alpha,\alpha,g)$ with $\alpha^2-g^2>0$, i.e.\ $(\alpha,\beta,g)$ in the wedge shown in Fig.~\ref{fig:1d_UPN_wedge} of the main text. \added{Take $\alpha>0$, i.e.\ the part $\widetilde{\mcl W}_+$ of the wedge.} Then $\Phi^{-1}(\alpha,\alpha,g)$ has \added{an} intersection with $\mcl N_\mathrm{DIII}$. Explicitly, this is given by the solution of
\begin{align}
	\big(t_1^{(a)}\big)^2+\big(t_2^{(a)}\big)^2 = \alpha = \big(t_1^{(b)}\big)^2+\big(t_2^{(b)}\big)^2,\qquad
	g = t_1^{(a)}t_1^{(b)}+t_2^{(a)}t_2^{(b)}\added{,}
\end{align}
\added{with $t_3^{(a,b)} = t_0^{(a,b)} = 0$.}
For $A\added{ = 0}$:
\begin{align}
	\Delta_a^2 = \Delta_b^2 = \alpha\quad\Rightarrow\quad\theta = \frac{\pi}{4},\qquad\text{and}\qquad \Delta_a\Delta_b\cos(\theta_a-\theta_b) = g.
\end{align}
Thus, this has \added{an} intersection \added{with} both $\mcl N^{(1)}_\mathrm{DIII}$ and $\mcl N^{(2)}_\mathrm{DIII}$\added{, since $\cos(\theta_a-\theta_b) = g/\alpha\in(-1,1)$ has one solution $\theta_a-\theta_b\in(0,\pi)$ and one in $(-\pi,0)$}.

The other elements can be obtained by
\begin{align}
	m_a& = \Big(\added{K_A^{-1}}\big(t_1^{(a)},t_2^{(a)}\big),\ A\,\added{K_A^{-1}}\big(t_1^{(a)},t_2^{(a)}\big)\Big),\nonumber\\
	m_b& = \Big(\added{K_A^{-1}}\big(t_1^{(b)},t_2^{(b)}\big),\ A\,\added{K_A^{-1}}\big(t_1^{(b)},t_2^{(b)}\big)\Big),
	\qquad \added{K_A = \sqrt{1-A^TA}},
	\label{eq:lift}
\end{align}
where $A$ is a\added{ real $2\times2$} matrix \added{with} $\|A\|<1$\added{, and $\big(t_1^{(a,b)},t_2^{(a,b)}\big)$ is a point of $\mcl N^{(1)}_\mathrm{DIII}\cup\mcl N^{(2)}_\mathrm{DIII}$}. Hence, the DIII critical surface is ``lifted up'' by the $A$ matrix. This proves that for each value of $A\in B^4$, we have a copy of $\mcl N^{(1)}_\mathrm{DIII}\cup\mcl N^{(2)}_\mathrm{DIII}$. \added{Every point of $\Phi^{-1}(\widetilde{\mcl W}_+)$ is obtained exactly once in this way. Given $(m_a,m_b)$, the matrix $A = F_NF_P^{-1}$ is fixed, and $K_A F_P$ gives back the DIII bonds, since they have the same $\alpha$, $\beta$, $g$ and $\alpha = \beta$, $g^2<\alpha^2$.} Thus,
\begin{align}
	\Phi^{-1}\big(\widetilde{\mcl W}\added{_+}\big)\added{\ \cong\ }\Big[\mcl N^{(1)}_\mathrm{DIII}\cup\mcl N^{(2)}_\mathrm{DIII}\Big]\times B^4,
\end{align}
where $\widetilde{\mcl W}\added{_+}$ is the \added{$\alpha>0$ part of the} wedge with $\alpha^2-g^2>0$ and $\alpha = \beta$ in $(\alpha,\beta,g)$ space. \added{By the same argument with the roles of the $(t_1,t_2)$ and $(t_3,t_0)$ components exchanged, $\Phi^{-1}(\widetilde{\mcl W}_-)\cong\big[\mcl N^{(1)}_{\mathrm{DIII}'}\cup\mcl N^{(2)}_{\mathrm{DIII}'}\big]\times B^4$.}

\subsubsection{Proof that metallic boundaries are foliations}

We now prove that the \added{outer parts of the} boundary between the metallic phase and the trivial phase \added{are} foliated by $\mcl N^{(1)}_\mathrm{DIII}\cup\mcl N^{(2)}_\mathrm{DIII}$. We prove this for $W=w_Aw_B<0$. In this case, the boundary \added{between the metallic phase and the trivial phase} is
\begin{align}
	\mcl B(W)=\Phi^{-1}\big(\mcl V^{(0)}_W\big)\cup\Phi^{-1}\big(\mcl V^{(1)}_W\big)\cup\Phi^{-1}\big(\mcl V^{(2)}_W\big),
\end{align}
as shown in the main text\added{, where $\Phi^{-1}$ is taken within the slice $w_Aw_B=W$ and the statements below refer to the hopping part}. Now, we show that $\Phi^{-1}\big(\mcl V^{(1)}_W\big)$ \added{and $\Phi^{-1}\big(\mcl V^{(2)}_W\big)$} are foliated by $\mcl N^{(1)}_\mathrm{DIII}\cup\mcl N^{(2)}_\mathrm{DIII}$, and \added{that} $\Phi^{-1}\big(\mcl V^{(0)}_W\big)$ is born out of the $\mcl A\equiv\Phi^{-1}(0,0,0)$ critical set.

To prove this, we first note that we can define diffeomorphisms
\begin{align}
	\delta^{(1)}_W:\ \mcl V^{(1)}_W\to\widetilde{\mcl W}_+\qquad\text{and}\qquad \delta^{(2)}_W:\ \mcl V^{(2)}_W\to\added{\widetilde{\mcl W}_+},
\end{align}
as
\begin{align}
	\delta^{(1)}_W(\alpha,\beta,g)=\big(\sqrt{\alpha\beta},\ \sqrt{\alpha\beta},\ g\big)\qquad\text{and}\qquad
	\delta^{(2)}_W(\alpha,\beta,g)=\added{\big(\sqrt{\alpha\beta},\ \sqrt{\alpha\beta},\ g\big)}.
\end{align}
\added{For $W<0$, both $\mcl V^{(1)}_W$ and $\mcl V^{(2)}_W$ lie in $\alpha,\beta>0$, and on them $\mcl E_1=0$ reads $\sqrt\alpha-\sqrt\beta=+\sqrt{|W|}$ and $-\sqrt{|W|}$, respectively. The condition $\alpha\beta-g^2>0$ is $|g|<\sqrt{\alpha\beta}$, so both maps land in $\widetilde{\mcl W}_+$. The inverse sends $(\gamma,\gamma,g)$ to the unique $(\alpha,\beta,g)$ with $\sqrt{\alpha\beta}=\gamma$ and $\sqrt\alpha-\sqrt\beta=\pm\sqrt{|W|}$. For $W>0$, the sets lie in $\alpha,\beta<0$, and the corresponding maps $(\alpha,\beta,g)\mapsto\big(-\sqrt{\alpha\beta},-\sqrt{\alpha\beta},g\big)$ land in $\widetilde{\mcl W}_-$.}

Now, we can define a map from \added{$\Phi^{-1}(\widetilde{\mcl W}_+)\to\Phi^{-1}\big(\mcl V^{(1)}_W\big)$} as follows. Take the element $(m_a,m_b)$ over $\delta_W(p)$\added{, $p=(\alpha,\beta,g)\in\mcl V^{(1)}_W$,} so that $\eta(m_a,m_a)=\eta(m_b,m_b)=\gamma$ \added{$=\sqrt{\alpha\beta}$} and $\eta(m_a,m_b)=g$. Then we rescale the vectors as
\begin{align}
	m'_a=\added{\Big(\frac{\alpha}{\beta}\Big)^{1/4}}m_a,\qquad m'_b=\added{\Big(\frac{\beta}{\alpha}\Big)^{1/4}}m_b.
\end{align}
This gives
\begin{align}
	\eta(m'_a,m'_a)=\added{\sqrt{\tfrac{\alpha}{\beta}}\,\sqrt{\alpha\beta}=}\ \alpha,\qquad \eta(m'_b,m'_b)=\added{\sqrt{\tfrac{\beta}{\alpha}}\,\sqrt{\alpha\beta}=}\ \beta,\qquad \eta(m'_a,m'_b)=g.
\end{align}
Then, $(m'_a,m'_b)$ is an element \added{of $\Phi^{-1}(p)\subset\Phi^{-1}\big(\mcl V^{(1)}_W\big)$}, or more precisely,
\begin{align}
	(m'_a,m'_b)\ \added{\in}\ \added{\Phi^{-1}(p)}.
\end{align}
This, thus, defines a diffeomorphism from the fibre over $\delta_W(p)$ to the fibre over $p$\added{; its inverse divides by the same positive factors}.

Now we notice that rescaling doesn't change the $A$ matrix corresponding to an element $(m_a,m_b)$, since
\begin{align}
	A=F_NF_P^{-1}=F'_N{F'_P}^{-1}\qquad\text{with}\quad \added{F'_P=(x'_a,x'_b),\ F'_N=(y'_a,y'_b)}\ \text{etc.}
\end{align}
\added{Indeed, $F'_{P,N}=F_{P,N}D$ with $D=\mathrm{diag}\big((\alpha/\beta)^{1/4},(\beta/\alpha)^{1/4}\big)$, so $F'_N{F'_P}^{-1}=F_NDD^{-1}F_P^{-1}=F_NF_P^{-1}$.}
Thus, $\added{\big((x_a,Ax_a),(x_b,Ax_b)\big)}\in\Phi^{-1}(\widetilde{\mcl W}_+)$ maps to $\added{\big((x'_a,Ax'_a),(x'_b,Ax'_b)\big)}$ in $\Phi^{-1}\big(\mcl V^{(1)}_W\big)$\added{, with the same $A$}. This defines a diffeomorphism
\begin{align}
	\Psi_W:\ \Phi^{-1}(\widetilde{\mcl W}_+)\to\Phi^{-1}\big(\mcl V^{(1)}_W\big)\added{,}
\end{align}
\added{which sends a pair over $q\in\widetilde{\mcl W}_+$ to the rescaled pair over $p=\big(\delta^{(1)}_W\big)^{-1}(q)$. Since $\delta^{(1)}_W$ is, each fibre map (rescaling) are one-to-one and onto, the $\Psi_W$ is also one-to-one and onto.}
Thus, $\Phi^{-1}\big(\mcl V^{(1)}_W\big)$ is foliated by \added{the} leaves $\Psi_W\big( \mcl L\big)$ where $A\in B^4$ and $\mcl L \cong \mcl N_\DIII^{(1)} \cup \mcl N_\DIII^{(2)}$ are the leaves in $\Phi^{(-1)}(\widetilde{\mcl W}_+)$. Also, we note that $\Psi_W$ \added{tends to the} identity as $W\to0^{-}$\added{, since $\sqrt\alpha-\sqrt\beta=\sqrt{|W|}\to0$ gives $\alpha,\beta\to\gamma$ and the rescaling factors tend to 1}. So, each leaf of $\Phi^{-1}\big(\mcl V^{(1)}_W\big)$ goes to the \added{corresponding} leaf of $\Phi^{-1}(\widetilde{\mcl W}_+)$ as $W\to0^-$, \added{and these leaves are copies of} $\mcl N^{(1)}_\mathrm{DIII}\cup\mcl N^{(2)}_\mathrm{DIII}$. \added{The same construction with $\delta^{(2)}_W$ applies to $\Phi^{-1}\big(\mcl V^{(2)}_W\big)$.} Hence, we prove that the \added{outer parts $\Phi^{-1}\big(\mcl V^{(1,2)}_W\big)$ of the} boundary of \added{the} metal \added{are} foliated by \added{the} DIII critical surface.

\section{Lattice model for the four-component DIII Dirac theory in 2-dimensions}\label{appen:2d_UPN}
We place four fermionic orbitals at each site of a square lattice, so that each unit cell contains a single site. At the site at position $\mbf R$, we denote the creation operators by $\Psi^\dagger(\mbf R)=\big(\Psi^\dagger_1(\mbf R),\Psi^\dagger_2(\mbf R),\Psi^\dagger_3(\mbf R),\Psi^\dagger_4(\mbf R)\big)$. Under the action of the symmetries, these operators transform as
\begin{align}
	\mcl T~:~\mcl T\,\Psi^\dagger(\mbf R)\,\mcl T^{-1}&=\Psi^\dagger(\mbf R)\,(i\Gamma_{02}),\\
	\mcl C~:~\mcl C\,\Psi^\dagger(\mbf R)\,\mcl C^{-1}&=\Psi^T(\mbf R)\,\Gamma_{01},\\
	\mcl S~:~\mcl S\,\Psi^\dagger(\mbf R)\,\mcl S^{-1}&=\Psi^T(\mbf R)\,\Gamma_{03},
\end{align}
where $\Gamma_{ij}=\sigma_i\otimes\sigma_j$, and $\mcl T$ and $\mcl S$ are antiunitary. The Hamiltonian is
\begin{align}\label{eq:2D_DIII_lattice_H}
	\mcl H_\DIII=&\sum_{\mbf R}\Psi^\dagger(\mbf R)\,2w\,\Gamma_{22}\,\Psi(\mbf R)\nonumber\\
	&+\sum_{\mbf R}\Big[\Psi^\dagger(\mbf R+\hat{\mbf x})\Big(-\frac{it}{2}\Gamma_{01}-\frac{w}{2}\Gamma_{22}\Big)\Psi(\mbf R)
	+\Psi^\dagger(\mbf R+\hat{\mbf y})\Big(\frac{it}{2}\Gamma_{32}-\frac{w}{2}\Gamma_{22}\Big)\Psi(\mbf R)+h.c.\Big],
\end{align}
where $\hat{\mbf x}$ and $\hat{\mbf y}$ are unit vectors along the bonds, the lattice spacing is set to 1, and $t,w>0$ are real parameters.
We define the Fourier-transformed operators
\begin{align}
	\Psi^\dagger(\mbf k)=\frac{1}{\sqrt N}\sum_{\mbf R}e^{i\mbf k\cdot\mbf R}\,\Psi^\dagger(\mbf R),
\end{align}
where $N$ is the number of sites, $\mbf k=(k_x,k_y)$, and $k_x,k_y\in[-\pi,\pi)$. A bond along $\hat{\mbf x}$ with hopping matrix $T_x$ then contributes $T_xe^{-ik_x}+T_x^\dagger e^{ik_x}$, and similarly along $\hat{\mbf y}$. In terms of these operators,
\begin{align}
	\mcl H_\DIII=\sum_{\mbf k}\Psi^\dagger(\mbf k)~h_\DIII(\mbf k)~\Psi(\mbf k),
\end{align}
where $h_\DIII(\mbf k)$ is a $4\times4$ Hermitian matrix of the form
\begin{align}\label{eq:2D_DIII_lattice_hk}
	h_\DIII(\mbf k)=
	\begin{pmatrix}
		0 & -t(s_x+is_y) & 0 & -M(\mbf k)\\
		-t(s_x-is_y) & 0 & M(\mbf k) & 0\\
		0 & M(\mbf k) & 0 & -t(s_x-is_y)\\
		-M(\mbf k) & 0 & -t(s_x+is_y) & 0
	\end{pmatrix},
\end{align}
with $s_x=\sin k_x$, $s_y=\sin k_y$, and
\begin{align}
	M(\mbf k)=w\,(2-\cos k_x-\cos k_y).
\end{align}
Equivalently,
\begin{align}
	h_\DIII(\mbf k)=-t\sin k_x\,\Gamma_{01}+t\sin k_y\,\Gamma_{32}+M(\mbf k)\,\Gamma_{22}.
\end{align}
The three matrices mutually anticommute, so the spectrum of $\mcl H_\DIII$ is
\begin{align}
	E_\pm(\mbf k)=\pm\sqrt{t^2\big(\sin^2k_x+\sin^2k_y\big)+M(\mbf k)^2},
\end{align}
where each band is doubly degenerate.
The spectrum is gapless only where $\sin k_x=\sin k_y=M(\mbf k)=0$. Since $M(\mbf k)\geq0$ vanishes only at $\mbf k=0$, the only gapless point is $\mbf k=0$, where all four bands are degenerate. At the other time-reversal-invariant momenta, $(\pi,0)$, $(0,\pi)$ and $(\pi,\pi)$, the bands are gapped by $M=2w$ and $4w$. The $w$-terms thus remove the fermion doublers without opening a gap at $\mbf k=0$. Expanding near this point, we find
\begin{align}
	h_\DIII(\mbf k)=t\left(-k_x\Gamma_{01}+k_y\Gamma_{32}\right)+O(k^2),
\end{align}
where the $O(k^2)$ term, $\tfrac w2k^2\Gamma_{22}$, is irrelevant at low energies. Thus, we get the low-energy Hamiltonian to be of the form
\begin{align}
	\mcl H_0=-iv_F\int d^2x~\psi^\dagger(\mbf x)\big(\alpha_x\partial_x+\alpha_y\partial_y\big)\psi(\mbf x),
\end{align}
with $\alpha_x=-\Gamma_{01}$, $\alpha_y=\Gamma_{32}$, and velocity $v_F=t$, where $\psi(\mbf x)$ is the low-energy spinor defined as
\begin{align}
	\psi(\mbf x)=\frac{1}{\sqrt V}\sum_{|\mbf k|<\Lambda}e^{i\mbf k\cdot\mbf x}\,\Psi(\mbf k).
\end{align}
Here $V=N$ is the area of the system, and $\Lambda\ll\pi$ is a momentum cutoff, so that
\begin{align}
	\sum_{|\mbf k|<\Lambda}\Psi^\dagger(\mbf k)f(\mbf k)\Psi(\mbf k)=\int d^2x~\psi^\dagger(\mbf x)f(-i\nabla)\psi(\mbf x).
\end{align}
Thus, $\psi(\mbf x)$ is a slowly varying operator. The transformations of these under the action of the $\mcl T$, $\mcl C$ and $\mcl S$ symmetries are
\begin{align}
	\mcl T\psi^\dagger(\mbf x)\mcl T^{-1}=\psi^\dagger(\mbf x)\,(i\Gamma_{02}),\qquad
	\mcl C\psi^\dagger(\mbf x)\mcl C^{-1}=\psi^T(\mbf x)\,\Gamma_{01},\qquad
	\mcl S\psi^\dagger(\mbf x)\mcl S^{-1}=\psi^T(\mbf x)\,\Gamma_{03}.
\end{align}
This is the gapless four-component DIII Dirac theory of the main text. We set $v_F=1$ for the calculations in the main text.

\section{Critical points of the AIII-symmetric system in one dimension}\label{appen:1d_NPU}
\setcounter{figure}{0}\renewcommand{\thefigure}{B\arabic{figure}}
\setcounter{table}{0}\renewcommand{\thetable}{B\arabic{table}}
To derive the condition for gaplessness of the Hamiltonian in Eq.~\eqref{eq:1D_AIII_Hamiltonian}, we write the Hamiltonian $\mcl H_\AIII$ in Fourier space as
\begin{align}
    \mcl H_\AIII = \sum_{k\in[-\pi,\pi)} \Psi^\dagger_k h_\AIII(k) \Psi_k,
\end{align}
where
\begin{align}
    \Psi_k  = \frac{1}{\sqrt{N}}\sum_I e^{-i k I} \Psi_I,
\end{align}
and
\begin{align}
    h_\AIII(k) & = (\mu_1 + 2\cos k\, t_1 + 2\sin k\, t_1')\sigma_1 + \nonumber\\
    &\qquad(\mu_2 + 2\cos k\, t_2 + 2\sin k\, t_2')\sigma_2.
\end{align}
Thus, the condition for gaplessness of the spectrum is
\begin{align}
    &(\mu_1 + 2\cos k\, t_1 + 2\sin k\, t_1') = 0,\\
    &(\mu_2 + 2\cos k\, t_2 + 2\sin k\, t_2') = 0.
\end{align}
In the case when $t_1t_2'-t_2 t_1'\neq 0$, these conditions simplify to
\begin{align}
    &\cos k = -\frac{\mu_1 t_2' - \mu_2 t_1'}{2\left(t_1t_2'-t_2 t_1'\right)},\\
    &\sin k = \frac{\mu_1 t_2 - \mu_2 t_1}{2\left(t_1t_2'-t_2 t_1'\right)}.
\end{align}
Thus, we get the condition for gaplessness as
\begin{align}
    \left( \frac{\mu_1 t_2' - \mu_2 t_1'}{2\left(t_1t_2'-t_2 t_1'\right)} \right)^2 + \left( \frac{\mu_1 t_2 - \mu_2 t_1}{2\left(t_1t_2'-t_2 t_1'\right)}\right)^2 = 1.
\end{align}
In terms of the vectors $\vec \mu \equiv (\mu_1,\mu_2)$, $\vec t \equiv (t_1,t_2)$ and $\vec t' \equiv (t_1', t_2')$, the above equation can be written as
\begin{align}
    \left|\vec\mu\times\vec t\right|^2+\left|\vec\mu\times\vec t'\right|^2 = 4\left|\vec t\times\vec t'\right|^2 .
\end{align}

In the case $\vec t \times \vec t' = 0$, we have\added{ (since $\vec\mu = -2\cos k\,\vec t-2\sin k\,\vec t'$ lies along the common direction of $\vec t$ and $\vec t'$)}
\begin{align}
    &\mu_1 t_2' - \mu_2 t_1' = \vec \mu \times \vec t' = 0,\\
    &\mu_1 t_2 - \mu_2 t_1 = \vec \mu \times \vec t = 0.
\end{align}
The above two equations imply that $\vec \mu $ is parallel to $\vec t,\vec t'$. Thus, we have
\begin{align}
    \vec t = \tau \hat n, \qquad \vec t' = \tau' \hat n,
\end{align}
where $\tau, \tau'$ are real numbers and $\hat n = \frac{\vec t}{|\vec t|}$ \added{(for $\vec t\neq0$, as in the gauge choice $\vec t = (1,0)$)}. The equation for gaplessness now takes the form
\begin{align}
    \vec \mu + (2\tau \cos k  + 2\tau' \sin k) \hat n = 0.
\end{align}
This leads to
\begin{align}
    |\vec\mu|^2 = 4(\tau \cos k  + \tau' \sin k)^2 \leq 4\left(\tau^2 + \tau^{\prime 2}\right),
\end{align}
Since $|\vec t|^2 = \tau^2$ and $|\vec t'|^2 = \tau^{\prime 2}$, we have
\begin{align}
    |\vec\mu|^2  \leq 4\left(|\vec t|^2 + |\vec t'|^2\right).
\end{align}

\subsection{Topological invariants for the phases}
Since the system is in AIII, the different gapped phases are distinguished by the winding number. Writing the $h_\AIII(k)$ matrix as
\begin{align}
    h_\AIII(k) = \begin{pmatrix}
        0& q^*(k)\\ q(k)& 0
    \end{pmatrix},
\end{align}
with
\begin{align}
    q(k) & = (\mu_1 + 2\cos k\, t_1 + 2\sin k\, t_1') + i(\mu_2 + 2\cos k\, t_2 + 2\sin k\, t_2').
\end{align}
The winding number is then
\begin{align}
    \nu_\AIII = \frac{1}{2\pi i} \int_{-\pi}^\pi dk~ q(k)^{-1} \partial_k q(k).
\end{align}
Defining $z = e^{ik}$, we have
\begin{align}
    \nu_\AIII = \frac{1}{2\pi i} \oint dz~ q(z)^{-1} \partial_z q(z),
\end{align}
where the integration is done over the unit circle in the complex-$z$ plane and
\begin{align}
    q(z) & = (\mu_1+i\mu_2) + \left(z+ \frac{1}{z}\right) (t_1+it_2) - i\left(z-\frac{1}{z}\right) (t_1'+it_2'),\nonumber\\
    & = \frac{Az^2 + Bz + C}{z} = \frac{p(z)}{z},
\end{align}
where
\begin{align}
    & p(z) = Az^2 + Bz + C,\\
    &A = (t_1+it_2) -i (t_1'+it_2'),\\
    &B = (\mu_1+i\mu_2),\\
    &C = (t_1+it_2) +i (t_1'+it_2').
\end{align}
Then,
\begin{align}
    \nu_\AIII & = \frac{1}{2\pi i} \oint dz\,\frac{\partial_z p}{p} - 1\\
    & = n_p -1,
\end{align}
where $n_p$ is the number of roots \added{of $p(z)$} inside the unit complex circle. Thus, we see that the possible values of $\nu$ are $\{1,0,-1\}$.

\subsection{Singularity of the critical surface}
The condition for gaplessness for the AIII Hamiltonian can be written in a combined form as
\begin{align}
        &\left|\vec\mu\times\vec t\right|^2+\left|\vec\mu\times\vec t'\right|^2 = 4\left|\vec t\times\vec t'\right|^2,\\
        & |\vec\mu|^2 \leq 4(|\vec t|^2 + |\vec t'|^2).
\end{align}
For the gauge choice where we set $\vec t = (1,0)$, these equations have the form
\begin{align}
        F_\AIII\equiv&\mu_2^2+(\mu_1t_2'-\mu_2t_1')^2-4(t_2')^2 = 0,\\
        & |\vec\mu|^2 \leq 4(1 + |\vec t'|^2).
\end{align}
Taking derivatives of $F_\AIII$ with respect to the variables, we have
\begin{align}
    &\frac{\partial}{\partial \mu_1} F_\AIII = 2t_2'(\mu_1t_2'-\mu_2t_1'),\\
    &\frac{\partial}{\partial \mu_2} F_\AIII = 2\mu_2 -  2t_1'(\mu_1t_2'-\mu_2t_1'),\\
    &\frac{\partial}{\partial t_1'} F_\AIII = -2\mu_2(\mu_1t_2'-\mu_2t_1'),\\
    &\frac{\partial}{\partial t_2'} F_\AIII = 2\mu_1(\mu_1t_2'-\mu_2t_1')-8t_2'.
\end{align}
We see that these derivatives are zero for $\mu_2 = t_2' = 0$. Thus, all the points in $\mcl N_\AIII^{(2)}$ have vanishing derivatives of $F_\AIII$ and hence are \added{candidates for} singular \added{points}.
\begingroup\color{black}
A vanishing gradient means that the implicit-function theorem cannot be used to write $\{F_\AIII = 0\}$ as a smooth hypersurface there. It does not by itself fix the local shape. Note also that the gradient vanishes on the whole plane $\mu_2 = t_2' = 0$, including the points $\mu_1^2>4(1+t_1'^2)$, which are excluded from the critical set by the inequality. To settle the local shape, expand $F_\AIII$ around the plane $\mu_2 = t_2' = 0$. Since $F_\AIII$ is exactly quadratic in $(t_2',\mu_2)$,
\begin{align}
    F_\AIII = \begin{pmatrix}t_2'&\mu_2\end{pmatrix}Q\begin{pmatrix}t_2'\\ \mu_2\end{pmatrix},\qquad
    Q = \begin{pmatrix}\mu_1^2-4&-t_1'\mu_1\\-t_1'\mu_1&1+t_1'^2\end{pmatrix},\qquad
    \det Q = \mu_1^2-4\left(1+t_1'^2\right).
\end{align}
On $\mcl N_\AIII^{(2)}$ we have $\det Q\le0$, which is exactly the inequality. So by the Morse--Bott lemma, $F_\AIII = 0$ is locally two smooth hypersurfaces crossing transversally along $\mcl N_\AIII^{(2)}$. Thus, locally, the points of $\mcl N_\AIII^{(2)}$, and in particular every point of $\mcl U_\CI$ ($t_1' = 0$, $\mu_1^2\le4$), is a singular point of $\mcl N_\AIII$.
\endgroup

\section{Low-energy theory for the $\pi$-flux model on square lattice}\label{appen:2d_NPU}
\setcounter{figure}{0}\renewcommand{\thefigure}{C\arabic{figure}}
\setcounter{table}{0}\renewcommand{\thetable}{C\arabic{table}}
\subsection{Derivation of the low-energy Hamiltonian}
\begin{figure}[h!]
	\centering
	\includegraphics[width=0.4\linewidth]{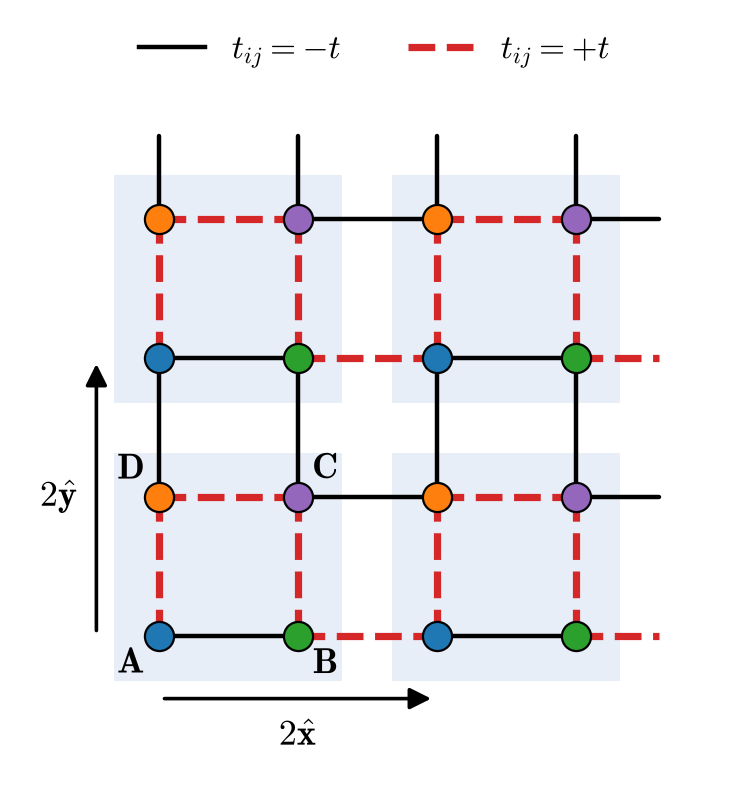}
	\caption{Square lattice with $\pi$-flux. \added{Hopping amplitudes on the solid black bonds are $-t$ and those on the dashed red bonds are $+t$, so that every plaquette encloses a flux $\pi$. The shaded squares are the unit cells, and $2\hat{\mbf x}$, $2\hat{\mbf y}$ are the lattice vectors.}}
	\label{fig:square_lattice_BDI}
\end{figure}

We place a single fermionic orbital at each site of a square lattice and divide the lattice into four sublattices, $A$, $B$, $C$, and $D$, as shown in Fig.~\ref{fig:square_lattice_BDI}, so that each unit cell contains one site of each sublattice.
At a site on the sublattice $s$ of the unit cell at position $\mbf R$, we denote the creation operator by $\Psi^\dagger_{s}(\mbf R)$. Under the action of the symmetries, these operators transform as
\begin{align}
	\mcl T~:~\mcl T \Psi^\dagger_s(\mathbf R) \mcl T^{-1} & = \Psi^\dagger_{s}(\mathbf R),~~\text{for}~s = A,B,C,D,\\
	\mcl S~:~\mcl S \Psi^\dagger_s(\mathbf R) \mcl S^{-1} & = \begin{cases}
		\Psi^T_{s}(\mathbf R),~~\text{for}~s = A,C,\\
		 -\Psi^T_{s}(\mathbf R),~~\text{for}~s = B,D.
	\end{cases}
\end{align}
In the gauge shown in Fig.~\ref{fig:square_lattice_BDI}, the Hamiltonian of the $\pi$-flux model is
\begin{align}\label{eq:2D_BDI_Hamiltonian}
	\mcl H_{\BDI} = &-t \sum_{\mathbf R} \Big[\Psi^\dagger_A(\mathbf R)\Psi_B(\mathbf R) - \Psi^\dagger_B(\mathbf R)\Psi_C(\mathbf R)
     - \Psi^\dagger_C(\mathbf R)\Psi_D(\mathbf R)-\Psi^\dagger_D(\mathbf R)\Psi_A(\mathbf R) + h.c.\Big]  \nonumber\\
	& \added{-t\sum_{\mathbf R}}\Big[-\Psi^\dagger_B(\mathbf R)\Psi_{A}(\mathbf R+2\hat{\mathbf x}) + \Psi^\dagger_C(\mathbf R)\Psi_{D}(\mathbf R+2\hat{\mathbf x})
     + \Psi^\dagger_C(\mathbf R)\Psi_{B}(\mathbf R+2\hat{\mathbf y})  +\Psi^\dagger_D(\mathbf R)\Psi_{A}(\mathbf R+2\hat{\mathbf y})+ h.c.\Big],
\end{align}
\added{where $\hat{\mbf x}$ and $\hat{\mbf y}$ are unit vectors along the bonds, and the lattice spacing is set to 1.}
We define the Fourier-transformed operators
\begin{align}
    \Psi^\dagger_s(\mbf k) = \frac{1}{\sqrt{N}} \sum_{\added{\mbf R}} e^{i \mbf k \cdot \mbf R} \Psi^\dagger_s(\mbf R),
\end{align}
where \added{$N$ is the number of unit cells,} $\mbf k = (k_x, k_y)$, and $k_x,k_y\in [-\frac{\pi}{2}, \frac{\pi}{2})$. In terms of these operators,
\begin{align}
    \mcl H_\BDI = -t \sum_\mbf{k} \Psi^\dagger_\mbf{k}~h_\BDI(\mbf k)~\Psi_\mbf{k},
\end{align}
where
\begin{align}
    \Psi_\mbf{k} = (\Psi_A(\mbf k), \Psi_B(\mbf k), \Psi_C(\mbf k),\Psi_D(\mbf k))^T,
\end{align}
and $h_\BDI(\mbf k )$ is a $4\times 4$ Hermitian matrix of the form
\added{%
\begin{align}\label{eq:2D_BDI_hk}
	h_\BDI(\mbf k) =
	\begin{pmatrix}
		0 & 1-e^{-2ik_x} & 0 & -1+e^{-2ik_y}\\
		1-e^{2ik_x} & 0 & -1+e^{-2ik_y} & 0\\
		0 & -1+e^{2ik_y} & 0 & -1+e^{2ik_x}\\
		-1+e^{2ik_y} & 0 & -1+e^{-2ik_x} & 0
	\end{pmatrix}.
\end{align}
Since $h_\BDI(\mbf k)$ only connects the sublattices $\{A,C\}$ with $\{B,D\}$, it anticommutes with $\mathrm{diag}(1,-1,1,-1)$, as required by $\mcl S$. The spectrum of $\mcl H_\BDI$ is
\begin{align}
	E_\pm(\mbf k) = \pm 2t\sqrt{\sin^2 k_x + \sin^2 k_y},
\end{align}
where each band is doubly degenerate.}

The spectrum is gapless at $\mbf k = 0$  where all four bands are degenerate. Expanding near this point,  we find
\begin{align}
	-t\,h_\BDI(\mbf k) = 2t\left(k_x\Gamma_{02} - k_y\Gamma_{21}\right) + O(k^2).
\end{align}
Thus, we get the low-energy Hamiltonian to be of the form
\begin{align}
    \mcl H_0 = -i\added{v} \int d^{\added{2}}x~ \psi^\dagger(\mbf x)(\alpha_x \partial_x + \alpha_y \partial_y) \psi(\mbf x),
\end{align}
\added{with $\alpha_x = \Gamma_{02}$, $\alpha_y = -\Gamma_{21}$, and velocity $v = 2t$,} where $\psi(\mbf x)$ is the low-energy spinor defined as
\added{%
\begin{align}
	\psi(\mbf x) = \frac{1}{\sqrt{V}}\sum_{|\mbf k|<\Lambda} e^{i\mbf k\cdot\mbf x}\,\Psi_{\mbf k}.
\end{align}
Here $V = 4N$ is the area of the system, and $\Lambda\ll\pi/2$ is a momentum cutoff, so that $\sum_{|\mbf k|<\Lambda}\Psi^\dagger_{\mbf k}f(\mbf k)\Psi_{\mbf k} = \int d^2x~\psi^\dagger(\mbf x)f(-i\nabla)\psi(\mbf x)$. Thus, $\psi_s(\mbf x)$ is a slowly varying operator. The transformations of these under the action of $\mcl T$ and $\mcl S$ symmetries are
\begin{align}
	\mcl T \psi^\dagger(\mbf x)\mcl T^{-1} = \psi^\dagger(\mbf x),\qquad
	\mcl S \psi^\dagger(\mbf x)\mcl S^{-1} = \psi^T(\mbf x)\Gamma_{03}.
\end{align}
We set $v = 1$ for the calculations in the main text.
}

\subsection{Effect of extra term\added{s} on $\mcl H_\BDI$ \added{and $\mcl H_\A$}}
\begin{figure}[h!]
	\centering
	\includegraphics[scale=0.5]{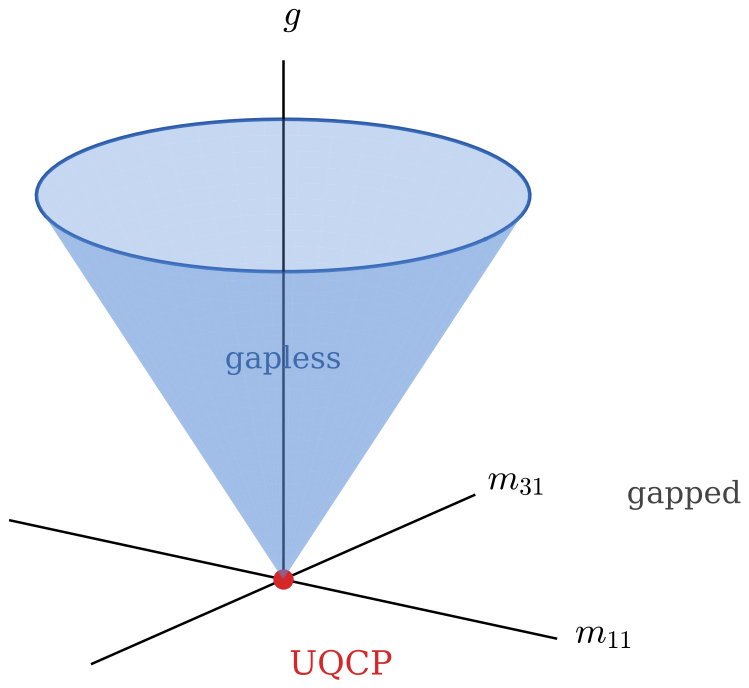}
	\caption{Phase diagram of the BDI symmetric Hamiltonian \added{in the $(m_{11},m_{31},g)$ space, for any $\alpha$}. The conical shaped region is a gapless region.}
	\label{fig:2D_BDI_fig_2}
\end{figure}

We investigate the phase diagram of the Hamiltonian
\begin{align}
    \mcl H_\BDI = \mcl H_0 + \mcl H^\BDI_m + \mcl H_g^\BDI,
\end{align}
where
\begin{align}
    \mcl H_g^{\BDI} = \int d^2x~\psi^\dagger (g_{\added{01}}\Gamma_{\added{01}} + g_{22}\Gamma_{22})\psi.
\end{align}
The main text discusses the case when $g_{\added{01}} = g_{22} = 0$. We now analyze the phase diagram when these parameters are non-zero. Note that $\mcl H_\BDI$ in the above is the most general non-interacting $\BDI$-symmetric low-energy Hamiltonian in this case \added{(with the kinetic term $\mcl H_0$ fixed and keeping only momentum-independent terms; $\Gamma_{11}$, $\Gamma_{31}$, $\Gamma_{01}$ and $\Gamma_{22}$ are the only $\Gamma_{ab}$ invariant under both $\mcl T$ and $\mcl S$)}. Thus, the enlarged BDI-parameter space in this case is $\mathbb R^4$ with the parameters $(m_{11}, m_{31}, g_{\added{01}}, g_{22})$. The condition that there will be a gapless band at the momentum $\added{(}q_x,q_y\added{)}$ can be written as
\begin{align}
	\text{Det} \left( q_x \Gamma_{02} - q_y\Gamma_{21} + m_{11}\Gamma_{11} + m_{31}\Gamma_{31} + g_{01}\Gamma_{01}+ g_{22}\Gamma_{22} \right) = 0.
\end{align}
P\added{a}rametrizing
\begin{align}
	g_{01}, g_{22} & = g \cos \alpha, g \sin \alpha\added{,\qquad g\geq 0},\\
	q_x,q_y & = q \cos \theta_q, q \sin \theta_q,
\end{align}
\added{the determinant evaluates to}
\begin{align}
	(m_{11}^2 + m_{31}^2-g^2+q^2)^2 + 4 g^2 q^2 \cos^2(\alpha-\theta\added{_q}) = 0.
\end{align}
\added{Since both terms are non-negative,} the gapless condition can be written as
\begin{align}
	& g^2 q^2 \cos^2(\alpha-\theta_q) = 0,\\
	& m_{11}^2 + m_{31}^2-g^2+q^2 = 0.
\end{align}
The first equation in the above can be satisfied in three ways:
\begin{align}
	g = 0,~~q = 0,~~\cos(\theta_q-\alpha) = 0.
\end{align}
Then,
\begin{enumerate}
	\item For $g = 0$, the second condition implies $m_{11} = m_{31} = 0$ and $q = 0$.
	\item For $q = 0$, we get the surface $m_{11}^2+m_{31}^2 = g^2$.
	\item For $\cos(\theta_q-\alpha) = 0$, we have a region of gaplessness given by $m_{11}^2+m_{31}^2\leq g^2$\added{, with the band touching at $q = \sqrt{g^2-m_{11}^2-m_{31}^2}$ along the direction $\theta_q = \alpha\pm\pi/2$ (two Dirac points)}.
\end{enumerate}
This implies that there is a conical region of gapless points in the $(m_{11},m_{31},g)$ space for all values of $\alpha$. The boundary of this conical region is given by
\begin{align}
	m_{11}^2+m_{31}^2 = g^2.
\end{align}
Fig.~\ref{fig:2D_BDI_fig_2} shows the phase diagram.
Thus, the presence of $\mcl H_g^{\BDI}$ does not produce any UQCP in the enlarged BDI-parameter space, but creates a \added{gapless (semi)}metallic region. \added{Note that the gapped region $m_{11}^2+m_{31}^2>g^2$ deformation-retracts onto a circle in the $(m_{11},m_{31})$ plane. Hence the loop around $\mcl U_\BDI$ discussed in Sec.~\ref{sec:NPU-2D} remains non-contractible within the gapped region, and the critical point at the origin is not removed by $\mcl H_g^\BDI$; it is broadened into the gapless cone, whose tip is the origin.}


\section{Topological invariants of loops around UQCPs}
\label{appen:winding_number}
\setcounter{figure}{0}\renewcommand{\thefigure}{E\arabic{figure}}
\setcounter{table}{0}\renewcommand{\thetable}{E\arabic{table}}

Now we show that there are non-trivial topological families of Hamiltonians around
the UQCPs described in the main text. We calculate the topological invariants for
these families of Hamiltonians~\cite{Chiu2016RMP}.

\subsection{$d=0$ AIII system}\label{appen:winding_number_0d_UPN}

In this case, we calculate the topological invariant of the family of Hamiltonians
along the circle shown in Fig.~\ref{fig:0D_BDI_loop}, which encircles the BDI
critical points\added{. Below we use the simplest such circle: it lies in the
$(h_{13},h'_{20})$ plane at fixed $h_{10}=1$, and it encircles the BDI critical point
$h_{10}=h_{13}=1$, $h'_{20}=0$}. This family is characterized by a winding number,
which comes from the maps
\begin{align}
    S^1 \to P_\AIII \added{\setminus\, \mcl U_\AIII},
\end{align}
\added{i.e., from loops of gapped Hamiltonians. Since $\pi_1(P_\AIII\setminus\mcl U_\AIII)\neq0$,
such loops need not be contractible.}

To calculate the invariant, we parametrize the loop by an angle $t\in[0,2\pi)$, and
write the parameters in Fig.~\ref{fig:0D_BDI_loop} as
\begin{align}
    &\added{h_{10} = 1,}\nonumber\\
    &h_{11} = 0,\nonumber\\
    &h_{13} = \added{1+{}}\cos t,\nonumber\\
    &h'_{20} = \sin t,
    \label{eq:appen_loop}
\end{align}
\added{with all other parameters set to zero.} Then, the Hamiltonian at any point on
the loop is
\begin{align}
    &\mcl H(t) = \begin{pmatrix} 0 & q(t) \\ q^\dagger(t) & 0 \end{pmatrix},
    \nonumber\\
    &q(t) = \added{(1-i\sin t)\,\sigma_0 + (1+\cos t)\,\sigma_3} .
    \label{eq:appen_q}
\end{align}
\added{Here $q(t)$ is the matrix $A$ of the main text, with $a_0=h_{10}-ih'_{20}$ and
$a_z=h_{13}$. The loop is gapped: $|\det q(t)|\geq1$ for all $t$, so the single-particle
spectrum stays away from zero. Since the criticality conditions are homogeneous, the
loop can be rescaled onto $S^7$ without changing the result. After rescaling, it is a
loop around the point $\theta=\pi/4$, $\theta_1=0$, $\theta_2=\pi/2$ of the BDI critical circle. It can be
deformed, without closing the gap, into the loop of Fig.~\ref{fig:0D_BDI_loop}.}

Then, the invariant is
\begin{align}
    \nu &= \frac{1}{2\pi i}\oint dt\; \mathrm{Tr}\left( q^{-1}(t)\,\frac{dq(t)}{dt} \right)
    \nonumber\\
    &\added{= \frac{1}{2\pi i}\oint dt\,\frac{d}{dt}\ln\det q(t)},
    \label{eq:appen_winding}
\end{align}
\added{where we used $\mathrm{Tr}\,(q^{-1}\dot q) = \frac{d}{dt}\ln\det q$. For the loop
in Eq.~\eqref{eq:appen_q},
\begin{align}
    \det q(t) &= (1-i\sin t)^2 - (1+\cos t)^2 \nonumber\\
    &= -\,e^{it}\left(2+e^{-it}\right).
    \label{eq:appen_detq}
\end{align}
The factor $e^{it}$ winds once around the origin. The factor $2+e^{-it}$ does not wind,
because its real part is at least $1$. Hence}
\begin{align}
    \nu = 1 .
\end{align}
Thus, the loop has a non-zero topological index.

\subsection{$d=1$ D system}\label{appen:winding_number_1d_UPN}
Here we calculate the topological invariant for a loop that encircles the DIII critical surface $\mcl N_\DIII$ in the parameter space of the $d=1$ D system. We take the DIII plane with $\Delta=1$ and $\theta_a=0$, i.e., $\big(t_1^{(a)},t_2^{(a)}\big)=\cos\theta\,(1,0)$ and $\big(t_1^{(b)},t_2^{(b)}\big)=\sin\theta\,(\cos\theta_b,\sin\theta_b)$, with all the hoppings of $\mcl H'$ set to zero, and we add equal on-site terms $w_A=w_B=w$, so that $W=w^2\geq0$. Then
\begin{align}
	\alpha=\cos^2\theta,\qquad \beta=\sin^2\theta,\qquad g=\tfrac12\sin2\theta\cos\theta_b,\qquad S=1+w^2 .
\end{align}
In the $(\theta_b,\theta,w)$ space, the only gapless points near $w=0$ form the DIII critical line $\theta=\pi/4$, $w=0$.  Hence, at a fixed $\theta_b\neq0,\pi$, the gapped part of the $(\theta,w)$ plane near the critical line is $\cong\mathbb R^2\setminus\{0\}$, and loops encircling the critical line need not be contractible.

\begin{figure}
    \centering
    \includegraphics[width=0.5\linewidth]{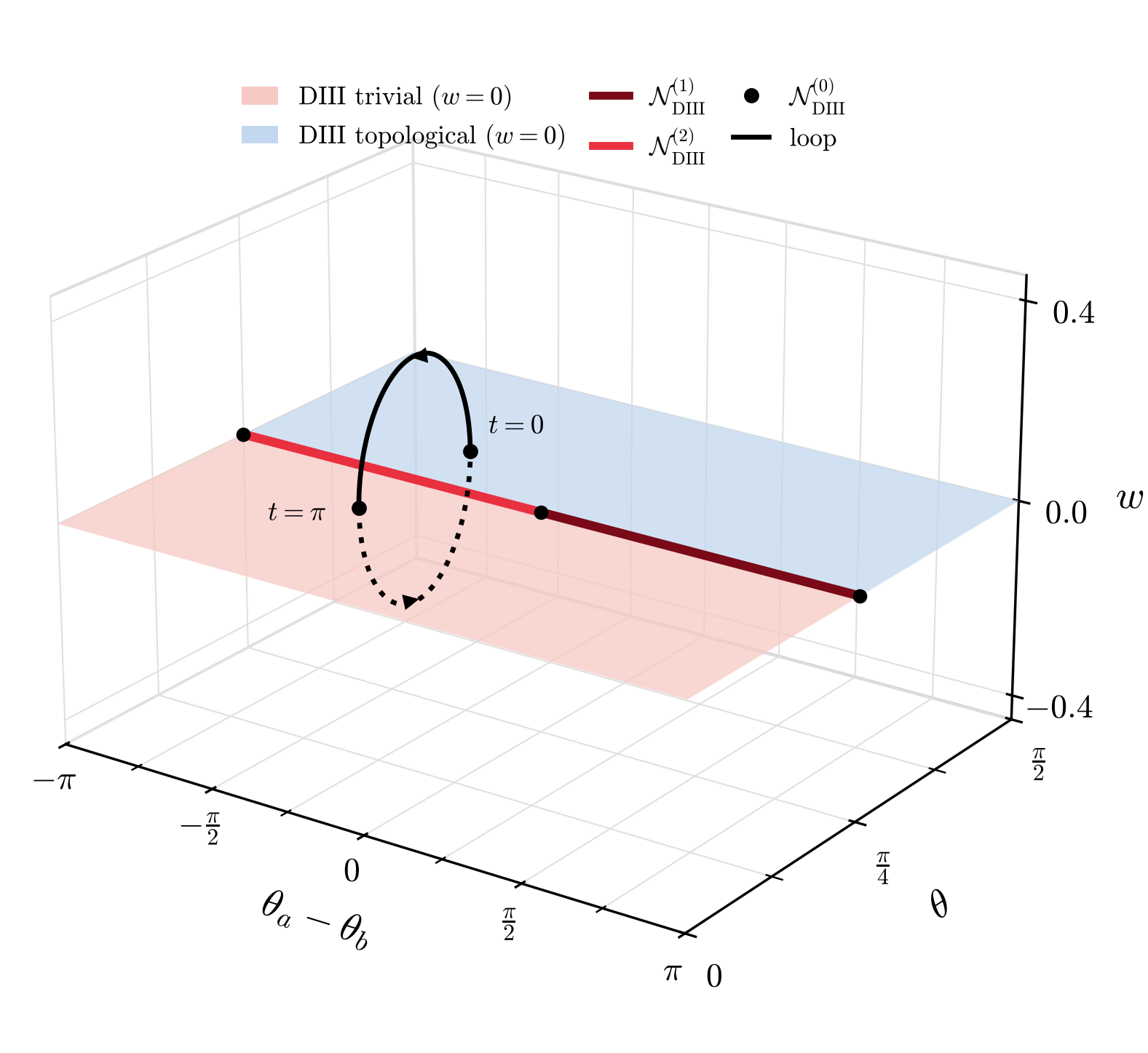}
    \caption{Loop around the critical surface in the $\theta_a-\theta_b, \theta, w$ space.}
    \label{fig:FK_loop_3d}
\end{figure}

The time-reversal operation $\mcl T$ leaves the DIII hoppings invariant and flips the sign of the on-site terms, $w\to-w$. A loop in the $(\theta,w)$ plane that is mapped to itself by $w\to-w$ is therefore a $\mcl T$-symmetric family: $\mcl T$ maps the point $t$ of the loop to $-t$. Such loops of gapped $d=1$ Hamiltonians with $\mcl T^2=-1$ are characterized by the Fu--Kane $\mathbb Z_2$ invariant~\cite{Chiu2016RMP}. To calculate it, we parametrize the loop by $t\in[0,2\pi)$ as (Fig.~\ref{fig:FK_loop_3d})
\begin{align}
	\theta=\frac{\pi}{4}+r\cos t,\qquad w=r\sin t,\qquad 0<r<\frac{\pi}{4}.
\end{align}
Then, the Bloch Hamiltonian at any point on the loop is
\begin{align}
	h(k,t)=\begin{pmatrix} w\,\sigma_3 & \mathbf Q(k,t)\\ \mathbf Q^\dagger(k,t) & w\,\sigma_3\end{pmatrix},\qquad
	\mathbf Q(k,t)=i\cos\theta\,\sigma_1+i\sin\theta\,\big(\cos\theta_b\,\sigma_1+\sin\theta_b\,\sigma_2\big)e^{-ik},
\end{align}
and it satisfies
\begin{align}
	U_T\,h^*(k,t)\,U_T^\dagger=h(-k,-t),\qquad U_T=\sigma_0\otimes i\sigma_2 .
\end{align}
The points $t=0$ and $t=\pi$, where $w=0$, are the $\mcl T$-invariant points of the loop. There the Hamiltonian is DIII-symmetric, with $\theta=\pi/4+r$ and $\theta=\pi/4-r$ on the two sides of the DIII critical line.

Since $t_1\sigma_1+t_2\sigma_2=\Delta\begin{pmatrix}0&e^{-i\theta}\\ e^{i\theta}&0\end{pmatrix}$, the matrix $\mathbf Q$ is off-diagonal in the orbital index, and $w\sigma_3$ is diagonal. Thus, $h$ couples only $(A\!\uparrow,B\!\downarrow)$ and $(A\!\downarrow,B\!\uparrow)$, where $\uparrow,\downarrow$ label the $\sigma_3$ eigenstates, and it splits into two $2\times2$ blocks,
\begin{align}
	h=h_1\oplus h_2,\qquad
	h_1(k,t)&=\begin{pmatrix} w & q(k,t)\\ q^*(k,t) & -w\end{pmatrix}=\mathbf d(k,t)\cdot\boldsymbol\tau,\nonumber\\
	q(k,t)&=i\big(\cos\theta+\sin\theta\,e^{-i(k+\theta_b)}\big),
\end{align}
with $\mathbf d=\big(\mathrm{Re}\,q,\,-\mathrm{Im}\,q,\,w\big)$. The second block $h_2$ is obtained by $\theta_b\to-\theta_b$ and $w\to-w$, and $\mcl T$ exchanges the two blocks, $h_2(k,t)\simeq h_1^*(-k,-t)$. The loop is gapped, since the single-particle energies are $\pm|\mathbf d|$ with
\begin{align}
	|\mathbf d|^2=1+\sin2\theta\cos(k+\theta_b)+w^2\ \geq\ 2\sin^2(r\cos t)+r^2\sin^2t\ >0 .
\end{align}

When the Hamiltonian splits into two blocks exchanged by $\mcl T$, the Fu--Kane invariant is the parity of the Chern number of one block~\cite{Chiu2016RMP},
\begin{align}\label{eq:FK_1D_D}
	\nu=N_1\ \mathrm{mod}\ 2,\qquad
	N_1=\frac{1}{4\pi}\oint dt\int_{-\pi}^{\pi}dk~\hat{\mathbf d}\cdot\big(\partial_k\hat{\mathbf d}\times\partial_t\hat{\mathbf d}\big),
\end{align}
where $\hat{\mathbf d}=\mathbf d/|\mathbf d|$. The integrand is the solid angle swept by $\hat{\mathbf d}$, so $N_1$ is an integer that counts how many times $\hat{\mathbf d}$ covers the unit sphere. Since the loop is gapped, $|\mathbf d|$ never vanishes on it, and the integrand is smooth and periodic in both $k$ and $t$. It can be written without unit vectors as
\begin{align}
	\hat{\mathbf d}\cdot\big(\partial_k\hat{\mathbf d}\times\partial_t\hat{\mathbf d}\big)=\frac{\mathbf d\cdot\big(\partial_k\mathbf d\times\partial_t\mathbf d\big)}{|\mathbf d|^3},
\end{align}
where $\partial_k\mathbf d$ and $\partial_t\mathbf d$ follow directly from $q(k,t)$ and $w(t)$.

We evaluate Eq.~\eqref{eq:FK_1D_D} numerically on a uniform grid in $(k,t)$, for loop radii $r=0.25$, $0.1$ and $0.01$, and for $\theta_b=0.6$, $1.3$ and $2.4$. In all cases we find
\begin{align}
	N_1=1 .
\end{align}

By $\mcl T$, the second block has $N_2=-1$, so the total Chern number vanishes, as it must for a $\mcl T$-symmetric family. Hence the Fu-Kane invariant for the loop is
\begin{align}
	\nu=1 .
\end{align}

\subsection{$d=2$ D system}\label{appen:winding_2D_D}\label{appen:winding_number_2d_UPN}
Here we calculate the topological invariant for the loops that encircle the set $\mcl U_D$ of UQCPs of the D-symmetric system. Within the subspace $\phi_1=\pi/2$ (i.e., $g_{13}=g_{20}=0$), the remaining parameters are $(m_{22},g_{21},m_{03},m_{33})\in\mathbb R^4$, and $\mcl U_D=\{m_{22}=m_{03}=0,\ g_{21}^2>m_{33}^2\}$ has codimension two. It can therefore be encircled by loops in the $(m_{22},m_{03})$ plane, which represent maps
\begin{align}
	S^1\times T^2\to (\mcl P_\D \cap \{\phi_1=\frac{\pi}{2}\}) \backslash \mcl U_\D.
\end{align}
Unlike a momentum, the loop parameter is not reversed by $\mcl C$. From the classification of Ref.~\cite{Chiu2016RMP}, such loops are classified by $\mathbb Z_2$ (the first $\mathbb Z_2$ descendant), and the invariant is given by the Chern--Simons form $CS_{2n-1}$ with $n=2$:
\begin{align}\label{eq:2D_D_CS}
	P_3=\int_{BZ\times S^1}\mcl Q_3,\qquad
	\mcl Q_3=-\frac{1}{8\pi^2}\,\mathrm{Tr}\Big(\mcl A\,d\mcl A+\tfrac23\,\mcl A^3\Big),
\end{align}
where $\mcl A^{\alpha\beta}=\langle u^\alpha|\nabla_{\mathbf k}u^\beta\rangle\cdot d\mathbf k+\langle u^\alpha|\partial_t u^\beta\rangle\,dt$ is the Berry connection of the two occupied bands. The invariant is
\begin{align}
	\nu=2P_3\pmod 2,
\end{align}
and particle--hole symmetry restricts it to $\nu\in\{0,1\}$. If $\nu=1$, the loop is non-contractible.

\paragraph{The loop around the $g_{21}=0$ critical point.}
We first take $g_{21}=m_{33}=0$ and parametrize the loop by $t\in[0,2\pi)$ as
\begin{align}
	(m_{22},m_{03})=(\cos t,\sin t).
\end{align}
Then, the Hamiltonian at any point on the loop is $\mcl H(t)=\sum_{\mathbf k}\psi^\dagger_{\mathbf k}\,h(\mathbf k,t)\,\psi_{\mathbf k}$, with
\begin{align}\label{eq:2D_D_hkt}
	h(\mathbf k,t)=k_x\Gamma_{01}-k_y\Gamma_{32}+\cos t\,\Gamma_{22}+\sin t\,\Gamma_{03}.
\end{align}
The four matrices in $h$ mutually anticommute, so $h^2=(1+k^2)$, and the loop is gapped. However, the momentum plane is non-compact: as $k\to\infty$, $h\to k_x\Gamma_{01}-k_y\Gamma_{32}$ depends on the direction of $\mathbf k$. Over a non-compact momentum space, $2P_3$ is not quantized, just as the Chern number of a single Dirac cone is a half-integer.

\paragraph{Compactification.}
We compactify the momentum plane by adding a $\mcl C$-symmetric term quadratic in $k$:
\begin{align}\label{eq:2D_D_hB}
	h_B(\mathbf k,t)=k_x\Gamma_{01}-k_y\Gamma_{32}+B\,k^2\,\Gamma_{33}+\cos t\,\Gamma_{22}+\sin t\,\Gamma_{03},
\end{align}
with $B\neq0$. This term is irrelevant at low energies and does not change the gap closings (see below). For $k\to\infty$, however, $h_B\to B\,k^2\,\Gamma_{33}$ for every direction of $\mathbf k$. The occupied states then approach a fixed, direction-independent subspace, the momentum plane is compactified to $S^2$, and $2P_3$ is quantized. 

To calculate the invarint, we first note that  $Q\equiv \tfrac12\Gamma_{21}$ commutes with $\Gamma_{01}$, $\Gamma_{32}$ and $\Gamma_{33}$, and anticommutes with $\Gamma_{22}$ and $\Gamma_{03}$. Hence
\begin{align}\label{eq:2D_D_conj}
	h_B(\mathbf k,t)=e^{-itQ}\,h_B(\mathbf k,0)\,e^{itQ},\qquad e^{-2\pi iQ}=-1 ,
\end{align}
and the eigenvectors satisfy, $|u_n(\mathbf k,t)\rangle=e^{it/2}e^{-itQ}|u_n(\mathbf k,0)\rangle$ is a smooth, periodic gauge. In this gauge, the $\mathbf k$-components of $\mcl A$ do not depend on $t$, all $t$-derivatives in Eq.~\eqref{eq:2D_D_CS} vanish, and after an integration by parts,
\begin{align}\label{eq:2D_D_P3}
	2P_3=-C+\frac{1}{\pi}\int d^2k~\mathrm{Tr}\big[Q\,\mcl F_{xy}\big]\pmod 2,
\end{align}
where $\mcl F_{xy}=iP\big[\partial_{k_x}P,\partial_{k_y}P\big]P$ is the Berry curvature of the occupied projector $P(\mathbf k)$ of $h_B(\mathbf k,0)$, and
\begin{align}\label{eq:2D_D_C}
	C=\frac{1}{2\pi}\int d^2k~\mathrm{Tr}\,\mcl F_{xy}
\end{align}
is its Chern number.

\paragraph{Evaluation.}
The second term in Eq.~\eqref{eq:2D_D_P3} vanishes. $\Gamma_{22}$ anticommutes with $\Gamma_{01}$, $\Gamma_{32}$ and $Q$, and commutes with $\Gamma_{33}$ and $\Gamma_{22}$, so
\begin{align}
	\Gamma_{22}\,h_B(\mathbf k,0)\,\Gamma_{22}=h_B(-\mathbf k,0),\qquad \Gamma_{22}\,Q\,\Gamma_{22}=-Q .
\end{align}
Hence $\mathrm{Tr}[Q\mcl F_{xy}(-\mathbf k)]=-\mathrm{Tr}[Q\mcl F_{xy}(\mathbf k)]$, and its integral vanishes. Therefore $2P_3=-C\pmod 2$.

To evaluate $C$, note that $\Gamma_{33}$ and $\Gamma_{22}$ commute with each other and both anticommute with $\Gamma_{01}$ and $\Gamma_{32}$. In the joint eigenbasis of $(\Gamma_{33},\Gamma_{22})$, $h_B(\mathbf k,0)$ splits into two decoupled two-band Dirac Hamiltonians, on the sectors $s=\Gamma_{33}\Gamma_{22}=\pm1$,
\begin{align}
	h_s(\mathbf k)=k_x\,\sigma_x+\chi_s\,k_y\,\sigma_y+m_s(\mathbf k)\,\sigma_z,\qquad m_s(\mathbf k)=B\,k^2+\mu_s,\qquad \mu_\pm=\pm1,
\end{align}
where $\chi_s=\pm1$ is the chirality of sector $s$. Their energies are $\pm\sqrt{k^2+m_s^2}$, so the gap is open everywhere, and $C=C_++C_-$ with
\begin{align}\label{eq:2D_D_Cs}
	C_s=\frac{\chi_s}{4\pi}\int d^2k~\frac{\mu_s-B\,k^2}{\big[k^2+(B\,k^2+\mu_s)^2\big]^{3/2}}
	=\frac{\chi_s}{2}\Big[\mathrm{sgn}\,\mu_s-\mathrm{sgn}\,B\Big].
\end{align}
For $B>0$, $C_+=0$ and $C_-=-\chi_-$; for $B<0$, $C_+=\chi_+$ and $C_-=0$. In both cases $C=\pm1$, and
\begin{align}
	\nu=2P_3=1\pmod 2 ,
\end{align}
independent of the sign and magnitude of $B$. 

\paragraph{Loops for any $g_{21}$.}
Now consider a general loop $(m_{22},m_{03})=r(\cos t,\sin t)$ at fixed $(g_{21},m_{33})$ and $g_{13}=g_{20}=0$. With the regularization, $m_{33}\to m_{33}+Bk^2$, and on such a loop
\begin{align}
	\det h_B(\mathbf k,t)=\big(k^2+(m_{33}+Bk^2)^2-g_{21}^2-r^2\big)^2+4k^2r^2 .
\end{align}
For $r>0$, this vanishes only at $\mathbf k=0$ and only if $g_{21}^2+r^2=m_{33}^2$, as without the regularization. The region
\begin{align}
	\big\{(g_{21},m_{33},r)\ \big|\ r>0,\ m_{33}^2<g_{21}^2+r^2\big\}
\end{align}
is connected and contains the loop computed above ($g_{21}=m_{33}=0$, $r=1$). Any two loops in this region are deformed into each other through gapped loops, so they have the same invariant, $\nu=1$. In particular, every loop that encircles $\mcl U_D$, for any $g_{21}$ with $g_{21}^2>m_{33}^2$, has $\nu=1$.

\subsection{$d=0$ \added{DIII} system}\label{appen:winding_number_0d_NPU}

Here we calculate the topological invariant for the loop shown in
Fig.~\added{\ref{fig:0D_D_pencil}}. The loop encircles the UQCP in the DIII
\added{parameter} plane\added{, $\vec h=(h_{12},h_{22})$}. The loop is characterized
by winding numbers, which characterize the maps
\begin{align}
    S^1 \to P_\DIII \added{\setminus\, \mcl U_\DIII},
\end{align}
\added{i.e., loops of gapped DIII-symmetric Hamiltonians. Since
$P_\DIII\setminus\mcl U_\DIII \cong \mathbb R^2\setminus\{0\}$, we have
$\pi_1(P_\DIII\setminus\mcl U_\DIII)=\mathbb Z$, and such loops need not be contractible.}
These \added{winding numbers} are $2\mathbb Z$\added{-}valued~\added{\cite{TeoKanePRB2010}}.
To calculate the winding number, we parametrize the loop by $t\in[0,2\pi)$ as
\begin{align}
    h_{12} = \cos t, \qquad h_{22} = \sin t\added{,}
    \label{eq:appen_loop_DIII}
\end{align}
\added{with all the parameters of $\mcl H'$ set to zero.} Then, the Hamiltonian at any
point on the loop is
\begin{align}
    &\mcl H(t) = \begin{pmatrix} 0 & q(t) \\ q^\dagger(t) & 0 \end{pmatrix},
    \nonumber\\
    &q(t) = \sigma_2\cos t - i\,\sigma_2 \sin t
    \added{\;=\; e^{-it}\,\sigma_2}.
    \label{eq:appen_q_DIII}
\end{align}
\added{This block form follows directly from
$\Gamma_{12}=\sigma_1\otimes\sigma_2$ and $\Gamma_{22}=\sigma_2\otimes\sigma_2$: both are
off-diagonal in the eigenbasis of the chiral operator $\mathbf{U_S}=\Gamma_{30}$, which is
already diagonal. The loop is gapped, since $q^\dagger q = \sigma_0$ and the single-particle
energies are $\pm1$ for all $t$.}

\added{Then, the invariant is}
\begin{align}
    \nu &= \frac{1}{2\pi i}\oint dt\; \mathrm{Tr}\left( q^{-1}(t)\,\added{\frac{dq(t)}{dt}} \right)
    \nonumber\\
    &\added{= \frac{1}{2\pi i}\oint dt\,\frac{d}{dt}\ln\det q(t)}.
    \label{eq:appen_winding_DIII}
\end{align}
\added{For the loop in Eq.~\eqref{eq:appen_q_DIII},
\begin{align}
    q^{-1}\frac{dq}{dt} = e^{it}\sigma_2\,\left(-i\,e^{-it}\sigma_2\right) = -i\,\sigma_0,
    \qquad
    \det q(t) = -\,e^{-2it}.
    \label{eq:appen_detq_DIII}
\end{align}
The trace gives $-2i$, independent of $t$. Hence}
\begin{align}
    \nu = \added{-2}.
\end{align}
\added{The sign is fixed by the orientation of the loop: traversing it clockwise (or using
$q^\dagger$ in place of $q$) gives $\nu=+2$. The factor of $2$ reflects the Kramers
degeneracy: $q(t)=e^{-it}\sigma_2$ is the elementary $U(1)$ winding $e^{-it}$ tensored with
a $2\times2$ matrix, so $\det q$ winds twice. This is the smallest non-zero value allowed by
the $2\mathbb Z$ classification. Thus, the loop has a non-zero topological index.}

\subsection{$d=1$ CI system}\label{appen:winding_number_1d_NPU}
Here we calculate the topological invariant for the loop shown in Fig.~\ref{fig:CI_line}. The loop encircles the critical line $\mcl U_\CI$ in the CI parameter plane $(\mu_1,\mu_2)$, at $\vec t=(1,0)$ and $\vec t'=0$. It represents a topological family of Hamiltonians, characterised by the winding numbers of the maps
\begin{align}
    S^1\to P_\CI\setminus\mcl U_\CI ,
\end{align}
i.e., loops of gapped CI-symmetric Hamiltonians. Since $P_\CI\setminus\mcl U_\CI$ deformation-retracts onto a circle, $\Pi_1(P_\CI\setminus\mcl U_\CI)=\mathbb Z$, and such loops need not be contractible. We parametrise the loop by $\theta\in[0,2\pi)$ as
\begin{align}\label{eq:CI_loop}
    (\mu_1,\mu_2)=(3\cos\theta,\,3\sin\theta).
\end{align}
This circle encloses $\mcl U_\CI$ once anticlockwise and is homotopic in $P_\CI\setminus\mcl U_\CI$ to the loop drawn in Fig.~\ref{fig:CI_line}, so the two carry the same invariant.
For general real hopping $\vec t=(t_1,t_2)$ and $\vec t'=0$, the Hamiltonian at a point of the loop is $\mcl H(\theta)=\sum_k\Psi^\dagger_k h(k,\theta)\Psi_k$, with
\begin{align}
    h(k,\theta)=\left(3\cos\theta+2t_1\cos k\right)\sigma_1+\left(3\sin\theta+2t_2\cos k\right)\sigma_2 .
\end{align}
In the eigenbasis of the chiral operator $\mathbf{U_S}=\sigma_3$, it takes the off-diagonal form
\begin{align}\label{eq:CI_q}
    h(k,\theta)=\begin{pmatrix}0&q^*(k,\theta)\\ q(k,\theta)&0\end{pmatrix},\qquad
    q(k,\theta)=3e^{i\theta}+2(t_1+it_2)\cos k .
\end{align}

We first show that the loop can be deformed to the limit of decoupled sites. Keeping the loop \eqref{eq:CI_loop} and $\vec t'=0$ fixed, we switch off the hopping along the path $\vec t=(s,0)$, with $s$ decreasing from $1$ to $0$. The Hamiltonian remains CI-symmetric along this path, since $\vec\mu$ and $\vec t$ stay real and $\vec t'=0$. It also remains gapped on the loop, since
\begin{align}
    |q(k,\theta)|=\left|3e^{i\theta}+2s\cos k\right|\ge3-2s\ge1
\end{align}
for all $k$, $\theta$ and $s\in[0,1]$. Equivalently, the critical segment $|\mu_1|\le2s$, $\mu_2=0$, shrinks to the point $\vec\mu=0$ without reaching the loop. The loop at $\vec t=(1,0)$ is therefore homotopic, through gapped CI-symmetric Hamiltonians, to the same loop at $\vec t=0$. In this limit the sites decouple, and the Hamiltonian is a sum of $N$ identical zero-dimensional Hamiltonians,
\begin{align}\label{eq:CI_0D}
    \mcl H(\theta)=\sum_I\Psi^\dagger_I\,h_0(\theta)\,\Psi_I,\qquad
    h_0(\theta)=3\left(\cos\theta\,\sigma_1+\sin\theta\,\sigma_2\right).
\end{align}

Each $h_0(\theta)$ is a zero-dimensional CI-symmetric Hamiltonian with energies $\pm3$, so $\theta\mapsto h_0(\theta)$ is a loop of gapped zero-dimensional CI Hamiltonians. Such loops are classified by $\mathbb Z$, the invariant being the winding number of $\det q_0$ along the loop, where $q_0$ is the off-diagonal block of $h_0$ in the $\mathbf{U_S}$ eigenbasis. For a single site, $q_0(\theta)=3e^{i\theta}$, and
\begin{align}
    w_0=\frac{1}{2\pi i}\oint d\theta~q_0(\theta)^{-1}\partial_\theta q_0(\theta)=1 .
\end{align}
Thus, for the full Hamiltonian, the winding number is 
\begin{align}\label{eq:CI_loop_invariant}
Nw_0=N.    
\end{align}

The result can also be obtained directly at $\vec t=(1,0)$. For each momentum $k$, the winding of $q(k,\theta)=3e^{i\theta}+2\cos k$ along the loop is, with $z=e^{i\theta}$,
\begin{align}
    w(k)=\frac{1}{2\pi i}\oint d\theta~q^{-1}\partial_\theta q=\frac{1}{2\pi i}\oint_{|z|=1}\frac{dz}{z+\tfrac23\cos k}=1 ,
\end{align}
since the pole $z=-\tfrac23\cos k$ lies inside the unit circle for every $k$. Summing over the $N$ momenta $k=2\pi n/N$ gives $\sum_kw(k)=N$, in agreement with inference from Eq.~\eqref{eq:CI_loop_invariant}.

\subsection{$d=2$ BDI system}\label{appen:winding_number_2d_NPU}
Here we calculate the topological invariant for the loop shown in \added{Fig.~\ref{fig:2D_BDI_fig_3}}. The loop encircles the UQCP in the BDI parameter plane $(m_{11},m_{31})$\added{, i.e., the $\Delta'=0$ plane of Fig.~\ref{fig:2D_BDI_fig_3}}. The loop represents a topological family of Hamiltonians, characterized by winding numbers of the maps
\begin{align}
	S^1\to P_\BDI\setminus\mcl U_\BDI,
\end{align}
i.e., loops of gapped BDI-symmetric Hamiltonians. Since $P_\BDI\setminus\mcl U_\BDI\cong\mathbb R^2\setminus\{0\}$, we have $\Pi_1(P_\BDI\setminus\mcl U_\BDI)=\mathbb Z$, and such loops need not be contractible. For a loop of gapped $d=2$ BDI Hamiltonians, the loop parameter acts as a third momentum, and the invariant is the $\mathbb Z$-valued winding number of a chiral Hamiltonian in three dimensions~\cite{Chiu2016RMP}. To calculate the winding number, we parametrize the loop by $t\in[0,2\pi)$ as
\begin{align}
	(m_{11},m_{31})=(\cos t,\sin t),
\end{align}
with all the parameters of $\mcl H'_m$ set to zero. Then, the Hamiltonian at any point on the loop is
\begin{align}
	\mcl H(t)=\int d^2x~\psi^\dagger(\mathbf x)\Big[-i\left(\alpha_x\partial_x+\alpha_y\partial_y\right)+\cos t\,\Gamma_{11}+\sin t\,\Gamma_{31}\Big]\psi(\mathbf x)
	=\int d^2{\mathbf k}~\psi^\dagger_{\mathbf k}\,h(\mathbf k,t)\,\psi_{\mathbf k},
\end{align}
where \added{the mass term is integrated over $\mathbf x$ as well, and}
\begin{align}
	h(\mathbf k,t)=k_x\Gamma_{02}-k_y\Gamma_{21}+\cos t\,\Gamma_{11}+\sin t\,\Gamma_{31}.
\end{align}
The chiral operator is $U_\mcl S=\Gamma_{03}=\mathrm{diag}(1,-1,1,-1)$. All four matrices in $h$ have $\sigma_1$ or $\sigma_2$ as their second factor, so they are off-diagonal between the $U_\mcl S=+1$ sublattices $(A,C)$ and the $U_\mcl S=-1$ sublattices $(B,D)$. In the reordered basis $(A,C,B,D)$,
\begin{align}
	h(\mathbf k,t)=\begin{pmatrix}0&q(\mathbf k,t)\\ q^\dagger(\mathbf k,t)&0\end{pmatrix},\qquad
	q(\mathbf k,t)=-i k_x\sigma_0+\cos t\,\sigma_1-k_y\sigma_2+\sin t\,\sigma_3 .
\end{align}
The loop is gapped, since $q^\dagger q=(1+k^2)\sigma_0$, and the single-particle energies are $\pm\sqrt{1+k^2}$ for all $t$.

Then, the invariant is
\begin{align}\label{eq:2D_BDI_winding}
	\nu=\added{\frac{1}{24\pi^2}}\oint dt\int d^2k~\added{\epsilon^{\mu\nu\lambda}}\,\mathrm{Tr}\Big[\added{\big(q^{-1}\partial_\mu q\big)\big(q^{-1}\partial_\nu q\big)\big(q^{-1}\partial_\lambda q\big)}\Big],
\end{align}
where \added{$\mu,\nu,\lambda\in\{t,k_x,k_y\}$ and $\epsilon^{t k_x k_y}=1$}.
To evaluate it, we write $q=-i\,u$ with
\begin{align}
	u(\mathbf k,t)=x^0\sigma_0+i\,(x^1\sigma_1+x^2\sigma_2+x^3\sigma_3),\qquad
	x^a=(k_x,\,\cos t,\,-k_y,\,\sin t),
\end{align}
so that $q^{-1}\partial_\mu q=u^{-1}\partial_\mu u$, and $u/|x|\in SU(2)\cong S^3$. A direct computation gives
\begin{align}
	\epsilon^{\mu\nu\lambda}\,\mathrm{Tr}\Big[\big(q^{-1}\partial_\mu q\big)\big(q^{-1}\partial_\nu q\big)\big(q^{-1}\partial_\lambda q\big)\Big]=\frac{12}{(1+k^2)^2},
\end{align}
independent of $t$. Hence
\begin{align}
	\nu=\frac{1}{24\pi^2}\cdot 2\pi\cdot 12\int d^2k~\frac{1}{(1+k^2)^2}=\frac{1}{24\pi^2}\cdot 2\pi\cdot 12\cdot\pi=1 .
\end{align}
Geometrically, $x^a/|x|$ maps $(t,\mathbf k)$ onto $S^3$ with degree one: a point of $S^3$ with $(x^1,x^3)\neq 0$ fixes $t$ through the angle of $(x^1,x^3)$, and $\mathbf k$ through $|x|^2=1+k^2$ and the direction of $(x^0,x^2)$. The sign is fixed by the orientation of the loop: traversing it clockwise gives $\nu=-1$. This is the generator of the $\mathbb Z$ classification. Thus, the loop has a non-zero topological index.

\clearpage
\onecolumngrid

\bibliography{newref}

\end{document}